\documentclass[11pt,fleqn,reqno]{amsart}

\usepackage[margin=1in,headsep=18pt]{geometry}
\usepackage[T1]{fontenc}
\usepackage{amssymb}
\usepackage{mathtools}
\usepackage{nicematrix}
\usepackage{mathrsfs}
\usepackage{enumitem}
\usepackage{microtype}
\usepackage{needspace}
\usepackage{setspace}  
\usepackage{xcolor}
\usepackage{tikz}      
\usetikzlibrary{arrows.meta,positioning}
\usepackage{hyperref}
\hypersetup{
  plainpages=false,
  bookmarksopen=true,
  colorlinks=false,
  pdfborder={0 0 0},
  pdftitle={An Optimal Memory Lower Bound for Learning Parity with Noise},
}

\newtheoremstyle{myplain}{10pt}{10pt}{\itshape}{}{\scshape}{.}{.5em}{}
\newtheoremstyle{mydefinition}{10pt}{10pt}{}{}{\scshape}{.}{.5em}{}

\theoremstyle{myplain}
\newtheorem{theorem}{Theorem}[section]
\newtheorem{lemma}[theorem]{Lemma}
\newtheorem{corollary}[theorem]{Corollary}
\newtheorem{proposition}[theorem]{Proposition}
\newtheorem{fact}[theorem]{Fact}

\newtheorem*{restatedthm}{\restatedheading}
\newcommand{\restatedheading}{}
\newenvironment{restated}[2]
  {\renewcommand{\restatedheading}{#1}\begin{restatedthm}[#2]}
  {\end{restatedthm}}

\theoremstyle{mydefinition}
\newtheorem{definition}[theorem]{Definition}
\newtheorem{remark}[theorem]{Remark}

\numberwithin{equation}{section}

\setlist[enumerate]{label=\normalfont(\roman*), labelsep=5mm}

\makeatletter
\def\@seccntformat#1{%
  \protect\textup{%
    \protect\@secnumfont
    \expandafter\protect\csname format#1\endcsname
    \csname the#1\endcsname
    \protect\@secnumpunct
  }%
}

\newcommand{\SparseDotfill}{\leavevmode\leaders\hb@xt@.7em{\hss.\hss}\hfill\kern\z@}
\def\@tocline#1#2#3#4#5#6#7{\relax
  \ifnum #1>\c@tocdepth 
  \else
    \par \addpenalty\@secpenalty\addvspace{\ifnum #1=1 2mm \else #2\fi}%
    \begingroup \hyphenpenalty\@M
    \@ifempty{#4}{%
      \@tempdima\csname r@tocindent\number#1\endcsname\relax
    }{%
      \@tempdima#4\relax
    }%
    \parindent\z@ \leftskip#3\relax \advance\leftskip\@tempdima\relax
    \rightskip\@pnumwidth plus4em \parfillskip-\@pnumwidth
    \ifnum #1=1 \bfseries #5\else #5\fi
    \leavevmode\hskip-\@tempdima
    \ifcase #1
      \or\or \hskip 1em \or \hskip 2em \else \hskip 3em \fi%
    #6 \nobreak\relax
    {\ifnum #1=1\hfill \else \SparseDotfill\fi}
    \hbox to\@pnumwidth{\@tocpagenum{
      \ifnum #1=1 \bfseries \fi #7}}\par
    \nobreak
    \endgroup
  \fi}
\makeatother

\renewcommand{\qedsymbol}{\leavevmode\hbox to.77778em{%
  \hfil\vrule\vbox to.875em{\hrule width.35em\vfil\hrule}\vrule\hfil}}

\renewcommand{\mathcal}[1]{\mathscr{#1}}
\renewcommand{\epsilon}{\varepsilon}
\renewcommand{\phi}{\varphi}
\renewcommand{\le}{\leqslant}
\renewcommand{\leq}{\leqslant}
\renewcommand{\ge}{\geqslant}
\renewcommand{\geq}{\geqslant}

\newcommand{\1}{\mathbf{1}}
\DeclareMathOperator*{\Exp}{\mathbf{E}}
\DeclareMathOperator*{\Prob}{\mathbf{P}}
\DeclarePairedDelimiter{\abs}{\lvert}{\rvert}

\newcommand{\F}{\mathbb{F}}
\newcommand{\Fn}{\F_2^n}
\newcommand{\Acal}{\mathcal{A}}
\newcommand{\Xcal}{\mathcal{X}}
\newcommand{\Scal}{\mathcal{S}}
\newcommand{\Ccal}{\mathcal{C}}
\newcommand{\Ecal}{\mathcal{E}}
\newcommand{\st}{^{*}}   
\DeclareMathOperator{\total}{total}
\DeclareMathOperator{\live}{live}
\DeclareMathOperator{\nxt}{next}
\DeclareMathOperator{\outp}{output}
\DeclareMathOperator{\layer}{layer}
\DeclareMathOperator{\inn}{in}
\DeclareMathOperator{\forecast}{forecast}
\newcommand{\law}[2]{\frac{1+\epsilon\,#2\,F(#1,x)}{2\abs{\Acal}}}
\newcommand{\avgF}{\overline{F}}
\newcommand{\kb}{\bar k}
\newcommand{\db}{\bar d}

\begin{document}

\title[An Optimal Memory Lower Bound for Learning Parity with Noise]%
  {An Optimal Memory Lower Bound for Learning\\ Parity with Noise}
\author[Alexander A. Sherstov]{Alexander A. Sherstov$^*$}
\thanks{$^*$\,Computer Science Department, UCLA, Los Angeles, CA~90095.
  Work supported by NSF grant CCF-2220232.\\
  Email: \texttt{sherstov@cs.ucla.edu}}
\author[Andrey A. Storozhenko]{Andrey A. Storozhenko$^\dagger$}
\thanks{$^\dagger$\,EPFL, Lausanne, Switzerland.\\
  Email: \texttt{andrei.storozhenko@epfl.ch}}
\date{}

\begin{abstract}
In the parity learning problem, an unknown vector $x\in\Fn$ is to be
recovered from a stream of random linear equations in $x.$ In a seminal
paper, Raz (FOCS 2016) proved that every learner requires $\Omega(n^2)$
bits of memory or $2^{\Omega(n)}$ equations. Garg, Kothari, Liu, and Raz
(RANDOM 2021) considered the fundamental problem of learning parity
\emph{with noise}, where each equation is correct with probability
$(1+\epsilon)/2.$ They proved a lower bound of $\Omega(n^2/\epsilon)$ bits
of memory or $2^{\Omega(n)}$ equations, and they conjectured that the
memory requirement is in fact $\Omega(n^2/\epsilon^2).$

We prove this conjecture. Specifically, we prove that for all
$0<\epsilon\le1,$ every learner that recovers $x$ with probability at least
$2^{-n/200}$ uses $\Omega(n^2/\epsilon^2)$ bits of memory or
$2^{\Omega(n)}$ equations. Our memory bound is tight up to a constant
factor for all $\epsilon\ge2^{-n/201}.$ Our method applies more generally
to an arbitrary concept class, given by a matrix with $\pm1$ entries whose
columns are the concepts and whose rows are the questions that a sample can
ask. Suppose that for every submatrix with at least a $2^{-k}$ fraction of
the rows and at least a $2^{-d}$ fraction of the columns, the average of
the entries has absolute value at most $2^{-r}.$ We prove that learning a
random concept from samples that are correct with probability
$(1+\epsilon)/2$ requires $\Omega((k+r)(d+r)/\epsilon^2)$ bits of memory or
$2^{\Omega(r)}$ samples, as compared with the previous best memory bound of
$\Omega(kd/\epsilon),$ and we show that both bounds in our result are
optimal for matrices in general. As an application, we obtain a memory
lower bound for learning sparse parities with noise that is tight up to a
logarithmic factor.
\end{abstract}

\pagenumbering{roman}
\maketitle
\thispagestyle{empty}

\newpage
\thispagestyle{empty}
\begingroup
\tableofcontents
\endgroup
\newpage
\thispagestyle{empty}

\pagenumbering{arabic}

\section{Introduction}\label{sec:intro}

In the problem of \emph{parity learning}, an unknown vector $x\in\Fn$ is to
be recovered from a stream of random linear equations in $x.$ Here $\Fn$
denotes the vector space of $n$-bit vectors over the two-element field
$\F_2.$ In more detail, the vector $x$ is chosen uniformly at random, and a
learner receives \emph{samples}
\[
  (a_1,b_1),\;(a_2,b_2),\;(a_3,b_3),\;\ldots,
\]
where $a_1,a_2,a_3,\ldots$ are independent and uniformly random elements
of $\Fn,$ and each $b_i=\langle a_i,x\rangle$ is the inner product of $a_i$
and $x$ over $\F_2.$ The learner's goal is to output $x.$ There are two
classical
solutions. Gaussian elimination recovers $x$ from $O(n)$ samples, which it
stores at a cost of $O(n^2)$ bits of memory. Exhaustive search, which tests
the $2^n$ candidates for $x$ one at a time against fresh samples, needs
only $O(n)$ bits of memory but an exponential number of samples.
Steinhardt, Valiant, and Wager~\cite{SVW16} conjectured that every learner
for this problem requires either $\Omega(n^2)$ bits of memory or an
exponential number of samples. In a seminal paper, Raz~\cite{Raz16} proved
this conjecture, showing that every learner with fewer than $n^2/25$ bits
of memory requires an exponential number of samples.

The study of learning under memory constraints was initiated by
Shamir~\cite{Sha14} and by Steinhardt, Valiant, and Wager~\cite{SVW16}.
Shamir asked whether there are learning problems on which every algorithm
with a small memory footprint must perform worse than is possible without
this restriction, and he answered this question in the affirmative for
several problems of statistical estimation. Steinhardt et~al.\ asked
whether a concept class whose
concepts can be represented with a given amount of memory can also be
learned efficiently with that amount of memory. Parity learning is a
natural test case for the latter question, because the unknown vector
takes only $n$ bits to write down, whereas Gaussian elimination stores $n$
samples of $n+1$ bits each. Raz's theorem shows that this gap is inherent:
with memory smaller than quadratic by a constant factor, the number of
samples needed for learning rises from $O(n)$ to exponential in $n.$

The learner in Raz's theorem is restricted only in its memory. It retains
a bounded number of bits from one sample to the next and is otherwise
computationally unbounded, which makes the theorem an unconditional,
information-theoretic statement. Formally, such a learner is modeled by a
branching program, whose width is the number of memory states and whose
length is the number of samples (Section~\ref{subsec:programs}). Branching
programs are the standard model in the study of time-space tradeoffs, and
from this point of view Raz's theorem is a time-space lower bound, with
the number of samples in the role of time. The theorem also has striking
consequences for cryptography in the bounded storage model of
Maurer~\cite{Mau92}, where the adversary is computationally unbounded but
has limited memory. Raz~\cite{Raz16} constructed an encryption scheme with
a private key of $n$ bits and with encryption and decryption time $n$ per
bit that is unconditionally secure against every attacker with fewer than
$n^2/25$ bits of memory, provided that the scheme is used at most an
exponential number of times. Parity learning has since served as the basis
for key agreement, oblivious transfer, bit commitment, multiparty
computation, and message authentication in this
model~\cite{GZ19,LV21,DQW22}.

Raz's theorem started an active line of research. Kol, Raz, and
Tal~\cite{KRT17} studied \emph{sparse parities}, in which the unknown
vector $x$ is known to have exactly $s$ ones. They proved that for
$s=\omega(\log n/\log\log n)$ and $s\leq n/2,$ learning such a vector requires either
memory superlinear in $n$ or a superpolynomial number of samples, and they
deduced the same for the classical tasks of learning DNF formulas of
linear size, decision trees of linear size, and juntas on logarithmically
many variables. Raz~\cite{Raz17} then gave a general method for proving
lower bounds of this kind. He represented a learning problem by a matrix
$F\in\{-1,1\}^{\Acal\times\Xcal}$ whose columns are the concepts to be
learned and whose rows are the questions that a sample can ask: the unknown
concept is a uniformly random column $x\in\Xcal,$ and each sample consists
of a uniformly random row $a\in\Acal$ and the entry $F(a,x).$ Parity
learning corresponds to $\Acal=\Xcal=\Fn$ and
$F(a,x)=(-1)^{\langle a,x\rangle}.$ Raz proved that if the largest
singular value of $F$ is at most $\abs\Acal^{1/2}\abs\Xcal^{1/2-\delta}$
for some $\delta>0,$ then learning requires either
$\Omega((\delta\log\abs\Xcal)^2)$ bits of memory or
$2^{\Omega(\delta\log\abs\Xcal)}$ samples. Independently, Moshkovitz and
Moshkovitz~\cite{MM17,MM18} proved a lower bound of
$\Omega(\log^2\abs\Xcal)$ bits of memory or $\abs\Xcal^{\Omega(1)}$
samples for every concept class with a certain combinatorial mixing
property; see also~\cite{MT17b}. Beame, Oveis Gharan, and
Yang~\cite{BGY18} proved strong lower
bounds for learning polynomials of low degree over finite fields from
their values at random points, a setting in which the possible samples are
far fewer than the concepts.

These results were unified and strengthened by Garg, Raz, and
Tal~\cite{GRT18}, whose theorem we state in the notation of this paper.
For nonnegative real numbers $k,d,r,$ we say that $F$ satisfies the
\emph{rectangle condition with parameters $(k,d,r)$} if
\begin{equation}\label{eq:intro-rect}
  \biggl\lvert\frac1{\abs C\,\abs D}\sum_{a\in C}\sum_{x\in D}F(a,x)
  \biggr\rvert\leq2^{-r}
\end{equation}
for all sets $C\subseteq\Acal$ and $D\subseteq\Xcal$ with
$\abs C\geq2^{-k}\abs\Acal$ and $\abs D\geq2^{-d}\abs\Xcal.$ In words, $F$
is nearly balanced on every rectangle that contains at least a $2^{-k}$
fraction of the rows and at least a $2^{-d}$ fraction of the columns. Garg
et~al.\ proved that under this condition, for sufficiently large integers $k,d,r,$ learning requires either
$\Omega(kd)$ bits of memory or $2^{\Omega(r)}$ samples, even if the learner
needs to succeed only with an exponentially small probability
$2^{-\Omega(r)}.$ This theorem implies the earlier lower bounds and has
many additional applications. For sparse parities, it shows that learning
requires either $\Omega(ns)$ bits of memory or $2^{\Omega(s)}$ samples when
$s\leq n/2,$ and either $\Omega(ns^{0.99})$ bits or $s^{\Omega(s)}$ samples
when $s\leq n^{0.9}$~\cite{KRT17,GRT18}. The same bounds hold for learning
an arbitrary vector $x\in\Fn$ from random linear equations with $s$
variables each~\cite{GRT18}.

Subsequent work has taken memory-sample lower bounds well beyond this
setting. For learners that make more than one pass over the samples, Garg,
Raz, and Tal~\cite{GRT19} proved that parity learning with two passes
requires either $\Omega(n^{1.5})$ bits of memory or $2^{\Omega(\sqrt n)}$
samples, and Lyu, Tal, Wu, and Yang~\cite{LTWY23} obtained the optimal
bound of $\Omega(n^2)$ bits or $2^{\Omega(n)}$ samples for every constant
number of passes. For learners with quantum memory, Liu, Raz, and
Zhan~\cite{LRZ23} proved that parity learning requires either
$\Omega(n^2)$ bits of classical memory, or $\Omega(n)$ qubits, or an
exponential number of samples. In very recent work, Hamoudi, Magniez,
Vidick, and Wu~\cite{HMVW26} showed that a learner whose memory consists
of at most $n^2/10$ qubits requires exponentially many samples. Garg,
Kothari, and Raz~\cite{GKR20} proved memory-sample lower bounds for
distinguishing problems, with applications to the security of Goldreich's
pseudorandom generator against adversaries with bounded memory. Memory
lower bounds have also been established for learning and estimation
problems over the reals~\cite{DS18,SSV19,DKS19}, for convex
optimization~\cite{MSSV24}, and for a variety of other learning and
statistical problems~\cite{BBS22,DH24,LWZ25,GHPS26,PGVSV26}. Closely
related tradeoffs arise in the random-query
model~\cite{RZ20,Din24,GSV26} and for streaming algorithms whose input is
a sequence of independent samples~\cite{CMVW16}, and combinatorial
conditions for learning with bounded memory are studied
in~\cite{MT17a,GLM20}.
For statistical inference with limited memory more broadly, a subject that
goes back to the 1960s, we refer the reader to the survey by Berg,
Ordentlich, and Shayevitz~\cite{BOS24}.

The lower bounds for parity learning discussed so far are for samples that are free of
noise. In the problem of \emph{learning parity with noise}, by contrast,
each sample is correct only with a certain probability, which we write as
$(1+\epsilon)/2$: independently for each $i,$ the \emph{label} $b_i$
equals $\langle a_i,x\rangle$ with probability $(1+\epsilon)/2$ and equals
$\langle a_i,x\rangle+1$ otherwise. The \emph{noise parameter}
$\epsilon\in(0,1)$ measures how informative a sample is, and the smaller
$\epsilon,$ the noisier the samples. Learning parity with noise is a
central problem in learning theory, in coding theory, where it amounts to
decoding a random linear code, and in cryptography. Noise defeats Gaussian
elimination, and the fastest algorithm known, due to Blum, Kalai, and
Wasserman~\cite{BKW03}, runs in time $2^{O(n/\log n)}$ for constant
$\epsilon.$ The presumed intractability of this problem underlies
numerous cryptographic constructions~\cite{BFKL93,Ale03,Pie12} and
hardness results in learning theory~\cite{FGKP09}, and its generalization
to larger moduli, the learning with errors problem of
Regev~\cite{Reg09}, is a foundation of modern cryptography. Unconditional
lower bounds, however, are known only in restricted models, such as the
statistical query model of Kearns~\cite{Kea98} and protocols with bounded
one-way communication~\cite{SVW16}.

For learners with bounded memory, noise raises a basic question. A number
of samples of order $n/\epsilon^2$ is necessary to learn parity with
noise, and this many samples suffice for a learner that outputs the vector
which satisfies the largest number of the equations that it has seen
(Propositions~\ref{prop:samples} and~\ref{prop:upper}). Storing these
samples takes memory of order $n^2/\epsilon^2,$ a factor of $1/\epsilon^2$
more than in the absence of noise. Is this increase
necessary, or can noisy samples be processed more economically? Since
noise can only make learning harder, Raz's lower bound of $\Omega(n^2)$
remains valid for every $\epsilon,$ but it does not reflect the noise at
all.

This question was first studied by Garg, Kothari, Liu, and
Raz~\cite{GKLR21}. They proved that learning parity with noise requires
either $\Omega(n^2/\epsilon)$ bits of memory or $2^{\Omega(n)}$ samples.
More generally, they showed that for every matrix $F$ that satisfies the
rectangle condition with sufficiently large integer parameters $(k,d,r),$ learning from samples whose
labels are correct with probability $(1+\epsilon)/2$ requires either
$\Omega(kd/\epsilon)$ bits of memory or $2^{\Omega(r)}$ samples. This
strengthens every application of the noise-free theorem of Garg, Raz, and
Tal by a factor of $1/\epsilon$; for sparse parities, for example, the
memory bounds become $\Omega(ns/\epsilon)$ and
$\Omega(ns^{0.99}/\epsilon).$ (In~\cite{GKLR21}, a label is correct with
probability $\frac12+\epsilon,$ which affects these bounds only by a
constant factor.) In view of the upper bound of order $n^2/\epsilon^2,$
the same authors conjectured that learning parity with noise requires
either $\Omega(n^2/\epsilon^2)$ bits of memory or $2^{\Omega(n)}$ samples,
and they remarked that a proof would lead to new technical insights,
beyond the techniques of previous work.

This conjecture has remained open. Dudeja and Hsu~\cite{DH24} restated it
and proved, by a reduction to communication complexity, a lower bound of a
different kind: for every constant $\alpha<4/3,$ a learner with
$n^{O(1)}/\epsilon^\alpha$ bits of memory cannot learn parity with noise
from $n^{O(1)}/\epsilon^2$ samples, even with polynomially many passes,
provided that $\epsilon$ is a sufficiently small inverse polynomial in
$n.$ Lu and Yang~\cite{LY24} proved memory-sample lower bounds for the
learning with errors problem, which are tight when the modulus is prime.
Finally, a recent preprint of Farhat and Didehvar~\cite{FD26} relates the
constant factor in the memory bound to the exponent in the number of
samples: for every $\kappa\in(0,1),$ the authors give an explicit constant
$c(\kappa)>0$ such that a learner with $cn^2$ bits of memory, where
$c<c(\kappa),$ cannot learn parity from $2^{\kappa n}$ samples. Their
result holds for labels that are free of noise as well as for labels that
are flipped with a fixed probability, with the same memory bound in both
cases, and so it does not bear on the conjecture.

In this paper, we prove the conjecture of Garg, Kothari, Liu, and Raz:
for every noise parameter $\epsilon\in(0,1),$ learning parity with noise
requires either $\Omega(n^2/\epsilon^2)$ bits of memory or $2^{\Omega(n)}$
samples. This memory bound is tight up to a constant factor unless
$\epsilon$ is exponentially small. Our method applies to arbitrary concept
classes, for which it improves the memory bound stated in~\cite{GKLR21} under the
rectangle condition from order $kd/\epsilon$ to order
$(k+r)(d+r)/\epsilon^2,$ and we show that both bounds in the resulting
theorem are optimal for matrices in general, for a wide range of parameters. For sparse parities and for sparse
linear equations, we obtain a lower bound of $\Omega(ns/\epsilon^2)$ bits
of memory or $2^{\Omega(s)}$ samples for large $s\leq n/2.$

\subsection{Our results}\label{subsec:results}

We keep the conventions introduced above. The noise parameter is a real
number $\epsilon\in(0,1),$ and a label is correct with probability
$(1+\epsilon)/2.$ A \emph{learner} reads the samples one at a time and has
a bounded number of bits of memory, which is all that it retains from one
sample to the next. It is otherwise unrestricted: it may be randomized, it
may perform arbitrary computation, and it may stop and produce its output
at any time. A learner \emph{succeeds} if it outputs the unknown vector
$x,$ or in the general setting below, the unknown concept. The formal
definitions appear in Section~\ref{sec:preliminaries}. Throughout this
paper, $\log$ denotes the binary logarithm.

\subsubsection*{Learning parity with noise.}

Our main result settles the conjecture of Garg, Kothari, Liu, and
Raz~\cite{GKLR21}.

\begin{theorem}[Learning parity with noise]\label{main:parity}
Let $n\geq1000$ be an integer, and let $\epsilon\in(0,1).$ Then in the
problem of learning parity with noise parameter $\epsilon,$ every learner
that reads at most $2^{n/100}$ samples and has at most
$2^{-52}n^2/\epsilon^2$ bits of memory succeeds with probability at most
$2^{-n/200}.$
\end{theorem}

We did not attempt to optimize the constants in this theorem or in our
other results. Theorem~\ref{main:parity} holds for every noise parameter,
with no assumption on how $\epsilon$ compares with $n,$ and it rules out
even an exponentially small probability of success. In asymptotic terms,
it states that learning parity with noise requires either
$\Omega(n^2/\epsilon^2)$ bits of memory or $2^{\Omega(n)}$ samples. The
theorem is also valid for $\epsilon=1,$ when the samples are free of noise,
because for each fixed learner the success probability is a polynomial in $\epsilon.$

The memory bound of Theorem~\ref{main:parity} is tight up to a constant
factor, unless $\epsilon$ is exponentially small in $n.$ Indeed, consider
the learner that stores $\lceil16n/\epsilon^2\rceil$ samples and outputs a
vector that satisfies the largest number of the equations stored. It has
$O(n^2/\epsilon^2)$ bits of memory and succeeds with probability at least
$1-2^ne^{-2n}$ (Proposition~\ref{prop:upper}), and it reads no more than
the $2^{n/100}$ samples of Theorem~\ref{main:parity} as long as
$\epsilon\geq5\sqrt n\,2^{-n/200}.$ Some such restriction on $\epsilon$ is
necessary: when $\epsilon^2\leq n/2^{1+n/100},$ every learner that reads at
most $2^{n/100}$ samples succeeds with probability less than $2^{-n/8},$
whatever its memory (Section~\ref{subsec:tight}).
Thus, Theorem~\ref{main:parity} shows that with this many samples, a learner for parity with noise
cannot do substantially better than to store as many as are
needed to determine $x.$

\subsubsection*{Arbitrary concept classes.}

Our method is not specific to parities. Let
$F\in\{-1,1\}^{\Acal\times\Xcal}$ be an arbitrary matrix, whose columns we
view as concepts and whose rows we view as questions, as described
earlier. In the \emph{learning problem of $F$ with noise parameter
$\epsilon,$} the unknown concept is a uniformly random column
$x\in\Xcal,$ and each sample consists of a uniformly random row
$a\in\Acal$ and a label that equals $F(a,x)$ with probability
$(1+\epsilon)/2$ and equals $-F(a,x)$ otherwise, independently for each
sample. We prove the following lower bound for every matrix that satisfies
the rectangle condition~\eqref{eq:intro-rect} of Garg, Raz, and Tal.

\begin{theorem}[Rectangle theorem]\label{main:rect}
Let $k,d\geq2$ and $r\geq4096$ be integers, and let
$F\in\{-1,1\}^{\Acal\times\Xcal}$ be a matrix that satisfies the rectangle
condition with parameters $(k,d,r).$ Let $\epsilon\in(0,1).$ Then in the
learning problem of $F$ with noise parameter $\epsilon,$ every learner that
reads at most $2^{r/512}$ samples and has at most
\[
  2^{-28}\,\frac{(k+r)(d+r)}{\epsilon^2}
\]
bits of memory succeeds with probability at most $2^{-(d+r)/500}.$
\end{theorem}

Thus, under the rectangle condition, learning with noise requires either
$\Omega((k+r)(d+r)/\epsilon^2)$ bits of memory or $2^{\Omega(r)}$ samples.
For sufficiently large $k,d,r,$ the lower bound stated by Garg, Kothari, Liu, and
Raz~\cite{GKLR21} is $\Omega(kd/\epsilon)$ bits of memory or
$2^{\Omega(r)}$ samples. The main improvement is the second power of
$1/\epsilon,$ which carries over to every learning problem to which the
results of~\cite{GRT18,GKLR21} apply. The terms $r$ added to $k$ and $d$
matter when $k$ or $d$ is small compared to $r.$ They reflect a fact
observed by Garg, Raz, and Tal~\cite{GRT18}, namely, that the rectangle
condition with parameters $(k,d,r)$ implies the same condition with
parameters $(k+\Omega(r),d+\Omega(r),\Omega(r)).$ In combination with this
fact, the theorem of~\cite{GKLR21} likewise gives a memory lower bound of
order $(k+r)(d+r)/\epsilon.$

We derive Theorem~\ref{main:rect} from a more general lower bound,
Theorem~\ref{thm:general}, which is stated in terms of a property of
matrices that we call \emph{few biased rows}
(Definition~\ref{def:few}). This property also holds for the
$L_2$-extractors in terms of which the main theorems
of~\cite{GRT18,GKLR21} are stated, and for such matrices we likewise
improve the memory bound of~\cite{GKLR21} by a factor of order
$1/\epsilon$ (Remark~\ref{rem:extractor}). For parities,
Theorem~\ref{thm:general} gives a second proof of
Theorem~\ref{main:parity}, with different constants
(Remark~\ref{rem:gparity}).

Our next result shows that Theorem~\ref{main:rect} is optimal, in the regime specified below, as a
statement about all matrices that satisfy the rectangle condition.

\begin{theorem}[Optimality of the rectangle theorem]\label{main:sharp}
There is an absolute constant $c_1$ such that the following holds. Let
$k,d\geq2$ and $r\geq1$ be integers, and put $\kb=k+r$ and $\db=d+r.$ Then
there is a matrix $F\in\{-1,1\}^{\Acal\times\Xcal}$ with distinct columns
that satisfies the rectangle condition with parameters $(k,d,r)$ and has
the following property: for every $\epsilon\in(0,1),$ in the learning
problem of $F$ with noise parameter $\epsilon,$ each of the following
succeeds with probability at least $9/10$:
\begin{enumerate}
\item\label{item:sharp-few}
a learner that reads at most $c_1(\db+\log\kb)/\epsilon^2$ samples and has
at most $c_1(\kb+\log\db)\db/\epsilon^2$ bits of memory;
\item\label{item:sharp-little}
a learner that reads at most $c_1(\db+\log\kb)^44^r/\epsilon^2$ samples and
has at most $c_1(\db+\log\kb+\log(1/\epsilon))$ bits of memory.
\end{enumerate}
\end{theorem}

To compare this result with Theorem~\ref{main:rect}, suppose that
$(d+r+\log(k+r))/\epsilon^2\leq2^{r/1024}.$ Then for $r$ larger than an
absolute constant, the learner in~\ref{item:sharp-few} reads fewer than
the $2^{r/512}$ samples of Theorem~\ref{main:rect} and has
$O((k+r)(d+r)/\epsilon^2)$ bits of memory, so that the memory bound of
Theorem~\ref{main:rect} is of the right order. The learner
in~\ref{item:sharp-little} has much less memory than
Theorem~\ref{main:rect} requires of a learner with $2^{r/512}$ samples,
and it reads $2^{O(r)}$ samples. Hence, the exponent in the sample bound
of Theorem~\ref{main:rect} is of the right order as well. A restriction on
$\epsilon$ is needed for the first of these comparisons, because a number
of samples of order $(d+r+\log(k+r))/\epsilon^2$ is necessary for learning
whatever the memory (Proposition~\ref{prop:logN}). We also show that the
parameters $k,d,r$ do not by themselves determine how hard a given matrix
is to learn (Section~\ref{subsec:parameters}).

\subsubsection*{Sparse parities.}

As an application of Theorem~\ref{main:rect}, we prove memory lower bounds
for learning parities in which the unknown vector, or the equations, are
sparse. Let $n$ and $s$ be integers with $1\leq s\leq n/2.$ In the
\emph{sparse-target problem}, the unknown vector $x$ is uniformly random
among the vectors in $\Fn$ with exactly $s$ ones, and the samples are as
in the problem of learning parity with noise. In the \emph{sparse-row
problem}, the unknown vector $x$ is uniformly random in $\Fn,$ and each
sample $(a_i,b_i)$ has $a_i$ uniformly random among the vectors with
exactly $s$ ones, so that every equation involves exactly $s$ variables;
the label $b_i$ is again correct with probability $(1+\epsilon)/2.$

\begin{theorem}[Sparse parities]\label{main:sparse}
There is an absolute constant $c_0>0$ such that the following holds. Let
$n$ and $s$ be integers with $1\leq s\leq n/2,$ let $\epsilon\in(0,1),$ and
let $g$ be a real number with $1\leq g\leq\log(n/s)$ and $sg\geq1/c_0.$
Then in each of the sparse-target and sparse-row problems with noise
parameter $\epsilon,$ every learner that reads at most $2^{c_0sg}$ samples
and has at most
\[
  c_0\,\frac{nsg^2}{2^g\epsilon^2}
\]
bits of memory succeeds with probability at most $2^{-c_0sg}.$
\end{theorem}

With $g=1,$ Theorem~\ref{main:sparse} shows that each of the two problems
requires either $\Omega(ns/\epsilon^2)$ bits of memory or $2^{\Omega(s)}$
samples. A larger $g$ makes the bound hold for more samples, in general at
the price of a weaker memory bound. For example, if $s\leq n^{0.9}$ and
$s$ is large enough, then one can take $g=\frac1{100}\log s$ and obtain a
lower bound of $\Omega(ns^{0.99}(\log s)^2/\epsilon^2)$ bits of memory or
$s^{\Omega(s)}$ samples. These bounds extend to noisy samples the
noise-free lower bounds of~\cite{KRT17,GRT18} quoted above, and they
improve on the corresponding lower bounds of~\cite{GKLR21} by a factor of
order $1/\epsilon$ or more. For sparse targets, a learner that stores a
number of samples of order $s\log(n/s)/\epsilon^2$ has memory of order
$ns\log(n/s)/\epsilon^2$ and succeeds with high probability
(Section~\ref{subsec:sparse-limits}). When this number of samples is
within the $2^{\Omega(s)}$ samples of our lower bound, the memory bound for
the sparse-target problem is therefore tight up to a factor of order
$\log(n/s).$ We show that this factor cannot be removed by any choice of
the parameters in Theorem~\ref{main:rect}
(Proposition~\ref{prop:rectlimit}).

\subsection{Previous approach}\label{subsec:previous}

The lower bound of Garg, Kothari, Liu, and Raz~\cite{GKLR21} is proved by a
general method that Raz~\cite{Raz17} introduced for learning without noise
and that Garg, Raz, and Tal~\cite{GRT18} developed further. We describe it
for parities, in the notation of this paper. It will be convenient to write
a sample as a pair $(a,b)$ with $a\in\Fn$ and $b\in\{-1,1\},$ where $b=1$
stands for the equation $\langle a,x\rangle=0$ and $b=-1$ for the equation
$\langle a,x\rangle=1.$ We call $a$ the \emph{row} of the sample, in keeping
with the representation of parity learning by a matrix, and $b$ is its label
as before. Let $\chi_a(x)=(-1)^{\langle a,x\rangle}.$ Then the label $b$ is
correct for a vector $x$ precisely when $b=\chi_a(x).$

Consider a branching program for learning parity with noise
parameter~$\epsilon.$ The vertices of such a program are arranged in layers.
The program starts at a single vertex of layer~$0,$ and after reading $i$
samples it is at a vertex of layer~$i$ (Definition~\ref{def:bp}). The proof follows a
\emph{truncated path}, which can stop early. For a
vertex $v,$ let $p_v$ denote the conditional distribution of the unknown
vector given that the truncated path reaches $v,$ whenever this event has
positive probability. These distributions and the stopping rules are defined
inductively, layer by layer. The distribution is uniform at the start.
A vertex $u$ is called \emph{significant} if
\[
  \sum_{x\in\Fn}p_u(x)^2>2^{cn}\cdot2^{-n},
\]
where $c>0$ is a small constant. In words, the collision probability of
$p_u$ is more than $2^{cn}$ times that of the uniform distribution. The
heart of the proof is to show that if the program has at most $2^{c'n}$
layers, where $c'>0$ is another small constant, then the truncated path reaches any given significant
vertex with probability at most $2^{-\Omega(n^2/\epsilon)}.$ If, in addition,
the program's memory is at most a small constant times
$n^2/\epsilon$ bits, then this probability is much smaller than the reciprocal of
the number of vertices, and a union bound over the vertices shows that the
truncated path is unlikely to reach a significant vertex at all. This is the only
step of the proof that uses the assumption on the memory. The
truncated path stops at the first
significant vertex that it reaches and in two other, rare situations. These
arise when the unknown vector has too large a probability under the
distribution $p_v$ of the current vertex $v,$ and when the next sample has a
row $a$ for which $\chi_a(x)$ has a nonnegligible average in absolute
value under $p_v.$ Since no vector has probability greater than
$2^{-(1-c)n/2}$ under the distribution $p_v$ of a nonsignificant vertex
$v,$ a program can succeed with nonnegligible probability only if its
truncated path reaches a significant vertex or stops in one of these two
situations.

To bound the probability of reaching a fixed significant vertex $u,$ the
proof measures the progress of the program toward $u$ by the inner product
of the distributions $p_v$ and $p_u,$ where $v$ is the current vertex. In
detail, let $V_i$ denote the vertex that the truncated path reaches in layer $i,$
and let
\[
  Z_i=\Exp\Biggl[\biggl(\,\sum_{x\in\Fn}p_{V_i}(x)\,p_u(x)\biggr)^{\theta}\,
      \Biggr],
\]
where $\theta\geq1$ is a real parameter and paths that stop before layer $i$
contribute zero. We use a sum in the inner product, which scales the
progress measure of~\cite{GKLR21} by $2^{n\theta}.$ Since $p_{V_0}$ is uniform, we have
$Z_0=2^{-n\theta}.$ If $u$ is a vertex of layer $i,$ on the other hand, then
$Z_i\geq\Prob[V_i=u]\,(\sum_xp_u(x)^2)^\theta
\geq\Prob[V_i=u]\,2^{cn\theta}\,2^{-n\theta}.$ For a suitable $\theta$ of order
$n/\epsilon,$ the authors show that $Z_i$
never exceeds $Z_0$ by more than a factor of $2^{O(\theta)},$ and conclude
that
\[
  \Prob[V_i=u]\leq2^{-cn\theta+O(\theta)}.
\]
The larger the exponent $\theta,$ the stronger this estimate. With $\theta$
of order $n/\epsilon,$ it is the bound $2^{-\Omega(n^2/\epsilon)}$ stated
above, whereas a proof of the conjecture along these lines would need
$\theta$ of order $n/\epsilon^2.$

To see what limits $\theta,$ consider an edge out of $v$ that the truncated
path traverses with positive probability on a sample $(a,b).$ Let $P$ be
$p_v$ with the unusually large point probabilities set to zero as
prescribed by the stopping rule. By Bayes' rule, the conditional
distribution of the unknown vector given that the truncated path traverses
this edge is proportional to $P(x)(1+\epsilon b\chi_a(x)),$ with a
normalizing constant exponentially close to $1.$ The distribution at the
next vertex is a mixture of those on its incoming edges, and therefore by
the convexity of $z^\theta,$ it suffices to bound the counterpart of $Z_i$
for the edges that enter layer $i.$

Before normalization, the inner product $H=\sum_xP(x)p_u(x),$ which is
at most $\sum_xp_v(x)p_u(x),$ changes by the factor
$1+\epsilon b\beta,$ where $\beta$ is the average of $\chi_a(x)$ when $x$ is
drawn from the distribution proportional to $P(x)p_u(x).$ Here we assume
that $H\geq2^{-n},$ since otherwise the inner product for the edge is at
most $4\cdot2^{-n}.$ By the pointwise bound on $P$ and a bound on the
collision probability of $p_u,$ Parseval's identity shows that all but
an exponentially small fraction of the rows $a$ have an exponentially small
$\abs\beta.$ Call the remaining rows \emph{bad}. Whether a row is bad
depends on the product $Pp_u,$ whereas the stopping rule for rows involves
$p_v$ alone. For a bad row, the proof uses the trivial bound
$\abs\beta\leq1,$ so that the factor before normalization is at most
$1+\epsilon.$ Raised to the power $\theta,$ this is a factor of at most
$(1+\epsilon)^\theta\leq e^{\epsilon\theta}.$ Since a uniformly random row
is bad with probability at most $2^{-\Omega(n)},$ the bad rows contribute at
most $2^{-\Omega(n)}e^{\epsilon\theta}$ to the average of the $\theta$th
powers of these factors, which is exponentially small when $\theta$ is at
most a sufficiently small constant times $n/\epsilon.$ Including the
normalization, the authors obtain
\[
  Z_i\leq(1+2^{-c'n})^\theta Z_{i-1}+(4\cdot2^{-n})^\theta,
\]
and iterating over the at most $2^{c'n}$ layers gives the stated bound on
$Z_i.$ As Garg, Kothari, Liu, and Raz emphasize,
this is where their proof departs from the proof for samples without
noise~\cite{Raz17,GRT18}. In that setting, $\epsilon=1,$ a bad row can
double the inner product before normalization, and $\theta$ is accordingly of order $n.$

Thus, the proof charges every bad sample at the largest possible rate, a
factor of $1+\epsilon.$ At this rate, a number of bad samples of order
$n/\epsilon$ allows the inner product to grow by a factor exponential in
$n.$ The conjectured memory bound reflects a second,
statistical effect of the noise, namely, that a sample conveys only
$O(\epsilon^2)$ bits of information about the unknown vector. This is why the
number of samples needed for learning is of order $n/\epsilon^2$ and not
$n/\epsilon.$ A worst-case estimate for each bad sample is blind to this
effect.

The estimate cannot simply be sharpened, however, because the worst case
does occur. To see this, let $W$ be the set of vectors in $\Fn$ whose first
$\lceil n/10\rceil$ coordinates are zero. Call a sample $(a,b)$
\emph{special} if $b=1$ and $a$ is zero outside those coordinates, so that a
special sample is an equation that involves only the first $\lceil
n/10\rceil$ variables and that every vector in $W$ satisfies. A sample is
special with probability $2^{-\lfloor9n/10\rfloor-1}$ if the unknown vector
is not in $W,$ and with $1+\epsilon$ times this probability if it is. Now
consider the program that checks whether the first $m=\lceil
n/\epsilon\rceil$ samples are all special, and let $u$ be the vertex that it
reaches in layer $m$ if they are. This program has only two vertices per
layer. Without truncation, it reaches $u$ with probability at least
$2^{-(\lfloor9n/10\rfloor+1)m},$ which is at least $2^{-n^2/\epsilon}$ for
$n\geq20.$ By Bayes' rule, the posterior distribution at $u,$ again without truncation, assigns to the set $W$ the
probability
\[
  \frac{(1+\epsilon)^m}{(1+\epsilon)^m+2^{\lceil n/10\rceil}-1}>\frac12,
\]
where the inequality holds because $(1+\epsilon)^m\geq2^{\epsilon
m}\geq2^n.$ By the Cauchy--Schwarz inequality, the collision probability
of this distribution is greater than $2^{\lceil n/10\rceil-n}/4.$

The stopping rules can intervene before a significant vertex is reached,
but the obstruction survives for the following choice of parameters. Let
$n$ be a sufficiently large multiple of $80,$ put $B=2^{n/40}$ and $D=B^4,$
and assume that $m\leq2^{n/80},$ as is the case for $\epsilon=1/n,$ for
example. In the notation of~\cite[Section~4]{GKLR21}, take $k'=n/2,$
$\ell'=3n/20,$ $r'=n/40,$ $\gamma=1/2,$ and memory constant $1/25.$
These choices give $\ell=n/40$ and $r=n/80.$ They are admissible because
$3/(25\ln2)<\gamma^2$ and because, by Parseval's identity, the inequality
$k'+2\ell'+2r'\leq n$ ensures the property that their theorem requires of
the matrix. With these parameters, the truncated path stops at a vertex $v$
before the last layer in three cases, namely, when
$2^n\sum_xp_v(x)^2>B^2,$ when $2^np_v(x)>B^3$ for the unknown vector $x,$
and when the next sample has a row $a$ for which the average of $\chi_a(x)$
under $p_v$ is at least $1/B$ in absolute value.

Consider the vertices that the program visits as long as the samples are
special. We claim that at every such vertex $v$ that the truncated path
reaches, the distribution $p_v$ is uniform on $W$ and uniform on the
complement of $W,$ and assigns to $W$ a probability $w\geq1/D.$ This holds
at the start. If $v$ is not significant, then the Cauchy--Schwarz
inequality gives $w\leq B/\sqrt D=1/B,$ so that $2^np_v(x)\leq Dw\leq B^3$
for every $x.$ For a nonzero row $a$ that is zero outside the first $n/10$
coordinates, the average of $\chi_a(x)$ under $p_v$ is $(Dw-1)/(D-1)<1/B,$
and for every other nonzero row, this average is zero. Thus, the truncated
path stops at $v$ only if the next row is zero. It leaves $v$ on a special
sample with probability $(D-1)(1+\epsilon)/2^{n+1}$ if the unknown vector
is in $W,$ and with probability $(D-1-\epsilon)/2^{n+1}$ otherwise. This
proves the claim for the next vertex and shows that each step multiplies
the odds of $W$ by at least $1+\epsilon.$ As before, we would have $w>1/2$
after $m$ steps if no significant vertex had been reached. The truncated
path therefore reaches a significant vertex on this run with probability at
least
\[
  \biggl(\frac{D-1-\epsilon}{2^{n+1}}\biggr)^m
  \geq 2^{-(9n/10+2)m}\geq 2^{-n^2/\epsilon}.
\]
Thus, with these stopping rules, the probability of reaching a given
significant vertex cannot be bounded by $2^{-\Omega(n^2/\epsilon^2)},$
which precludes a direct extension of the union bound to the conjectured
memory threshold.

\subsection{Our proof}\label{subsec:proof}

The example at the end of Section~\ref{subsec:previous} shows that an
individual significant vertex can be far too probable for a union bound over
the vertices. Our proof therefore takes a different route. Instead of stopping the program at significant vertices, we
track the joint distribution of the unknown vector and the current vertex.
This distribution is best pictured as mass in motion, which \emph{retires}
once the program has learned too much about the vector. In place of a
measure of progress toward a fixed vertex, we estimate the mass that retires
in each layer, at all vertices of the layer at once, by a general tool that
we call the forecast lemma. Finally, the memory of the program enters
through an encoding argument for sequences of random rows rather than
through a union bound over the vertices, and the statistical effect of the
noise is captured by an inequality that limits how unbalanced random linear
equations can be on a common large set of vectors. This last ingredient
accounts for the second factor of $1/\epsilon$ in our memory bound. We first
describe the proof of Theorem~\ref{main:parity} and then turn to arbitrary
concept classes.

\subsubsection*{Mass and retirement.}

Fix a branching program of length $\ell$ and width $w$ for learning parity
with noise parameter $\epsilon;$ a learner with bounded memory can be
converted into such a program (Proposition~\ref{prop:learners}). We refer to
the unknown vector as the \emph{target} and denote it by $X,$ reserving $x$
for an arbitrary vector in $\Fn.$ Let $N=2^n$ be the number of possible
targets, and let $M=2^{n/100}.$ We assume that $n\geq1000$ and $\ell\leq M,$
and that $w$ satisfies~\eqref{eq:width}.

For a vertex $v$ and a vector $x,$ let $\total(v,x)$ denote the probability
that $X=x$ and the program reaches $v,$ and let
$\total(v)=\sum_x\total(v,x).$ We regard $\total(v,x)$ as a quantity of
\emph{mass} that sits at the vertex $v$ and has $x$ for its target. All mass
starts out at $v_0,$ the start vertex of the program, and advances by one
layer with every sample. Of the mass at a vertex whose target is $x,$ the
fraction $(1+\epsilon b\chi_a(x))/2^{n+1}$ takes the edge that the program
follows on reading the sample $(a,b).$

We say that a vertex $v$ \emph{shortlists} a vector $x$ if
\[
  \total(v,x)>\frac{M^4}N\total(v),
\]
that is, for $\total(v)>0,$ if the posterior probability of $X=x$ at $v$ exceeds $M^4$ times
the prior probability $1/N.$ The set $L(v)$ of the vectors that $v$
shortlists has at most $N/M^4$ elements. Let $\tau$ denote the first layer
in which the program is at a vertex that shortlists the target, with the
convention that $\tau=\infty$ if this never happens. Mass is \emph{live} as
long as no vertex on its way has shortlisted its target, and \emph{retired}
afterwards. Formally, $\live(v,x)$ is the probability that $X=x,$ the
program reaches $v,$ and $\tau$ is greater than the layer of $v.$ Retired
mass is not discarded. It continues to flow through the program and counts
toward the shortlists of the vertices that it visits. By these definitions,
every vertex $v$ and every vector $x$ satisfy
\begin{equation}\label{eq:intro-flat}
  \live(v,x)\leq\frac{M^4}N\total(v)
\end{equation}
(Lemma~\ref{lem:flat}). In words, a vertex holds little live mass on any
single target. As a consequence, the probability that the program succeeds
and $\tau>\ell$ is at most $M^4/N,$ so that
\[
  \Prob[\text{the program outputs }X]
  \leq\frac{M^4}N+\sum_{t=1}^\ell\Prob[\tau=t]
\]
(Lemma~\ref{lem:success}). The summand $\Prob[\tau=t]$ measures how much
mass retires in layer $t.$ We will show that it is at most $3M^{-3}$ for
every $t,$ which bounds the success probability by
$M^{-96}+3M^{-2}\leq2^{-n/200}.$

\subsubsection*{Forecasts.}

Fix a layer $t.$ For a vertex $v$ in an earlier layer and a vector $x,$ the
\emph{true fraction} is the fraction of the mass at $v$ with target $x$ that
ends up, in layer $t,$ at vertices that shortlist $x.$ A \emph{forecast} is
an attempt to predict the true fractions. Formally, it assigns a number
$\forecast(v,x)\geq0$ to each vector $x$ and each vertex $v$ in layers
$0,1,\ldots,t.$ The forecast lemma (Lemma~\ref{lem:forecast}) turns any
forecast that obeys two rules into an upper bound on $\Prob[\tau=t].$ First,
the forecast must be exact in layer $t.$ That is, a vertex $v$ of this layer
has $\forecast(v,x)=1$ if it shortlists $x,$ and $\forecast(v,x)=0$
otherwise. Second, the forecast must not drift upward as the mass moves
toward layer $t.$ To state this rule, count each unit of the live mass at a
vertex $u$ before layer $t$ with its forecast, which gives
$\sum_x\live(u,x)\forecast(u,x).$ After one more sample, this mass is at
vertices of the next layer, where some of it may retire. Counting each unit, retired or not, with the forecast at its new
vertex must not give more than the previous count plus $\eta\total(u),$
where $\eta\geq0$ is a slack parameter. For such a forecast, the lemma
states that
\begin{equation}\label{eq:intro-forecast}
  \Prob[\tau=t]\leq\frac1N\sum_{x\in\Fn}\forecast(v_0,x)+t\eta.
\end{equation}
The second rule constrains only a sum over the targets. An individual
target's forecast is free to rise as long as the increase is offset by other
targets. The true fractions obey both rules with no slack at all. They are
useless as a forecast, however, because their average at the start vertex is
no smaller than the quantity $\Prob[\tau=t]$ that we are trying to bound.
The value of the lemma lies in the other forecasts that it admits. Such a
forecast may be far from the truth for individual targets and still have a
small average at the start vertex, for an elementary reason.

\subsubsection*{The scan.}

Our forecast is modeled on an exact formula for the true fractions. We
describe it for $\epsilon<2^{-15};$ the remaining noise parameters are
easier to handle and are discussed below. A \emph{fair walk} from a vertex
$u$ of layer $j<t$ follows the program from $u$ to layer $t$ on samples
$(A_{j+1}\st,B_{j+1}\st),\ldots,(A_t\st,B_t\st)$ that are independent and
uniformly random in $\Fn\times\{-1,1\},$ whatever the target. Let
$V_j\st=u,V_{j+1}\st,\ldots,V_t\st$ be the vertices that it visits. Compared
with a fair walk, the mass with target $x$ is $1+\epsilon b\chi_a(x)$ times
as likely to follow the edge for a sample $(a,b).$ Hence, if the program
reaches $u$ with positive probability, then the true fraction for $u$ and
$x$ equals
\begin{equation}\label{eq:intro-exact}
  \Exp\Biggl[\1_{L(V_t\st)}(x)\prod_{i=j+1}^t
     \bigl(1+\epsilon B_i\st\chi_{A_i\st}(x)\bigr)\Biggr],
\end{equation}
where $\1_{L(v)}$ denotes the indicator function of the set $L(v).$ Since a
fair walk is independent of the target, the indicator
in~\eqref{eq:intro-exact} is small on average over $x,$ as the shortlist of any
vertex contains at most an $M^{-4}$ fraction of the vectors. The difficulty
is the product, which can be as large as $(1+\epsilon)^{t-j}.$

The \emph{scan} computes a tamed version of this product. It traverses the
fair walk from $u$ in reverse, from layer $t$ back to layer $j,$ and keeps a
nonnegative function $h$ on $\Fn$ whose values we call \emph{scores}.
Initially, $h=\1_{L(V_t\st)}.$ The product in~\eqref{eq:intro-exact}
acquires a factor at each of the steps $i=t,t-1,\ldots,j+1$ of the walk, and
the scan handles these steps differently, on three counts. To begin with, it
acts only on some of them. At step $i,$ it computes the correlation
\[
  \rho_i=\sum_{x\in\Fn}\live(V_{i-1}\st,x)\,h(x)\,\chi_{A_i\st}(x)
\]
of the row $A_i\st$ with the current scores, where each vector is weighted
by its live mass at the vertex $V_{i-1}\st$ from which the step leads. The
step is \emph{marked} if $\abs{\rho_i}>M^{-4}\total(V_{i-1}\st),$ and an
unmarked step leaves the scores unchanged. Next, a marked step is subject to
the toss of a fair coin. On tails, the step is \emph{skipped}, and the
scores are again unchanged. On heads, the step is \emph{kept}, and the score
of every vector $x$ is multiplied by $1+2\epsilon B_i\st\chi_{A_i\st}(x).$
The two outcomes average to the factor $1+\epsilon B_i\st\chi_{A_i\st}(x)$
of~\eqref{eq:intro-exact}. Lastly, after every step, each score greater than
$M$ is lowered to $M.$ The forecast of the scan is the expected score at the
end. In symbols, $\forecast(u,x)=\Exp[h(x)],$ where $h$ is the function that
the scan from $u$ computes last.

This forecast is exact in layer $t$ by construction. Its average at the
start vertex is small for a reason that has nothing to do with the structure
of the program. Indeed, the scores never exceed $M,$ and they vanish outside
the shortlist of the vertex $V_t\st,$ which has at most $N/M^4$ elements.
Hence,
\[
  \frac1N\sum_{x\in\Fn}\forecast(v_0,x)\leq M^{-3}
\]
(Lemma~\ref{lem:ends}). The second rule holds with a slack that can be
traced to the three features of the scan (Lemma~\ref{lem:slack}). Consider
the first step of a fair walk from $u,$ which the scan processes last.
Given the first sample, the scores before this step are distributed as the
final scores of the scan from the next vertex of the walk, caps included
(Lemma~\ref{lem:basic}\ref{item:basic-cond}). If
this step is unmarked, the factor that the scan leaves out would change the
count for the live mass at $u$ by $\epsilon$ times the correlation computed
at this step, up to sign. By the marking rule, the change is at most
$\epsilon M^{-4}\total(u)$ in absolute value. Here it is essential that the
second rule concerns the live mass in aggregate, because the omitted factor
differs from $1$ by $\epsilon$ for every individual target. If the step is
marked, the coin makes up for the difference in expectation, before the cap is applied. Finally, the cap on
the scores matters only at this step and only for the vectors whose score it
lowers there, which form the \emph{overflow set} of the scan. No score
exceeds $2M$ before the cap is applied, and therefore by the
flatness~\eqref{eq:intro-flat} of the live mass, the cap costs at most
$M^5\total(u)$ times the fraction of the vectors that belong to the overflow
set, which we call its \emph{density}. Define the \emph{overflow
probability} $\omega$ as the largest expected density of the overflow set,
over all vertices $u$ before layer $t.$ Then the forecast lemma gives
\begin{equation}\label{eq:intro-retire}
  \Prob[\tau=t]\leq M^{-3}+t\epsilon M^{-4}+tM^5\omega
\end{equation}
(Corollary~\ref{cor:retire}). Since $t\leq M,$ it remains to show that
$\omega\leq M^{-9}.$

\subsubsection*{Marked steps are rare.}

Overflow means that the kept steps of a scan have raised some score from at
most $1$ to more than $M.$ We bound $\omega$ in two stages.
First, a program of small width rarely produces a scan with many marked
steps. Second, a scan with few marked steps rarely overflows on more than a
tiny set of vectors.

The first stage rests on the observation that the row of a marked step is
far from arbitrary. Indeed, fix a vertex $v$ and a function
$h\colon\Fn\to[0,M].$ Parseval's identity and the
flatness~\eqref{eq:intro-flat} of the live mass imply that at most $M^{14}$
rows $a\in\Fn$ satisfy $\abs{\sum_x\live(v,x)h(x)\chi_a(x)}>M^{-4}\total(v)$
(Lemma~\ref{lem:candidates}). We refer to these rows as \emph{candidates}.
Consequently, given the vertex $V_{i-1}\st$ and the scores at a marked step
$i,$ the row $A_i\st$ is specified by its position in a list of at most
$M^{14}=2^{0.14n}$ candidates, which takes $0.86n$ bits fewer than an
arbitrary row. Since a sequence of random rows is unlikely to be compressible, a scan
should rarely have many marked steps.

There is a circularity to overcome in making this precise. The candidates
for the row of step $i$ are determined by the vertex $V_{i-1}\st$ and the
scores at that step, and the scores depend on the later vertices of the
walk, which may remember the row itself. Our encoding of the sequence of
rows therefore supplies the last vertex $V_t\st$ as side information, along
with the positions of a given number of marked steps, taken in the order in
which the scan meets them. Among these steps, it erases the rows of the
skipped ones, replacing each by its position in the list of candidates.
Knowing the labels and the coin tosses, the decoder begins by recovering
the scores at these steps, working backward from $V_t\st.$ This is possible
because the scores change only at kept
steps, whose rows are not erased. The decoder then recovers the vertices of
the walk and the erased rows, working forward from $u.$ On reaching an
erased row, it has the preceding vertex and the scores in hand and can list
the candidates (Figure~\ref{fig:decode}). This explains the role of the
coins. A skipped step is a marked step at which the update of the scores does not involve the row, and
only such a row can be erased. The side information is where the memory of
the program enters, because the vertex $V_t\st$ takes $\log w$ bits to write
down. Counting the possible encodings, we find that for every positive
integer $K$ and any given labels and coin tosses, the scan along a fair walk
of at most $M$ steps has $K$ or more marked steps with probability at most
\[
  M^K\,w\,2^{-0.86nr}
\]
over the choice of its rows, where $r$ is the number of tails among the
first $K$ coins (Lemma~\ref{lem:rare}; the bound is trivial for $r=0$). In this bound, the $0.86nr$ bits
saved on the erased rows are weighed against the $K\log M+\log w$ bits that
record the positions of $K$ marked steps and the vertex $V_t\st.$ We apply
it with the \emph{mark budget}
\[
  K=\Bigl\lfloor2^{-30}\,\frac n{\epsilon^2}\Bigr\rfloor.
\]
With high probability, at least a quarter of the first $K$ coins come up
tails. It follows that a scan has $K$ or more marked steps with probability
at most $M^{-12},$ provided that $\log w\leq nK/8$
(Proposition~\ref{prop:fewmarks}). Since $nK/8$ is of order
$n^2/\epsilon^2,$ this is the source of the memory bound in
Theorem~\ref{main:parity}.

\subsubsection*{The bias bound.}

It remains to show that a scan is unlikely to have fewer than $K$ marked
steps and yet an overflow set of large density. Let $D$ be the overflow set of a scan, and
let $J$ be the set of its kept steps. For every $x\in D,$ the product of the
factors $1+2\epsilon B_i\st\chi_{A_i\st}(x)$ over $i\in J$ exceeds $M.$
For $D\ne\varnothing,$ taking logarithms, applying the inequality $\ln(1+y)\leq y,$ and averaging
over $x\in D$ gives
\begin{equation}\label{eq:intro-overflow}
  \frac{\ln M}{2\epsilon}<\sum_{i\in J}B_i\st\beta_D(A_i\st)
  \leq\sum_{i\in J}\abs{\beta_D(A_i\st)}
\end{equation}
(Lemma~\ref{lem:overflow}), where $\beta_D(a)$ stands for the average of
$\chi_a(x)$ over $x\in D$ and is called the \emph{bias} of the row $a$ on
$D.$ The left-hand side of~\eqref{eq:intro-overflow} is of order
$n/\epsilon.$ If every kept row could have bias $1$ on $D,$
then~\eqref{eq:intro-overflow} would allow overflow after a number of kept
steps of order $n/\epsilon,$ and we would be back to a memory bound of order
$n^2/\epsilon.$ The example of Section~\ref{subsec:previous} illustrates
this possibility, since the row of every special sample has bias $1$ on the set $W.$ For
random rows, however, such behavior is exceedingly rare on a large set. This
is the content of the following \emph{bias bound}
(Proposition~\ref{prop:bias}). Draw rows $a_1,a_2,\ldots,a_m\in\Fn$
independently and uniformly at random, where $m\leq M.$ With probability at
least $1-M^{-31},$ the inequality
\begin{equation}\label{eq:intro-bias}
  \sum_{i\in J}\abs{\beta_D(a_i)}\leq20\sqrt{n\abs J}
\end{equation}
holds for all sets $D\subseteq\Fn$ of density at least $M^{-12}$ and all
sets $J\subseteq\{1,2,\ldots,m\}$ at once. Thus, the biases of $\abs J$
random rows on a large set add up to at most a quantity of order
$\sqrt{n\abs J},$ as opposed to $\abs J.$ For $\abs J<K,$ the right-hand
side of~\eqref{eq:intro-bias} is less than $20\cdot2^{-15}n/\epsilon,$ which
is smaller than the left-hand side of~\eqref{eq:intro-overflow}. Hence, a
scan that has fewer than $K$ marked steps and whose rows obey the bias bound
has an overflow set of density less than $M^{-12},$ and we conclude that
$\omega\leq M^{-12}+M^{-31}+M^{-12}\leq M^{-9}$
(Proposition~\ref{prop:overflow}).

The bias bound is how our proof captures the statistical effect of the
noise. By~\eqref{eq:intro-overflow} and~\eqref{eq:intro-bias}, overflow on a
large set requires $\Omega(n/\epsilon^2)$ kept steps whenever the bias
bound holds, which explains the second factor of $1/\epsilon$ in the memory
bound. The bias bound does fail for some sequences of rows, such as those
whose first $400n+1$ rows are zero outside the first $\lceil n/10\rceil$
coordinates, like the rows of the special samples of
Section~\ref{subsec:previous}. Indeed, these rows have bias $1$ on $W,$ and
$W$ has density at least $M^{-12}.$ Since~\eqref{eq:intro-retire} requires
of the overflow probability only that it be exponentially small in $n,$ our
proof can afford to disregard such sequences, even though their
probability, which is $2^{-\lfloor9n/10\rfloor(400n+1)}$ for $m>400n,$ is
vastly larger than $2^{-n^2/\epsilon^2}$ when $\epsilon$ is small.

The proof of the bias bound is another encoding argument. For a fixed set
$D$ of density at least $M^{-12},$ Parseval's identity shows that few rows
have a large bias on $D,$ so that the rows of large bias in a sequence could
be named by short indices if the decoder knew $D.$ The difficulty is that
$D$ may depend on the rows, as the overflow set of a scan does, and that
there are far too many sets for a union bound. We therefore describe $D$ by
a \emph{sketch}, which is a tuple of relatively few elements of $D$ on which
the average of $\chi_a$ approximates $\beta_D(a)$ for all rows $a$ at once.
For $c>100n,$ a sketch of length $\lfloor c/2\rfloor,$ which exists by Hoeffding's inequality when the
required accuracy is of order $\sqrt{n/c},$ costs at most $cn/2$ bits and lets each
of $c$ rows of large bias be specified with $0.13n$ bits. The outcome is
that with high probability, for every large set $D$ and every $c,$ the $c$th
largest of the numbers
$\abs{\beta_D(a_1)},\abs{\beta_D(a_2)},\ldots,\abs{\beta_D(a_m)}$ is at most
$10\sqrt{n/c},$ and~\eqref{eq:intro-bias} follows by summing over $c.$

\subsubsection*{The scan without coins.}

The scan described above requires $\epsilon\leq1/2,$ so that the factors
$1+2\epsilon B_i\st\chi_{A_i\st}(x)$ are nonnegative, and we use it for
$\epsilon<2^{-15}.$ In the remaining range, a simpler version suffices.
Whenever a step is marked, the \emph{scan without coins} multiplies every
score by $1+\epsilon,$ the largest value that a factor
in~\eqref{eq:intro-exact} can take. Before capping, such a step can only help with the
second rule of the forecast lemma, and overflow now requires more than $(\ln
M)/\epsilon$ marked steps. Since the update at a marked step does not involve the row,
the encoding argument can erase the rows of all the marked steps whose positions it records, which makes the
bias bound unnecessary (Proposition~\ref{prop:large}). In effect, the scan
without coins proceeds as though the label of every marked step worked in
favor of every target. This is the worst-case accounting of
Section~\ref{subsec:previous} in the language of our framework, and
correspondingly it gives a memory lower bound of order $n^2/\epsilon$ for
every $\epsilon.$ For $\epsilon\geq2^{-15},$ where $n^2/\epsilon$ and
$n^2/\epsilon^2$ differ by at most a constant factor, this is a bound of the
order that we seek.

\subsubsection*{Arbitrary concept classes.}

Let $F\in\{-1,1\}^{\Acal\times\Xcal}$ be an arbitrary matrix. The framework
of mass and retirement, the forecast lemma, and the scan are developed in
Sections~\ref{sec:mass} and~\ref{sec:scan} for the learning problem of $F,$
with $F(a,x)$ in place of $\chi_a(x).$ What is specific to parities in the
proof above is Parseval's identity, which we used once to show that the row
of a marked step has few candidates, and again to prove the bias bound. For
a general matrix, a hypothesis on $F$ takes the place of Parseval's
identity. Call a distribution $p$ on $\Xcal$ \emph{$\lambda$-flat} if it
assigns no column a probability greater than $\lambda/\abs\Xcal,$ and define
the bias of a row $a$ under $p$ as $\beta_p(a)=\sum_xp(x)F(a,x).$ We say
that $F$ \emph{has few biased rows with parameters $(\kappa,\nu,\alpha)$}
if, whenever $p$ is $2^\nu$-flat, the rows $a$ with
$\abs{\beta_p(a)}>2^{-\alpha}$ make up at most a $2^{-\kappa}$ fraction of
all rows (Definition~\ref{def:few}). Our lower bound for such matrices,
Theorem~\ref{thm:general}, states that for $\kappa,\nu,\alpha\geq1000,$ learning with noise requires either
memory of order $\kappa\nu/\epsilon^2$ or
$2^{\Omega(\min\{\kappa,\nu,\alpha\})}$ samples. Parities are an example,
with all three parameters of order $n,$ by Parseval's identity.

With $M=2^{\nu/100},$ the candidates are few by assumption. Indeed, since
the live mass is flat, the distribution proportional to $\live(v,\cdot)h$ is
$2^\nu$-flat whenever the sum $\sum_x\live(v,x)h(x)$ exceeds $M^{-4}\total(v),$
and there are no candidates otherwise. In the former case, at most a
$2^{-\kappa}$ fraction of the rows have a bias greater than $2^{-\alpha}$ in
absolute value under this distribution. The hypothesis is silent on the rows
whose bias is smaller, and the marking rule must change accordingly. Step
$i$ of a scan is now marked if
$\abs{\rho_i}>2^{-\alpha}\sigma_i+M^{-4}\total(V_{i-1}\st),$ where
$\sigma_i=\sum_x\live(V_{i-1}\st,x)h(x).$ In particular, the bias
$\rho_i/\sigma_i$ of the row of a marked step exceeds $2^{-\alpha}$ in
absolute value. This change has a price, because an unmarked step may now
inflate the count in the forecast lemma by a factor of
$1+\epsilon2^{-\alpha}$ in addition to the previous slack. The general form of the lemma allows for such
growth, at the cost of a multiplier $(1+\epsilon2^{-\alpha})^t$ on the
right-hand side of~\eqref{eq:intro-forecast}, which is at most a constant
for the layers $t$ under consideration.

The bias bound is a different matter, because our argument for parities
breaks down. Every element of a sketch takes $\log\abs\Xcal$ bits to record,
and the $\kappa$ bits gained from an erased row need not cover this expense,
as the hypothesis need not give $\log\abs\Xcal=O(\kappa).$ Our substitute is an
inequality for the sum of the squared biases that holds for all flat
distributions at once (Proposition~\ref{prop:squares}). Fix $2\leq\mu\leq\nu$ and draw rows
$a_1,a_2,\ldots,a_m$ independently and uniformly at random, where
$m\leq2^{\min\{\kappa,\alpha\}/100}.$ With
probability at least $1-2^{-\kappa\mu/4},$ every $2^\mu$-flat distribution
$p$ satisfies
\[
  \sum_{i=1}^m\beta_p(a_i)^2\leq13\mu.
\]
The right-hand side is the same for any number of rows. By the
Cauchy--Schwarz inequality, this result implies a counterpart
of~\eqref{eq:intro-bias} with $\nu$ in place of $n.$ Its proof is an entropy
argument. Starting from the uniform distribution, we construct a sequence of
$2^\mu$-flat distributions, each of which has the largest entropy subject to
constraints, all of which $p$ meets, that force a bias on every row in a
growing set. Each distribution in the sequence is determined by the rows
in this set and the biases forced on them, and an encoding argument
therefore shows that, with high probability, few of the other rows
$a_i$ are biased under it. Hence, as long as $p$ has many rows of
large bias, one of them is nearly unbiased under the current distribution,
and forcing a bias on it lowers the entropy by at least a constant times
the square of that bias (Lemma~\ref{lem:cost}). Since no
$2^\mu$-flat distribution has entropy more than $\mu$ bits short of the
maximum, the squared biases sum to at most a quantity of order $\mu.$

To derive Theorem~\ref{main:rect} from Theorem~\ref{thm:general}, we show
that the rectangle condition with parameters $(k,d,r)$ guarantees few biased
rows, with parameters $(k+r_0-1,d+r_0,r_0)$ for $r_0=\lfloor r/4\rfloor$
(Proposition~\ref{prop:rectfew}). The rectangle condition concerns uniform
distributions on large sets of rows and columns, and an averaging argument
extends it to distributions of comparable flatness (Lemma~\ref{lem:sets}).
To gain the remaining factor of $2^{r_0}$ in flatness, we write a
$2^{k+r_0}$-flat distribution on the rows as the difference of a
$2^{k-1}$-flat distribution and the uniform distribution, both scaled by
about $2^{r_0},$ and likewise for the columns. Expanding the average of $F$
accordingly multiplies the error $2^{-r}$ by about $2^{2r_0},$ which leaves
an error of at most $2^{-r_0}$ (Lemma~\ref{lem:mixing}). The terms $r$ that
accompany $k$ and $d$ in Theorem~\ref{main:rect} originate in this step.

\subsubsection*{Sparse parities and optimality.}

Theorem~\ref{main:sparse} is an application of Theorem~\ref{main:rect}. We
verify the rectangle condition for sparse targets, with $k$ of order
$ng/2^g$ and with $d$ and $r$ of order $sg,$ using a bound on the even
moments of the biases $\beta_D(a)$ for a set $D$ of vectors with exactly $s$
ones (Lemma~\ref{lem:moment}), or Parseval's identity alone when $n/s<2^{g+4}.$
For sparse rows, the roles of $k$ and $d$ are interchanged. To prove Theorem~\ref{main:sharp}, we
construct a matrix whose entries are independent random signs with a slight
bias (Lemma~\ref{lem:matrix}). Every column receives a \emph{name}, which is
a string of about $\log\abs\Xcal$ signs, with different names for different
columns. The rows are divided into groups, one for each position in a name,
and the expectation of an entry in the $j$th group is $2^{-r-1}$ times the
$j$th sign in the name of its column. This signal accounts for at most half
of the average $2^{-r}$ that the rectangle condition with parameters
$(k,d,r)$ allows, and the random fluctuations are likely to stay within the
other half. Nevertheless, the signal lets a
learner with very little memory read off the name of the unknown column one
sign at a time, which takes a number of samples of order $4^r/\epsilon^2$ up
to a factor polynomial in $\log\abs\Xcal.$ Moreover, since the entries are
independent and nearly unbiased, the matrix can be chosen so that any two of
its columns differ in at least a quarter of the rows. A learner can
therefore identify the unknown column from few samples by comparing how well
the columns agree with the labels. To stay within the memory bound of
Theorem~\ref{main:sharp}\ref{item:sharp-few}, it does so in stages,
reducing the number of remaining columns at each stage.

\subsection{AI statement}\label{subsec:ai}

The authors have worked on this problem since October 2026 using OpenAI's
GPT-6 Astra models, eventually building a complete proof with the assistance
of GPT-6.3 Astra. Anthropic's Claude Fable 5.2 model was used for literature
exploration and for the editorial polishing of a preliminary manuscript. The
authors assume full responsibility for the content of this paper, including
its mathematical validity and bibliographic attributions.

\section{Preliminaries}\label{sec:preliminaries}

This section establishes notation and provides the necessary background on
learning problems and branching programs.

\subsection{General notation}\label{subsec:notation}

We write $\log$ for the binary logarithm and $\ln$ for the
natural logarithm, and we put $y_+=\max\{y,0\}$ for a real number $y.$ We
measure the length of a description in bits by the binary logarithm of the
number of possible descriptions. An
empty product has value $1.$ Real functions on a common domain are added,
multiplied, and compared pointwise. We write $\Prob$ and $\Exp$ for
probability and expectation, respectively, and $\1_E$ for the indicator of
an event $E.$ For a subset $S$ of a set that is clear from the context,
$\1_S$ denotes the indicator function of $S,$ which takes the value $1$ on
$S$ and the value $0$ elsewhere.

For a positive integer $n,$ we let $\Fn$ denote the vector space of $n$-bit
vectors over the two-element field $\F_2.$ For $a,x\in\Fn,$ define
\begin{align*}
  \langle a,x\rangle&=a_1x_1+a_2x_2+\cdots+a_nx_n\in\F_2,\\
  \chi_a(x)&=(-1)^{\langle a,x\rangle}\in\{-1,1\}.
\end{align*}
The functions $\chi_a$ are the \emph{parities}. They obey the
orthogonality relation
\begin{equation}\label{eq:orthogonality}
  \sum_{a\in\Fn}\chi_a(y)=
  \begin{cases}
    2^n&\text{if }y=0,\\
    0&\text{otherwise}
  \end{cases}
\end{equation}
for every $y\in\Fn.$ Indeed, if $y\ne0,$ then flipping a coordinate of $a$
in which $y$ is $1$ changes the sign of $\chi_a(y),$ so that the terms of
the sum cancel in pairs. Since $\chi_a(x)\chi_a(x')=\chi_a(x+x'),$ expanding
the square below and applying~\eqref{eq:orthogonality} yields Parseval's
identity, which we will use in the following form.

\begin{fact}[Parseval's identity]\label{fact:parseval}
Let $n\geq1$ be an integer. Then every function $\phi\colon\Fn\to\mathbb R$
satisfies
\[
  \sum_{a\in\Fn}\biggl(\,\sum_{x\in\Fn}\phi(x)\chi_a(x)\biggr)^2
  =2^n\sum_{x\in\Fn}\phi(x)^2.
\]
In particular, for every $\delta>0,$ at most
$2^n\sum_x\phi(x)^2/\delta^2$ vectors $a\in\Fn$ satisfy
$\abs{\sum_x\phi(x)\chi_a(x)}>\delta.$
\end{fact}

We will also need the following standard concentration bound, due to
Hoeffding~\cite[Theorem~2]{Hoe63}.

\begin{fact}[Hoeffding's inequality]\label{fact:hoeffding}
Let $Z_1,Z_2,\ldots,Z_m$ be independent random variables with values in
$[-1,1],$ and let $\overline Z=\frac1m(Z_1+Z_2+\cdots+Z_m).$ Then for every
$\delta>0,$
\[
  \Prob\bigl[\,\overline Z-\Exp\overline Z\geq\delta\bigr]
  \leq e^{-m\delta^2/2},
\]
and likewise
$\Prob[\,\overline Z-\Exp\overline Z\leq-\delta]\leq e^{-m\delta^2/2}.$
\end{fact}

\subsection{Learning problems}\label{subsec:learning}

Following Raz~\cite{Raz17}, we represent a learning problem by a matrix.
Let $F\in\{-1,1\}^{\Acal\times\Xcal}$ be a matrix with rows indexed by a
finite nonempty set $\Acal$ and columns indexed by a finite nonempty set $\Xcal,$ and let
$\epsilon\in(0,1)$ be a real number, which we call the \emph{noise
parameter}. We write $F(a,x)$ for the entries of $F.$ We refer to the
elements of $\Acal$ as \emph{rows} and to the elements of $\Xcal$ as
\emph{targets}, and we let $N=\abs\Xcal$ denote the number of targets
throughout the paper. The \emph{learning problem of $F$ with noise
parameter $\epsilon$} is defined by the following experiment. The
\emph{target} $X$ is a uniformly random element of $\Xcal.$ A learner
receives \emph{samples} $(A_1,B_1),(A_2,B_2),\ldots$ from
$\Acal\times\{-1,1\},$ one at a time, and seeks to output $X.$ Conditioned
on $X=x,$ the samples are independent, and each of them equals $(a,b)$
with probability
\begin{equation}\label{eq:law}
  \law ab.
\end{equation}
Thus, the \emph{row} $A_i$ of a sample is uniformly random in $\Acal,$ and
its \emph{label} $B_i$ equals $F(A_i,X)$ with probability $(1+\epsilon)/2.$
In the language of learning theory, the columns of $F$ are the concepts of a
class, a row is a question that can be asked about a concept, and $F(a,x)$
is the answer to the question $a$ for the concept $x.$ A sample then
reports the answer to a random question about the unknown concept, and the
reported answer is wrong with probability $(1-\epsilon)/2.$

The problem of central interest in this paper is \emph{learning parity
with noise}. For a positive integer $n,$ it is the learning problem of the
matrix with $\Acal=\Xcal=\Fn$ and $F(a,x)=\chi_a(x).$ In this problem, a
sample $(a,b)$ amounts to a random linear equation over $\F_2$ in the
unknown vector $X,$ namely, $\langle a,X\rangle=0$ if $b=1$ and
$\langle a,X\rangle=1$ if $b=-1,$ and this equation is correct with
probability $(1+\epsilon)/2.$

For a probability distribution $p$ on $\Xcal,$ the \emph{bias} of a row
$a\in\Acal$ under $p$ is
\[
  \beta_p(a)=\sum_{x\in\Xcal}p(x)F(a,x),
\]
a number in $[-1,1].$ In words, $\beta_p(a)$ is the average answer to the
question $a$ when the target is drawn from $p.$ When $p$ is the uniform
distribution on a set $D\subseteq\Xcal,$ we write $\beta_D(a)$ for
$\beta_p(a)$ and speak of the bias of $a$ on $D.$ The \emph{density} of $D$
is $\abs D/N.$

\subsection{Branching programs and learners}\label{subsec:programs}

Fix a learning problem with rows $\Acal$ and targets $\Xcal.$ As in Raz's
work~\cite{Raz16}, we model a learner with bounded memory by a branching
program.

\begin{definition}[Branching program]\label{def:bp}
Let $\ell\geq1$ and $w\geq1$ be integers. A \emph{branching program} of
\emph{length} $\ell$ and \emph{width} $w$ consists of the following.
\begin{enumerate}
\item A set of \emph{vertices}, arranged in \emph{layers}
$0,1,\ldots,\ell.$ Layer $0$ consists of a single vertex $v_0,$ called the
\emph{start vertex}, and every other layer has at most $w$ vertices. The
layers are disjoint, and we write $\layer(v)$ for the layer of a vertex
$v.$
\item A \emph{transition function}, which assigns to every vertex $v$ in
layers $0,1,\ldots,\ell-1$ and every sample $(a,b)\in\Acal\times\{-1,1\}$ a
vertex $\nxt(v,a,b)$ of layer $\layer(v)+1.$
\item An \emph{output} $\outp(v)\in\Xcal$ for every vertex $v$ of layer
$\ell.$
\end{enumerate}
\end{definition}

A branching program reads the samples $(A_1,B_1),\ldots,(A_\ell,B_\ell)$ in
order. It starts at $v_0,$ and when it is at a vertex $v$ and reads a
sample $(a,b),$ it moves to $\nxt(v,a,b).$ Its \emph{path} is thus the
sequence of vertices $V_0,V_1,\ldots,V_\ell$ given by
\[
  V_0=v_0,\qquad V_i=\nxt(V_{i-1},A_i,B_i)\quad(1\leq i\leq\ell).
\]
After the last sample, the program outputs $\outp(V_\ell),$ and it
\emph{succeeds} if $\outp(V_\ell)=X.$ For a vertex $v,$ we say that
\emph{the path reaches $v$} if $V_i=v,$ where $i=\layer(v).$ An \emph{edge}
is a triple $(v,a,b)$ of a vertex $v$ in layers $0,1,\ldots,\ell-1$ and a
sample $(a,b);$ it leads from $v$ to $\nxt(v,a,b).$ Every such vertex $v$
has $2\abs\Acal$ outgoing edges, and we write $\inn(v)$ for the set of
edges that lead to a vertex $v.$ A sum over $(a,b)$ ranges over all
samples $(a,b)\in\Acal\times\{-1,1\},$ unless a restriction is indicated.
All random variables in this paper are
defined on a common probability space, which contains the target, the
samples, and the path of the program under consideration.

A branching program is deterministic and reads exactly $\ell$ samples. Our
lower bounds hold in a more general model, in which the learner may use
randomness and may stop early. A \emph{learner} that \emph{reads at most
$\ell$ samples} and \emph{has $w$ memory states} operates as follows. At
each time $i\in\{0,1,\ldots,\ell\},$ unless it has stopped earlier, the
learner is in one of $w$ memory states; at time $0,$ it is in a fixed one
of them. At each time $i<\ell$ at which it has not stopped, the learner
either stops and outputs an element of $\Xcal,$ or reads the sample
$(A_{i+1},B_{i+1})$ and moves to a memory state for time $i+1.$ At time
$\ell,$ it stops and outputs an element of $\Xcal.$ The decision to stop
and the output may depend on the time, on the current memory state, and on
fresh random bits; the new memory state may depend, in addition, on the
sample read. The random bits used at each time are independent of the
target, of the samples, and of the random bits used at other times. The
learner \emph{succeeds} if it outputs $X.$ We say that a learner \emph{has
$s$ bits of memory} if it has at most $2^s$ memory states.

The next proposition shows that randomness and early stopping add little
power.

\begin{proposition}\label{prop:learners}
Let $\ell\geq1$ and $w\geq1$ be integers. For every learner that reads at
most $\ell$ samples and has $w$ memory states, there is a branching program
of length $\ell$ and width at most $\min\{w+N,(\ell+1)w\}$ that succeeds
with at least the same probability.
\end{proposition}

\begin{proof}
We first remove the randomness. For each time $i,$ independently draw
in advance all the fresh random bits that the learner may use at that
time. With these bits fixed, the decision to stop and the output depend
only on the time and memory state. In the case of a move, the new state
may also depend on the sample read. Averaging over the bits recovers
the original distribution of the learner's behavior. Hence, the learner's
success probability is the average of the success probabilities of deterministic learners
that read at most $\ell$ samples and have $w$ memory states. At least one
of these deterministic learners succeeds with at least the same
probability as the original learner.

It remains to convert a deterministic learner into a branching program,
and we give two constructions. In both, layer $0$ consists of the learner's
memory state at time $0,$ and every layer $i\in\{1,2,\ldots,\ell\}$
contains a vertex for each of the learner's $w$ memory states at time $i,$
with the transitions and the outputs at time $\ell$ taken from the learner.
The constructions differ in how they handle a learner that stops at a time
$i<\ell,$ since the program must go on to read all $\ell$ samples. In the
first construction, each of the layers $1,2,\ldots,\ell$ contains an
additional vertex for every $y\in\Xcal.$ A learner that stops at time $i$
with output $y$ moves to the vertex for $y$ in layer $i+1,$ whatever the
sample, and then to the vertex for $y$ in each subsequent layer; in layer
$\ell,$ the output of this vertex is $y.$ The resulting program has width
at most $w+N.$ In the second construction, every layer
$j\in\{1,2,\ldots,\ell\}$ contains an additional vertex for every pair
$(q,i)$ of a memory state $q$ and a time $i<j.$ A learner that stops at
time $i$ in the memory state $q$ moves to the vertex for $(q,i)$ in layer
$i+1,$ and then to the vertex for $(q,i)$ in each subsequent layer; in
layer $\ell,$ the output of this vertex is the element that the learner
outputs when it stops at time $i$ in the state $q,$ or an arbitrary element if it does not stop there. The resulting program
has width at most $w+\ell w.$ Each of the two programs succeeds exactly
when the learner does.
\end{proof}

We close this section with a bound on the success probability of a learner
in terms of the number of samples alone. It shows that, whatever the matrix
and the learner's memory, constant success probability requires
$\Omega((\log N)/\epsilon^2)$ samples as $N$ grows.

\begin{proposition}\label{prop:samples}
Let $F\in\{-1,1\}^{\Acal\times\Xcal}$ be a matrix, let $\epsilon\in(0,1),$
and let $\ell\geq1$ be an integer. Then in the learning problem of $F$ with
noise parameter $\epsilon,$ every learner that reads at most $\ell$
samples, with any number of memory states, succeeds with probability at
most
\[
  \sqrt{\frac{(1+\epsilon^2)^\ell}{N}}.
\]
\end{proposition}

\begin{proof}
By the first paragraph of the proof of Proposition~\ref{prop:learners}, we
may assume that the learner is deterministic. Its output is then a
function $\psi$ of the first $\ell$ samples. Let $(A_i\st,B_i\st),$ for
$i=1,2,\ldots,\ell,$ be uniformly random elements of
$\Acal\times\{-1,1\}$ that are independent of one another and of $X.$
By~\eqref{eq:law}, conditioned on $X=x,$ the first $\ell$ samples take any
given values $(a_1,b_1),\ldots,(a_\ell,b_\ell)$ with probability
$\prod_{i=1}^\ell(1+\epsilon b_iF(a_i,x))$ times the probability with
which the uniformly random pairs take these values. Hence, letting
\[
  \Lambda=\prod_{i=1}^\ell\bigl(1+\epsilon B_i\st F(A_i\st,X)\bigr)
\]
and letting $E$ be the event that
$\psi((A_1\st,B_1\st),\ldots,(A_\ell\st,B_\ell\st))=X,$ we obtain
\[
  \Prob[\text{the learner outputs }X]=\Exp[\1_E\Lambda]
  \leq\sqrt{\Prob[E]\Exp[\Lambda^2]},
\]
where the second step is the Cauchy--Schwarz inequality. Since the pairs
$(A_i\st,B_i\st)$ are independent of the uniformly random target $X,$ we
have $\Prob[E]=1/N.$ Conditioned on $X$ and on the rows $A_i\st,$ the labels
$B_i\st$ are independent and uniformly random in $\{-1,1\},$ so that each
factor $(1+\epsilon B_i\st F(A_i\st,X))^2$ of $\Lambda^2$ has expectation
$1+\epsilon^2.$ Therefore, $\Exp[\Lambda^2]=(1+\epsilon^2)^\ell.$
\end{proof}

\section{Mass and forecasts}\label{sec:mass}

This section develops the framework for our lower bounds. We view the joint
distribution of the target and the path of a branching program as mass that
flows through the program, from one layer to the next. We show that a
program can succeed, apart from probability $M^4/N,$ only on mass that has,
somewhere along the way, reached a vertex at which its target is unusually
likely (Lemma~\ref{lem:success}). We then give a method for bounding the
amount of mass that does so in any given layer, the forecast lemma
(Lemma~\ref{lem:forecast}). The results of this section hold for every
matrix.

Throughout this section and the next, we fix a matrix
$F\in\{-1,1\}^{\Acal\times\Xcal}$ with $N=\abs\Xcal$ targets, a noise
parameter $\epsilon\in(0,1),$ and a branching program of length $\ell$ for
the learning problem of $F$ with noise parameter $\epsilon.$ We also fix a
real number $M\geq1,$ which sets the thresholds in our definitions. For
parities, we will take $M=2^{n/100}.$

\subsection{The flow of mass}\label{subsec:total}

By \emph{mass} we mean probability in the experiment of
Section~\ref{subsec:programs}. For a vertex $v$ and a target $x\in\Xcal,$
let
\begin{align*}
  \total(v,x)&=\Prob[X=x\text{ and the path reaches }v],\\
  \total(v)&=\sum_{x\in\Xcal}\total(v,x).
\end{align*}
Thus, $\total(v)$ is the probability that the path reaches $v.$ We think of
$\total(v,x)$ as the amount of mass with target $x$ at the vertex $v.$ This
mass enters the program at the start vertex and flows along the edges
according to the following rule.

\begin{lemma}[Flow of total mass]\label{lem:flowtotal}
\leavevmode
\begin{enumerate}
\item\label{item:total-start}
$\total(v_0,x)=1/N$ for every target $x.$
\item\label{item:total-flow}
For every vertex $v$ in layers $1,2,\ldots,\ell$ and every target $x,$
\[
  \total(v,x)=\sum_{(u,a,b)\in\inn(v)}\total(u,x)\cdot\law ab.
\]
\item\label{item:total-sum}
In every layer, the masses $\total(v)$ of the vertices $v$ of that layer
sum to $1.$
\end{enumerate}
\end{lemma}

\noindent
In words, the mass with target $x$ at a vertex $u$ splits among the
$2\abs\Acal$ outgoing edges of $u,$ and the edge $(u,a,b)$ carries the
fraction~\eqref{eq:law} of it.

\begin{proof}[Proof of Lemma~\ref{lem:flowtotal}]
Part~\ref{item:total-start} holds because $X$ is uniformly random and the
path starts at $v_0.$ For~\ref{item:total-flow}, let $i=\layer(v).$ The
event that $X=x$ and $V_i=v$ is the disjoint union, over the edges
$(u,a,b)\in\inn(v),$ of the events that $X=x,$ $V_{i-1}=u,$ and
$(A_i,B_i)=(a,b).$ Conditioned on $X=x,$ the sample $(A_i,B_i)$ is
independent of the samples before it, which determine $V_{i-1},$ and it
equals $(a,b)$ with probability~\eqref{eq:law}.
Part~\ref{item:total-sum} holds because the path reaches exactly one vertex
of each layer.
\end{proof}

\subsection{Shortlists and live mass}\label{subsec:live}

We now single out, at each vertex, the targets that hold much more than
their share of the mass.

\begin{definition}[Shortlist]\label{def:shortlist}
The \emph{shortlist} of a vertex $v$ is the set
\[
  L(v)=\Bigl\{x\in\Xcal:\total(v,x)>\frac{M^4}{N}\total(v)\Bigr\}.
\]
We say that $v$ \emph{shortlists} a target $x$ if $x\in L(v).$
\end{definition}

Equivalently, a vertex $v$ with $\total(v)>0$ shortlists $x$ when the
posterior probability of $X=x,$ given that the path reaches $v,$ exceeds
$M^4$ times the prior probability $1/N.$ Since the masses $\total(v,x)$ sum
to $\total(v),$ every vertex $v$ satisfies
\begin{equation}\label{eq:listsize}
  \abs{L(v)}\leq\frac{N}{M^4}.
\end{equation}
Moreover, $L(v_0)=\varnothing$ by
Lemma~\ref{lem:flowtotal}\ref{item:total-start}, since $M\geq1.$

Let $\tau$ be the least $i\in\{0,1,\ldots,\ell\}$ such that $V_i$
shortlists $X,$ with $\tau=\infty$ if there is no such $i.$ Since
$L(v_0)=\varnothing,$ we have $\tau\geq1.$ For a vertex $v$ and a target
$x,$ let
\[
  \live(v,x)=\Prob[X=x,\text{ the path reaches }v,\text{ and }
                   \tau>\layer(v)].
\]
This is the \emph{live} part of the mass $\total(v,x).$ The remaining part,
$\total(v,x)-\live(v,x),$ is \emph{retired}. Live mass obeys the following
counterpart of Lemma~\ref{lem:flowtotal}.

\begin{lemma}[Flow of live mass]\label{lem:flowlive}
\leavevmode
\begin{enumerate}
\item\label{item:live-start}
$\live(v_0,x)=1/N$ for every target $x.$
\item\label{item:live-flow}
For every vertex $v$ in layers $1,2,\ldots,\ell$ and every target $x,$
\[
  \live(v,x)=
  \begin{cases}
    0&\text{if }x\in L(v),\\[4pt]
    \displaystyle\sum_{(u,a,b)\in\inn(v)}\live(u,x)\cdot\law ab
     &\text{if }x\notin L(v).
  \end{cases}
\]
\item\label{item:live-retire}
For every $t\in\{1,2,\ldots,\ell\},$
\[
  \Prob[\tau=t]=\sum_{u:\,\layer(u)=t-1}\;\sum_{x\in\Xcal}\live(u,x)
  \sum_{(a,b):\,x\in L(\nxt(u,a,b))}\law ab.
\]
\end{enumerate}
\end{lemma}

\noindent
In words, live and retired mass flow alike, by the rule of
Lemma~\ref{lem:flowtotal}. Live mass with target $x$ \emph{retires} when it
arrives at a vertex that shortlists $x,$ and retired mass stays retired.
Part~\ref{item:live-retire} states that $\Prob[\tau=t]$ is the amount of
mass that retires in layer $t.$ Shortlists are computed from the total
mass, live and retired together.

\begin{proof}[Proof of Lemma~\ref{lem:flowlive}]
Part~\ref{item:live-start} holds because $\tau\geq1.$
For~\ref{item:live-flow} and~\ref{item:live-retire}, let
$i\in\{1,2,\ldots,\ell\}.$ By the definition of $\tau,$
\begin{align*}
  \{\tau>i\}&=\{\tau>i-1\}\cap\{X\notin L(V_i)\},\\
  \{\tau=i\}&=\{\tau>i-1\}\cap\{X\in L(V_i)\}.
\end{align*}
The event $\tau>i-1$ is determined by $X$ and the samples before
$(A_i,B_i).$ Hence, exactly as in the proof of
Lemma~\ref{lem:flowtotal}\ref{item:total-flow}, every vertex $v$ of layer
$i$ and every target $x$ satisfy
\begin{equation}\label{eq:arrival}
  \Prob[X=x,\ V_i=v,\ \tau>i-1]
  =\sum_{(u,a,b)\in\inn(v)}\live(u,x)\cdot\law ab.
\end{equation}
If $x\notin L(v),$ the left-hand side of~\eqref{eq:arrival} is
$\live(v,x).$ If $x\in L(v),$ then $\live(v,x)=0$ by the definition of
$\tau.$ This proves~\ref{item:live-flow}. Taking $i=t$ and summing~\eqref{eq:arrival}
over the vertices $v$ of layer $t$ and the targets $x\in L(v),$ and then
grouping the edges by the vertex $u$ that they leave, we
obtain~\ref{item:live-retire}.
\end{proof}

It is helpful to picture the mass as made up of particles, each of which
carries a target $x,$ sits at a vertex $v,$ and is either live or retired.
The future of a particle depends only on these three attributes: its next
sample depends only on $x,$ its next vertex only on $v$ and that sample,
and its next status only on its current status, on $x,$ and on the next
vertex. Lemmas~\ref{lem:flowtotal} and~\ref{lem:flowlive} are the equations
of motion of the particles.

The reason for distinguishing live from retired mass is the following
property: at every vertex, no single target holds more than an $M^4/N$
fraction of the mass in live form.

\begin{lemma}[Live mass is flat]\label{lem:flat}
For every vertex $v$ and every target $x,$
\[
  \live(v,x)\leq\frac{M^4}{N}\total(v).
\]
\end{lemma}

\begin{proof}
If $x\in L(v),$ then $\live(v,x)=0$ because on the event that $X=x$ and the
path reaches $v,$ the vertex $v$ shortlists $X,$ which forces
$\tau\leq\layer(v).$ If $x\notin L(v),$ then
$\live(v,x)\leq\total(v,x)\leq(M^4/N)\total(v)$ by the definition of $L(v).$
\end{proof}

As a consequence, a program succeeds on live mass with probability at
most $M^4/N.$

\begin{lemma}[Success requires retirement]\label{lem:success}
The success probability of the program satisfies
\[
  \Prob[\outp(V_\ell)=X]\leq\frac{M^4}{N}+\Prob[\tau\leq\ell].
\]
\end{lemma}

\begin{proof}
The success probability is $\sum_v\total(v,\outp(v)),$ where the sum is
over the vertices $v$ of layer $\ell.$ Split each term into its live part
and its retired part. By Lemma~\ref{lem:flat}, the live part
$\live(v,\outp(v))$ is at most $(M^4/N)\total(v),$ and these bounds sum to
$M^4/N$ by Lemma~\ref{lem:flowtotal}\ref{item:total-sum}. The retired part
of the term for $v$ is at most $\sum_x(\total(v,x)-\live(v,x)),$ which is
all of the retired mass at $v.$ Summed over the vertices of layer $\ell,$
this is $\Prob[\tau\leq\ell].$
\end{proof}

Thus, apart from probability $M^4/N,$ a program can succeed only on mass
that has retired. Since
$\Prob[\tau\leq\ell]=\sum_{t=1}^\ell\Prob[\tau=t],$ a lower bound will
follow once we show that little mass retires in each layer.

\subsection{Forecasts}\label{subsec:forecasts}

Fix a layer $t\in\{1,2,\ldots,\ell\}$ for the remainder of this section and
throughout Section~\ref{sec:scan}. We now develop a method for bounding
$\Prob[\tau=t],$ the mass that retires in layer $t.$ Consider the mass with
target $x$ at a vertex $v$ in a layer before $t.$ Some fraction of it will,
in layer $t,$ be at a vertex that shortlists $x.$ A forecast is a guess at
this fraction.

\begin{definition}[Forecast]\label{def:forecast}
A \emph{forecast} is an assignment of a real number $\forecast(v,x)\geq0$
to every vertex $v$ in layers $0,1,\ldots,t$ and every target $x.$ The
\emph{prediction} of a forecast in layer $j\in\{0,1,\ldots,t\}$ is
\[
  P_j=\sum_{v:\,\layer(v)=j}\;\sum_{x\in\Xcal}\live(v,x)\forecast(v,x).
\]
\end{definition}

The prediction in layer $j$ estimates the amount of mass that will retire
in layer $t,$ as judged from layer $j$: each unit of live mass is counted
with its forecast. The next lemma gives conditions under which the
prediction in layer $0$ is at least the mass that actually retires, up to
a small loss.

\begin{lemma}[Forecast lemma]\label{lem:forecast}
Let $\xi\geq0$ and $\eta\geq0$ be real numbers, and suppose that a forecast
obeys the following two rules.
\begin{enumerate}[label=\normalfont(F\arabic*), labelsep=3mm]
\item\label{item:F1}
For every vertex $v$ of layer $t$ and every target $x,$ one has
$\forecast(v,x)=1$ if $v$ shortlists $x,$ and $\forecast(v,x)=0$ otherwise.
\item\label{item:F2}
For every vertex $u$ in layers $0,1,\ldots,t-1,$
\begin{align*}
  &\sum_{x\in\Xcal}\live(u,x)\sum_{(a,b)}\law ab\forecast(\nxt(u,a,b),x)\\
  &\qquad\qquad\leq(1+\xi)\sum_{x\in\Xcal}\live(u,x)\forecast(u,x)
             +\eta\total(u).
\end{align*}
\end{enumerate}
Then
\[
  \Prob[\tau=t]\leq(1+\xi)^t
  \biggl(\frac1N\sum_{x\in\Xcal}\forecast(v_0,x)+t\eta\biggr).
\]
\end{lemma}

Rule~\ref{item:F1} requires the forecast to be correct in layer $t.$ The
left-hand side of~\ref{item:F2} is what the forecasts of the next layer say
about the live mass now at $u$: this mass flows one step, and the forecasts
at the vertices where it lands are averaged according to how it splits.
Rule~\ref{item:F2} thus requires that the forecast not be revised upward
along the way, apart from a factor of $1+\xi$ and a slack of $\eta$ per
unit of total mass at $u.$ The rule is imposed only in aggregate over the
targets, weighted by the live mass at $u$: the forecast may go up for some
targets if it goes down for others.

\begin{proof}[Proof of Lemma~\ref{lem:forecast}]
For $1\leq j\leq t,$ consider the prediction on arrival in layer $j,$
before any mass retires there:
\[
  P'_j=\sum_{u:\,\layer(u)=j-1}\;\sum_{x\in\Xcal}\live(u,x)
        \sum_{(a,b)}\law ab\forecast(\nxt(u,a,b),x).
\]
We claim that
\begin{align}
  P'_t&=\Prob[\tau=t],\label{eq:forecast-end}\\
  P'_j&\leq(1+\xi)P_{j-1}+\eta,&&1\leq j\leq t,\label{eq:forecast-move}\\
  P_j&\leq P'_j,&&1\leq j\leq t.\label{eq:forecast-retire}
\end{align}
Indeed,~\eqref{eq:forecast-end} is a restatement of
Lemma~\ref{lem:flowlive}\ref{item:live-retire}, in view
of~\ref{item:F1}. To obtain~\eqref{eq:forecast-move},
sum~\ref{item:F2} over the vertices $u$ of layer $j-1$ and recall from
Lemma~\ref{lem:flowtotal}\ref{item:total-sum} that their masses $\total(u)$
sum to $1.$ For~\eqref{eq:forecast-retire}, observe that by
Lemma~\ref{lem:flowlive}\ref{item:live-flow}, every vertex $v$ of layer $j$
and every target $x$ satisfy
\[
  \live(v,x)\leq\sum_{(u,a,b)\in\inn(v)}\live(u,x)\cdot\law ab.
\]
Multiplying this inequality by $\forecast(v,x)\geq0,$ summing over $v$ and
$x,$ and grouping the edges by the vertex $u$ that they leave, we arrive
at~\eqref{eq:forecast-retire}.

By~\eqref{eq:forecast-move} and~\eqref{eq:forecast-retire}, we have
$P'_j\leq(1+\xi)P'_{j-1}+\eta$ for $2\leq j\leq t.$ By induction,
\[
  P'_t\leq(1+\xi)^{t-1}P'_1+(t-1)(1+\xi)^{t-1}\eta.
\]
Together with~\eqref{eq:forecast-end} and the case $j=1$
of~\eqref{eq:forecast-move}, this gives
\begin{align*}
  \Prob[\tau=t]
  &\leq(1+\xi)^{t-1}\bigl((1+\xi)P_0+\eta\bigr)+(t-1)(1+\xi)^{t-1}\eta\\
  &\leq(1+\xi)^t(P_0+t\eta).
\end{align*}
It remains to note that $P_0=\frac1N\sum_x\forecast(v_0,x)$ by
Lemma~\ref{lem:flowlive}\ref{item:live-start}.
\end{proof}

\begin{remark}\label{rem:true}
Let $f(v,x)$ be the fraction of the mass with target $x$ at a vertex $v$
that is, in layer $t,$ at a vertex that shortlists $x,$ with $f(v,x)=0$ if
there is no such mass at $v.$ The forecast $f$ obeys~\ref{item:F1} by
definition, and by Lemma~\ref{lem:flowtotal} it obeys~\ref{item:F2} with
$\xi=\eta=0,$ with equality for each target separately. This forecast is of
no use to us,
however: its prediction in layer $0$ is $\Prob[X\in L(V_t)],$ which is at
least the quantity $\Prob[\tau=t]$ that we seek to bound. The strength of
Lemma~\ref{lem:forecast} is that it allows other forecasts.
Section~\ref{sec:scan} constructs one whose prediction in layer $0$ is
small for a simple reason, at the price of a small positive slack.
\end{remark}

\section{The scan}\label{sec:scan}

This section constructs the forecast on which our lower bounds are based.
The forecast is computed by a procedure that we call the \emph{scan}, which
follows the program along random walks that do not depend on the target. We
show that the forecast of the scan obeys the rules of the forecast lemma,
with a slack governed by a single quantity, the overflow probability
(Lemma~\ref{lem:slack}). We then develop two tools for bounding this
quantity (Lemmas~\ref{lem:overflow} and~\ref{lem:rare}). The results of
this section hold for every matrix. Sections~\ref{sec:parity}
and~\ref{sec:classes} apply them to parities and to general matrices,
respectively.

We continue to work with the matrix $F,$ the noise parameter $\epsilon,$
the branching program of length $\ell,$ the number $M\geq1,$ and the layer
$t$ fixed in Section~\ref{sec:mass}. We let $w$ denote the width of the
program.

\subsection{Fair walks and the scan}\label{subsec:scan}

We enlarge the probability space by \emph{fair samples}
$(A_i\st,B_i\st),$ for $i=1,2,\ldots,\ell,$ and \emph{coins}
$C_1,C_2,\ldots.$ The fair samples are uniformly random in
$\Acal\times\{-1,1\},$ the coins are uniformly random in
$\{\text{heads},\text{tails}\},$ and all of them are independent of one
another, of $X,$ and of the samples $(A_i,B_i).$ For a vertex $u$ with
$\layer(u)=j\leq t,$ the \emph{fair walk from $u$} is the sequence of
vertices $V_j\st,V_{j+1}\st,\ldots,V_t\st$ given by
\[
  V_j\st=u,\qquad V_i\st=\nxt(V_{i-1}\st,A_i\st,B_i\st)\quad(j<i\leq t).
\]
The starred vertices depend on $u,$ which will always be clear from the
context.

In terms of mass, a fair walk follows a flow that splits evenly among the
$2\abs\Acal$ outgoing edges of each vertex, whatever the target.
By~\eqref{eq:law}, the true flow of the mass with target $x$ differs from
this fair flow by the factor $1+\epsilon bF(a,x)$ on each edge $(u,a,b).$
Since $\epsilon<1,$ every sample sequence has positive probability for
every target. Consequently, for every vertex $u$ that the path reaches with positive
probability, the true fraction $f(u,x)$ of Remark~\ref{rem:true} is an
average over the fair walks from $u$:
\begin{equation}\label{eq:exact}
  f(u,x)=\Exp\biggl[\1_{L(V_t\st)}(x)
    \prod_{i=j+1}^t\bigl(1+\epsilon B_i\st F(A_i\st,x)\bigr)\biggr],
\end{equation}
where $j=\layer(u).$ A fair walk that ends at a vertex shortlisting $x$
contributes the product of the factors along the walk. The forecast
constructed below is an average of the same kind, with a product that omits
some of the factors and is capped at $M$ after each step.

The scan depends on a real number $\gamma\geq0,$ called the \emph{marking
threshold}, which we fix for the rest of this section. It comes in two
versions, with coins and without. We define the scan with coins only for
$\epsilon\leq1/2,$ which ensures that the factors by which it multiplies
are nonnegative.

\begin{definition}[Scan]\label{def:scan}
Let $u$ be a vertex with $\layer(u)=j\leq t.$ The \emph{scan from $u$} runs
backward along the fair walk from $u$ and computes functions
$h_t,h_{t-1},\ldots,h_j$ on $\Xcal,$ called \emph{score functions}. It
starts with $h_t=\1_{L(V_t\st)}.$ For $i=t,t-1,\ldots,j+1,$ \emph{step $i$}
of the scan computes $h_{i-1}$ from $h_i$ in three stages.
\begin{enumerate}[label=(\alph*)]
\item \emph{Mark.} Let
\begin{align*}
  \rho_i&=\sum_{x\in\Xcal}\live(V_{i-1}\st,x)h_i(x)F(A_i\st,x),\\
  \sigma_i&=\sum_{x\in\Xcal}\live(V_{i-1}\st,x)h_i(x).
\end{align*}
Step $i$ is \emph{marked} if
$\abs{\rho_i}>\gamma\sigma_i+M^{-4}\total(V_{i-1}\st).$
\item \emph{Update.} If step $i$ is unmarked, let $\tilde h_{i-1}=h_i.$ If
step $i$ is marked, the update depends on the version of the scan. The
\emph{scan with coins} tosses the next unused coin, so that the first
marked step that the scan meets uses $C_1,$ the second uses $C_2,$ and so
on. On tails, step $i$ is \emph{skipped}, and $\tilde h_{i-1}=h_i.$ On
heads, step $i$ is \emph{kept}, and
\[
  \tilde h_{i-1}(x)=h_i(x)\bigl(1+2\epsilon B_i\st F(A_i\st,x)\bigr)
\]
for every target $x.$ The \emph{scan without coins} lets
$\tilde h_{i-1}=(1+\epsilon)h_i.$
\item \emph{Cap.} Let $h_{i-1}=\min\{\tilde h_{i-1},M\}.$
\end{enumerate}
The \emph{overflow set} of step $i$ is
$D_i=\{x\in\Xcal:\tilde h_{i-1}(x)>M\},$ the set of targets at which the
cap changes the score. The function $h_j$ computed last is the \emph{score
function of $u$}.
\end{definition}

The scan uses the tables $\total,$ $\live,$ and $L,$ the fair samples
$j+1,j+2,\ldots,t,$ and the coins. It does not use $X$ or the samples
$(A_i,B_i).$

It is instructive to compare the scan with the product
in~\eqref{eq:exact}, which can be computed backward in the same way, by
multiplying in the factor $1+\epsilon B_i\st F(A_i\st,x)$ at every step. The
scan departs from this computation in three ways. First, at an unmarked
step it multiplies by $1.$ When $\sigma_i>0,$ the quotient
$\rho_i/\sigma_i$ is the bias of the row $A_i\st$ under the distribution
on $\Xcal$ proportional to $\live(V_{i-1}\st,\cdot)h_i,$ which favors the
targets that are both live at the current vertex and preferred by the
current scores. If this bias is small, omitting the factor has little
effect on the live-weighted sum of these scores. Second, at a marked step the scan with coins multiplies by
$1$ or by $1+2\epsilon B_i\st F(A_i\st,x),$ according to a coin, and the
average of these two factors is $1+\epsilon B_i\st F(A_i\st,x).$ The scan
without coins multiplies by $1+\epsilon,$ an upper bound on this average. Third,
the scan never lets a score exceed $M.$

\begin{definition}[Forecast of the scan]\label{def:scanforecast}
For a vertex $u$ in layers $0,1,\ldots,t$ and a target $x,$ let
\[
  \forecast(u,x)=\Exp[h_j(x)],
\]
where $h_j$ is the score function of $u,$ and $j=\layer(u).$
\end{definition}

Each version of the scan thus has a forecast of its own. The results of
this section apply to both versions unless stated otherwise, and their
statements refer to an arbitrary but fixed version. We start with the basic
properties of the score functions.

\begin{lemma}\label{lem:basic}
Let $u$ be a vertex with $\layer(u)=j\leq t,$ and consider the scan from
$u.$
\begin{enumerate}
\item\label{item:basic-range}
$0\leq h_i\leq M$ for $j\leq i\leq t,$ and
$0\leq\tilde h_{i-1}\leq2h_i$ for $j<i\leq t.$
\item\label{item:basic-support}
$h_i\leq M\1_{L(V_t\st)}$ for $j\leq i\leq t.$
\item\label{item:basic-tail}
For $j<i\leq t,$ the function $h_i$ is the score function of the vertex
$V_i\st,$ computed with the same fair samples and the same coins.
\item\label{item:basic-cond}
If $j<t,$ then for every sample $(a,b)$ and every target $x,$
\[
  \Exp\bigl[h_{j+1}(x)\bigm|(A_{j+1}\st,B_{j+1}\st)=(a,b)\bigr]
  =\forecast(\nxt(u,a,b),x).
\]
\end{enumerate}
\end{lemma}

\begin{proof}
\ref{item:basic-range},~\ref{item:basic-support}
The function $h_t$ takes the values $0$ and $1$ and vanishes outside
$L(V_t\st).$ Each update multiplies the scores by $1,$ by $1+\epsilon,$ or
by $1+2\epsilon B_i\st F(A_i\st,x),$ all of which lie in $[0,2];$ for the
last factor, recall that the scan with coins requires $\epsilon\leq1/2.$
The cap keeps the scores in $[0,M]$ and keeps zeros at zero.

\ref{item:basic-tail}
The fair walk from $V_i\st$ is $V_i\st,V_{i+1}\st,\ldots,V_t\st,$ the tail
of the fair walk from $u.$ Steps $t,t-1,\ldots,i+1$ of the scan from $u$
and of the scan from $V_i\st$ use the same vertices, the same fair samples,
and the same coins, so they compute the same functions.

\ref{item:basic-cond}
On the event that $(A_{j+1}\st,B_{j+1}\st)=(a,b),$ we have
$V_{j+1}\st=\nxt(u,a,b),$ and by~\ref{item:basic-tail} the function
$h_{j+1}$ is the score function of this vertex. It is computed from the
fair samples $j+2,j+3,\ldots,t$ and the coins, which are independent of the
fair sample $j+1.$
\end{proof}

\subsection{The forecast of the scan}\label{subsec:scanforecast}

We now verify that the forecast of the scan obeys the two rules of the
forecast lemma, starting with the first. We also bound its prediction in
layer $0.$

\begin{lemma}\label{lem:ends}
The forecast of the scan obeys~\ref{item:F1}. Moreover, every vertex $u$
in layers $0,1,\ldots,t$ satisfies
\[
  \frac1N\sum_{x\in\Xcal}\forecast(u,x)\leq M^{-3}.
\]
\end{lemma}

\begin{proof}
For a vertex $v$ of layer $t,$ the scan has no steps, and the score
function of $v$ is $\1_{L(v)}.$ This proves~\ref{item:F1}. For the second
claim, Lemma~\ref{lem:basic}\ref{item:basic-support}
and~\eqref{eq:listsize} show that the score function $h_j$ of $u$ always
satisfies $\sum_xh_j(x)\leq M\abs{L(V_t\st)}\leq M\cdot N/M^4.$ Taking
expectations completes the proof.
\end{proof}

The reason for the bound of Lemma~\ref{lem:ends} is simple. A fair walk does
not depend on the target, so it cannot steer toward the vertices that
shortlist it: whatever vertex the walk ends at, that vertex shortlists at
most an $M^{-4}$ fraction of the targets, and no score exceeds $M.$ The
true fractions~\eqref{eq:exact} obey no such bound, because their products
are not capped: a product of $t-j$ factors can be as large as
$(1+\epsilon)^{t-j}.$

It remains to examine rule~\ref{item:F2}. Its slack is governed by the
following quantity.

\begin{definition}[Overflow probability]\label{def:omega}
For a vertex $u$ with $\layer(u)=j<t,$ the last step of the scan from $u$
is step $j+1,$ which runs along the first edge of the fair walk from $u.$
The \emph{overflow probability} is
\[
  \omega=\max_u\Exp\biggl[\frac{\abs{D_{j+1}}}{N}\biggr],
\]
where the maximum is over the vertices $u$ in layers $0,1,\ldots,t-1,$ and
$D_{j+1}$ is the overflow set of the last step of the scan from $u.$
\end{definition}

\begin{lemma}[Slack of the forecast]\label{lem:slack}
The forecast of the scan obeys~\ref{item:F2} with $\xi=\epsilon\gamma$ and
$\eta=\epsilon M^{-4}+M^5\omega.$
\end{lemma}

\begin{proof}
Fix a vertex $u$ with $\layer(u)=j<t,$ and consider the scan from $u.$ Let
$(A,B)=(A_{j+1}\st,B_{j+1}\st)$ be the first fair sample of the walk, and
put $Z(x)=BF(A,x).$ Since $(A,B)$ is uniformly random in
$\Acal\times\{-1,1\},$ Lemma~\ref{lem:basic}\ref{item:basic-cond} gives
\begin{align*}
  \sum_{(a,b)}\law ab\forecast(\nxt(u,a,b),x)
  &=\Exp\bigl[(1+\epsilon Z(x))\forecast(\nxt(u,A,B),x)\bigr]\\
  &=\Exp\bigl[(1+\epsilon Z(x))h_{j+1}(x)\bigr]
\end{align*}
for every target $x.$ Since also $\forecast(u,x)=\Exp[h_j(x)],$
rule~\ref{item:F2} for the vertex $u,$ with given $\xi$ and $\eta,$ is
equivalent to
\begin{align}
  &\Exp\biggl[\,\sum_{x\in\Xcal}\live(u,x)
     \bigl((1+\epsilon Z(x))h_{j+1}(x)-h_j(x)\bigr)\biggr]\notag\\
  &\qquad\qquad\leq\xi\Exp\biggl[\,\sum_{x\in\Xcal}\live(u,x)h_j(x)\biggr]
     +\eta\total(u).\label{eq:goal}
\end{align}
As $h_j=\min\{\tilde h_j,M\},$ we have the decomposition
\begin{equation}\label{eq:split}
  (1+\epsilon Z)h_{j+1}-h_j
  =\bigl((1+\epsilon Z)h_{j+1}-\tilde h_j\bigr)+(\tilde h_j-M)_+,
\end{equation}
in which the first term is what the update misses, and the second is what
the cap removes. We bound the contributions of the two terms to the
left-hand side of~\eqref{eq:goal}.

We start with the first term of~\eqref{eq:split}. If step $j+1$ is
unmarked, then $\tilde h_j=h_{j+1}\leq M,$ so that $h_j=h_{j+1}$ and
$\sigma_{j+1}=\sum_x\live(u,x)h_j(x).$ Recalling that $V_j\st=u,$ we obtain
from the marking rule that
\begin{align*}
  \sum_{x\in\Xcal}\live(u,x)\,\epsilon Z(x)h_{j+1}(x)
  &=\epsilon B\rho_{j+1}\\
  &\leq\epsilon\gamma\sum_{x\in\Xcal}\live(u,x)h_j(x)
       +\epsilon M^{-4}\total(u).
\end{align*}
Suppose now that step $j+1$ is marked. In the scan without coins, we have
$\tilde h_j=(1+\epsilon)h_{j+1}\geq(1+\epsilon Z)h_{j+1},$ and the first
term of~\eqref{eq:split} is at most $0.$ In the scan with coins, let $k$ be
the index of the coin that step $j+1$ uses. The event that step $j+1$ is
marked and uses the coin $C_k,$ and on this event the function $h_{j+1},$
are determined by the fair samples and the coins $C_1,C_2,\ldots,C_{k-1}.$
The coin $C_k$ is independent of these, and the two possible values of
$\tilde h_j$ average to $(1+\epsilon Z)h_{j+1}.$ Thus, in either version of
the scan, on marked steps the first term of~\eqref{eq:split}
contributes at most $0$ to the expectation
in~\eqref{eq:goal}. Since $h_j\geq0,$ we conclude that the first term
of~\eqref{eq:split} contributes at most
\[
  \epsilon\gamma\Exp\biggl[\,\sum_{x\in\Xcal}\live(u,x)h_j(x)\biggr]
  +\epsilon M^{-4}\total(u)
\]
to the left-hand side of~\eqref{eq:goal}.

For the second term of~\eqref{eq:split},
Lemma~\ref{lem:basic}\ref{item:basic-range} gives $\tilde h_j\leq2M$ and
hence $(\tilde h_j-M)_+\leq M\1_{D_{j+1}}.$ Since
$\live(u,x)\leq(M^4/N)\total(u)$ by Lemma~\ref{lem:flat}, it follows that
\[
  \sum_{x\in\Xcal}\live(u,x)(\tilde h_j(x)-M)_+
  \leq M^5\total(u)\,\frac{\abs{D_{j+1}}}{N},
\]
and the expectation of the right-hand side is at most $M^5\omega\total(u).$
Adding the bounds for the two terms gives~\eqref{eq:goal} with
$\xi=\epsilon\gamma$ and $\eta=\epsilon M^{-4}+M^5\omega.$
\end{proof}

Lemmas~\ref{lem:forecast},~\ref{lem:ends}, and~\ref{lem:slack} combine to
bound the mass that retires in layer $t$ in terms of the overflow
probability.

\begin{corollary}\label{cor:retire}
Let $\omega$ be the overflow probability of the scan. Then
\[
  \Prob[\tau=t]\leq(1+\epsilon\gamma)^t
  \bigl(M^{-3}+t\epsilon M^{-4}+tM^5\omega\bigr).
\]
\end{corollary}

Thus, to show that little mass retires in layer $t,$ it suffices to show
that overflow is rare. The following lemma records what overflow requires
of a scan.

\begin{lemma}\label{lem:overflow}
Let $u$ be a vertex with $\layer(u)=j<t,$ and suppose that the overflow
set $D=D_{j+1}$ of the last step of the scan from $u$ is nonempty.
\begin{enumerate}
\item\label{item:overflow-coins}
In the scan with coins, the set $J$ of kept steps satisfies
\[
  \sum_{i\in J}\abs{\beta_D(A_i\st)}>\frac{\ln M}{2\epsilon}.
\]
\item\label{item:overflow-nocoins}
In the scan without coins, the number of marked steps exceeds
$(\ln M)/\epsilon.$
\end{enumerate}
\end{lemma}

\begin{proof}
Starting from $h_t\leq1,$ each step of the scan either leaves the scores
unchanged or multiplies them by a nonnegative factor, and the cap can only
lower them.

\ref{item:overflow-coins}
In the scan with coins, the factors are those of the kept steps. Hence,
every target $x$ satisfies
\[
  \tilde h_j(x)\leq\prod_{i\in J}\bigl(1+2\epsilon B_i\st F(A_i\st,x)\bigr).
\]
For $x\in D,$ the left-hand side exceeds $M,$ so that every factor on the
right-hand side is positive, and the inequality $\ln(1+y)\leq y$ gives
$\ln M<\sum_{i\in J}2\epsilon B_i\st F(A_i\st,x).$ Averaging over $x\in D,$
we obtain
\[
  \ln M<2\epsilon\sum_{i\in J}B_i\st\beta_D(A_i\st)
  \leq2\epsilon\sum_{i\in J}\abs{\beta_D(A_i\st)}.
\]

\ref{item:overflow-nocoins}
In the scan without coins, every marked step multiplies the scores by
$1+\epsilon.$ Letting $k$ denote the number of marked steps, we obtain
$\tilde h_j\leq(1+\epsilon)^k\leq e^{\epsilon k}.$ Since $\tilde h_j(x)>M$
for some $x,$ we conclude that $\epsilon k>\ln M.$
\end{proof}

\subsection{Bounding the number of marked steps}\label{subsec:rare}

Whether overflow is rare depends on the matrix $F,$ and we take up this
question in Sections~\ref{sec:parity} and~\ref{sec:classes}. The arguments
there rest on a common fact, proved in this subsection: in a program of
small width, the scan rarely has many marked steps, provided that a marked
row can be described briefly. The reason is that random rows cannot be
compressed. We formalize the latter statement as follows.

\begin{lemma}[Counting]\label{lem:count}
Let $1\leq r\leq k\leq m$ and $Q\geq1$ be integers, and let $\kappa\geq0$
be a real number. Let $\Ecal\subseteq\Acal^m$ be a set of sequences of $m$
rows, each of which can be reconstructed from a description of the
following form:
\begin{enumerate}
\item\label{item:count-positions}
a set of $k$ positions in $\{1,2,\ldots,m\},$ and one of at most $Q$
messages;
\item\label{item:count-erased}
the sequence with $r$ of the rows at these $k$ positions erased, where the
positions and the message determine which $r$ rows are erased;
\item\label{item:count-index}
for each erased row, an index, which is a positive integer not exceeding
$2^{-\kappa}\abs\Acal.$
\end{enumerate}
Then a uniformly random sequence of $m$ rows lies in $\Ecal$ with
probability at most $m^kQ\,2^{-\kappa r}.$
\end{lemma}

\begin{proof}
There are at most $m^k$ sets of $k$ positions, at most $Q$ messages,
$\abs\Acal^{m-r}$ ways to fill in the rows that are not erased, and at most
$(2^{-\kappa}\abs\Acal)^r$ choices of the indices. Hence,
$\abs\Ecal\leq m^kQ\,2^{-\kappa r}\abs\Acal^m.$
\end{proof}

In words, each erased row is replaced by an index that takes $\kappa$ fewer
bits to write down, and the saving must pay for the positions and the
message. The description may depend on the whole sequence in any way; only
the number of possible descriptions matters.

\begin{figure}[t]
\centering
\begin{tikzpicture}[x=1.28cm,y=1cm,font=\small,
  row/.style={draw=black!55, minimum width=1.02cm, minimum height=0.72cm, inner sep=0pt},
  gone/.style={row, dashed, thick, fill=black!7},
  kept/.style={row, very thick},
  tag/.style={font=\scriptsize}]
\node[row]  (r1) at (1,0) {$A_1\st$};
\node[gone] (r2) at (2,0) {?};
\node[row]  (r3) at (3,0) {$A_3\st$};
\node[row]  (r4) at (4,0) {$A_4\st$};
\node[kept] (r5) at (5,0) {$A_5\st$};
\node[row]  (r6) at (6,0) {$A_6\st$};
\node[row]  (r7) at (7,0) {$A_7\st$};
\node[gone] (r8) at (8,0) {?};
\node[row]  (r9) at (9,0) {$A_9\st$};
\foreach \i in {1,...,9}
  \node[font=\scriptsize, text=black!60] at (\i,-0.58) {\i};
\node[tag, above=1pt of r2] {skipped};
\node[tag, above=1pt of r5] {kept};
\node[tag, above=1pt of r8] {skipped};
\node at (0.05,0) {$u$};
\node at (10.0,0) {$V_9\st$};
\draw[-{Stealth[length=2.4mm]}, thick] (10.05,1.0) -- (0.0,1.0);
\node[font=\footnotesize, align=center] at (5,1.6)
  {backward pass: $V_9\st$ gives $h_9;$ then $h_8=h_7=h_6=h_5=h_9;$\\
   at step $5,$ the row and its label give $h_4;$ then $h_3=h_2=h_4$};
\draw[-{Stealth[length=2.4mm]}, thick] (0.0,-1.0) -- (10.05,-1.0);
\node[font=\footnotesize, align=center] at (5,-1.6)
  {forward pass: from $u,$ rebuild $V_1\st,V_2\st,\ldots;$\\
   recover $A_2\st$ from $R(V_1\st,h_2)$ and later $A_8\st$ from
   $R(V_7\st,h_8)$};
\end{tikzpicture}
\caption{Decoding in the scan with coins, in an example with $u=v_0$ and
$t=9.$ The scan meets the marked steps $8,$ $5,$ and $2,$ in this order,
and their coins show tails, heads, and tails. The rows of the skipped
steps $2$ and $8$ are erased and replaced by their indices among the
candidates. The row of the kept step $5$ is not erased, because the update
at that step reads it.}\label{fig:decode}
\end{figure}
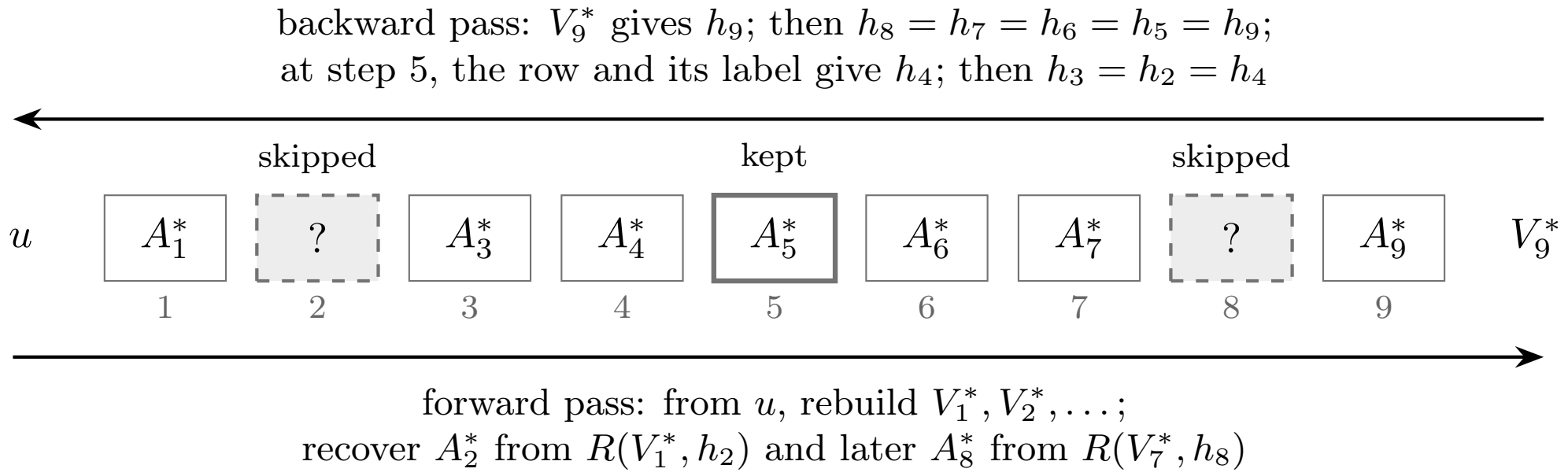

We now turn to the marked rows. For a vertex $v$ and a function $h$ on
$\Xcal$ with $0\leq h\leq M,$ let $R(v,h)$ denote the set of rows
$a\in\Acal$ such that
\begin{equation}\label{eq:candidates}
  \biggl\lvert\,\sum_{x\in\Xcal}\live(v,x)h(x)F(a,x)\biggr\rvert
  >\gamma\sum_{x\in\Xcal}\live(v,x)h(x)+M^{-4}\total(v).
\end{equation}
We refer to the elements of $R(v,h)$ as \emph{candidates}. By the marking
rule, if step $i$ of a scan is marked, then $A_i\st\in R(V_{i-1}\st,h_i).$
Thus, once the vertex $V_{i-1}\st$ and the function $h_i$ are known, the
row $A_i\st$ can be named by its index among the candidates, which is
short if the candidates are few.

There is a circularity to avoid. The vertex $V_i\st$ may remember the row
$A_i\st$ itself, and $h_i$ depends on $V_i\st.$ As a result, the set of
candidates is computed from information that may contain the very row that
it is supposed to identify. The way out is to recover the score functions
first, backward from the end of the walk, and the rows afterwards, forward
from its start; see Figure~\ref{fig:decode}. The last vertex of the walk is
supplied as side information, so that it never needs to be computed from
erased rows. This is where the width of the program enters.

\begin{lemma}[Marked steps are rare]\label{lem:rare}
Let $\kappa\geq0$ be a real number such that
$\abs{R(v,h)}\leq2^{-\kappa}\abs\Acal$ for every vertex $v$ and every
function $h$ on $\Xcal$ with $0\leq h\leq M.$ Let $u$ be a vertex with
$\layer(u)=j<t,$ and let $k\geq1$ be an integer. Condition on the labels
$B_{j+1}\st,B_{j+2}\st,\ldots,B_t\st$ and on the coins, so that only the
rows $A_{j+1}\st,A_{j+2}\st,\ldots,A_t\st$ are random. Let $r$ be the
number of tails among $C_1,C_2,\ldots,C_k$ in the case of the scan with
coins, and let $r=k$ in the case of the scan without coins. If $r\geq1,$
then the scan from $u$ has at least $k$ marked steps with probability at
most
\[
  (t-j)^k\,w\,2^{-\kappa r}.
\]
\end{lemma}

\noindent
In words, the $\kappa$ bits saved by each of the $r$ erased rows must pay
for the positions of $k$ marked steps and for the last vertex of the walk,
which takes $\log w$ bits to write down.

\begin{proof}[Proof of Lemma~\ref{lem:rare}]
The scan from $u$ has $m=t-j$ steps. If $k>m,$ there is nothing to prove.
In the complementary case, let $\Ecal$ be the set of sequences of rows
$A_{j+1}\st,A_{j+2}\st,\ldots,A_t\st$ for which the scan has at least $k$
marked steps. We apply Lemma~\ref{lem:count} to $\Ecal,$ describing each
sequence in $\Ecal$ as follows.
\begin{enumerate}
\item The positions are those of the first $k$ marked steps that the scan
meets, which are the $k$ largest marked steps. We call them the
\emph{specified} steps. The message is the vertex $V_t\st,$ which is one of
at most $w$ vertices of layer $t.$
\item In the scan with coins, the erased rows are those of the skipped
steps among the specified steps. The specified step that the scan meets
first uses $C_1,$ the next uses $C_2,$ and so on, and a step is skipped
exactly when its coin shows tails. Thus, $r$ rows are erased, and the
positions determine which. In the scan without coins, the rows of all $k$
specified steps are erased.
\item The index of an erased row $A_i\st$ is its index in the set
$R(V_{i-1}\st,h_i),$ whose elements are listed in a fixed order of
$\Acal.$ This set contains $A_i\st$ because step $i$ is marked, and it has
at most $2^{-\kappa}\abs\Acal$ elements because $0\leq h_i\leq M$ by
Lemma~\ref{lem:basic}\ref{item:basic-range}.
\end{enumerate}
It remains to show that the sequence of rows can be reconstructed from
this description. The decoder knows the program, and hence the tables
$\total,$ $\live,$ and $L.$ It also knows the vertex $u,$ the labels, and
the coins.

The decoder first recovers the score functions, working backward from the
end of the walk. The message $V_t\st$ gives $h_t=\1_{L(V_t\st)}.$ Every step
above the lowest specified step is either specified or unmarked. At an
unmarked step $i,$ we have $h_{i-1}=h_i.$ At a specified step $i$ whose row
is erased, the update does not involve the row: $\tilde h_{i-1}=h_i$ in
the scan with coins, and $\tilde h_{i-1}=(1+\epsilon)h_i$ in the scan
without coins. At a specified step $i$ whose row is not erased, which is a
kept step of the scan with coins, the row $A_i\st$ is present, and the
decoder computes
$\tilde h_{i-1}=h_i\cdot(1+2\epsilon B_i\st F(A_i\st,\cdot)).$ In the last
two cases, $h_{i-1}=\min\{\tilde h_{i-1},M\}.$ In this way, the decoder
obtains $h_i$ for every specified step $i.$

The decoder then recovers the rows, working forward from the start of the
walk. Starting from $V_j\st=u,$ it rebuilds
$V_{j+1}\st,V_{j+2}\st,\ldots$ from the rows and the labels. When it comes
to an erased row $A_i\st,$ it knows $V_{i-1}\st$ and $h_i,$ so it can form
the set $R(V_{i-1}\st,h_i)$ and read off $A_i\st$ from its index. All other
rows are present.

Thus, every sequence in $\Ecal$ can be reconstructed from its description,
and Lemma~\ref{lem:count} with $Q=w$ gives the claimed bound.
\end{proof}

\section{Learning parity with noise}\label{sec:parity}

This section proves our lower bound for learning parity with noise: a
learner that reads at most $2^{n/100}$ samples and has at most
$2^{-52}n^2/\epsilon^2$ bits of memory succeeds with probability at most
$2^{-n/200}$ (Theorems~\ref{main:parity} and~\ref{thm:parity}). By
Corollary~\ref{cor:retire}, it suffices to show that overflow is rare in
the scan of a program of small width. The argument has two halves. First,
the scan rarely has many marked steps, because for parities a marked row
has few candidates (Lemma~\ref{lem:candidates}). Second, with high probability, a few marked steps
cannot raise the scores above $M$ except on a tiny set of targets, because
the factors of the kept steps largely cancel on every large set of targets
(Proposition~\ref{prop:bias}). Both halves rest on Parseval's identity. We
end the section by showing when the lower bound is tight.

Throughout this section, $n\geq1000$ is an integer, and the learning
problem is that of parities: $\Acal=\Xcal=\Fn$ and $F(a,x)=\chi_a(x),$ so
that $N=2^n.$ We use the framework of Sections~\ref{sec:mass}
and~\ref{sec:scan} with
\[
  M=2^{n/100},
\]
so that $N=M^{100}$ and $M\geq1024,$ and with the marking threshold
$\gamma=0.$ As in those sections, we consider a branching program of
length $\ell$ and width $w$ and a layer $t\in\{1,2,\ldots,\ell\}.$ In
Sections~\ref{subsec:parity-marks}--\ref{subsec:parity-overflow}, we
assume that
\begin{align}
  \ell&\leq M,\label{eq:length}\\
  \log w&\leq1+\max\Bigl\{n,\,2^{-52}\,\frac{n^2}{\epsilon^2}\Bigr\}.
  \label{eq:width}
\end{align}

\subsection{The mark budget}\label{subsec:parity-marks}

Recall from~\eqref{eq:candidates} that for $\gamma=0,$ the set $R(v,h)$ of
candidates consists of the rows $a$ with
$\abs{\sum_x\live(v,x)h(x)\chi_a(x)}>M^{-4}\total(v).$ Parseval's identity
shows that the candidates are few.

\begin{lemma}[Candidates]\label{lem:candidates}
For every vertex $v$ and every function $h$ on $\Fn$ with $0\leq h\leq M,$
the set $R(v,h)$ has at most $M^{14}$ elements.
\end{lemma}

\begin{proof}
By Lemma~\ref{lem:flat}, the bound $h\leq M,$ and the inequality
$\sum_x\live(v,x)\leq\total(v),$ we have
\[
  N\sum_{x\in\Fn}\live(v,x)^2h(x)^2
  \leq N\cdot\frac{M^4}{N}\total(v)\cdot M^2\cdot\sum_{x\in\Fn}\live(v,x)
  \leq M^6\total(v)^2.
\]
If $\total(v)=0,$ then no row satisfies the strict
inequality~\eqref{eq:candidates}. In the complementary case,
Fact~\ref{fact:parseval} with $\phi=\live(v,\cdot)h$ and
$\delta=M^{-4}\total(v)$ shows that $R(v,h)$ has at most
$M^6\total(v)^2/\delta^2=M^{14}$ elements.
\end{proof}

It is the flatness of the live mass that makes the candidates few. Since
$M^{14}=2^{-86n/100}N,$ Lemma~\ref{lem:candidates} provides the hypothesis
of Lemma~\ref{lem:rare} with
\begin{equation}\label{eq:parity-kappa}
  \kappa=\frac{86n}{100}.
\end{equation}
In other words, a marked row can be named by an index of $0.14n$ bits
instead of $n$ bits.

We now show that the scan with coins rarely has many marked steps. The
threshold between few and many is the \emph{mark budget}
\[
  K=\Bigl\lfloor2^{-30}\,\frac n{\epsilon^2}\Bigr\rfloor,
\]
which is chosen with a view to the second half of the argument.

\begin{proposition}\label{prop:fewmarks}
Let $\epsilon<2^{-15}.$ Then for every vertex $u$ in layers
$0,1,\ldots,t-1,$ the scan with coins from $u$ has at least $K$ marked
steps with probability at most $M^{-12}.$
\end{proposition}

\begin{proof}
Since $\epsilon<2^{-15},$ we have $K\geq n$ and
$K\geq2^{-31}n/\epsilon^2.$ In particular,
$2^{-52}n^2/\epsilon^2\leq2^{-21}nK,$ and~\eqref{eq:width} gives
\begin{equation}\label{eq:widthK}
  \log w\leq1+\max\{n,2^{-21}nK\}\leq\frac{nK}8.
\end{equation}
By Hoeffding's inequality (Fact~\ref{fact:hoeffding}), applied with
$\delta=1/2$ to the first $K$ coins with heads counted as $1$ and tails as
$-1,$ fewer than $K/4$ of these coins show tails with probability at most
$e^{-K/8}.$ Condition now on the labels and on coins such that the number
$r$ of tails among $C_1,C_2,\ldots,C_K$ is at least $K/4.$ The scan from
$u$ has $m=t-j$ steps, where $j=\layer(u)$ and $m\leq\ell\leq M.$ By
Lemma~\ref{lem:rare} with $k=K$ and with $\kappa$ given
by~\eqref{eq:parity-kappa}, the scan has at least $K$ marked steps with
conditional probability at most
\[
  m^Kw\,2^{-\kappa r}\leq M^{4r}\cdot M^{50r}\cdot M^{-86r}=M^{-32r}
  \leq M^{-32},
\]
where the first step uses $K\leq4r$ and the bound
$w\leq N^{K/8}\leq N^{r/2}=M^{50r}$ from~\eqref{eq:widthK}. Averaging over
the labels and the coins, we conclude that the scan has at least $K$ marked
steps with probability at most
\[
  e^{-K/8}+M^{-32}\leq M^{-16}+M^{-32}\leq M^{-12},
\]
where the first step holds because
$e^{-K/8}\leq e^{-n/8}\leq2^{-16n/100}.$
\end{proof}

\subsection{Biases of random rows}\label{subsec:parity-bias}

In the scan with coins, overflow requires that the kept rows have a large
total bias on the overflow set (Lemma~\ref{lem:overflow}). The following
proposition shows that for random rows, such sums of biases are small on
every large set of targets.

\begin{proposition}[Bias]\label{prop:bias}
Let $1\leq m\leq M$ be an integer, and let $a_1,a_2,\ldots,a_m$ be
independent and uniformly random elements of $\Fn.$ Then with probability
at least $1-M^{-31},$ every set $D\subseteq\Fn$ of density at least
$M^{-12}$ and every set $J\subseteq\{1,2,\ldots,m\}$ satisfy
\begin{equation}\label{eq:bias}
  \sum_{i\in J}\abs{\beta_D(a_i)}\leq20\sqrt{n\abs J}.
\end{equation}
\end{proposition}

The sets $D$ and $J$ may be chosen after the rows are seen. This matters,
because in our application the scan determines both.

\begin{proof}[Proof of Proposition~\ref{prop:bias}]
For a set $D,$ arrange the numbers
$\abs{\beta_D(a_1)},\abs{\beta_D(a_2)},\ldots,\abs{\beta_D(a_m)}$ in
nonincreasing order as $b_1\geq b_2\geq\cdots\geq b_m.$ We will show that
with probability at least $1-M^{-31},$ every set $D$ of density at least
$M^{-12}$ satisfies
\begin{equation}\label{eq:sorted}
  b_c\leq10\sqrt{\frac nc},\qquad c=1,2,\ldots,m.
\end{equation}
This implies~\eqref{eq:bias}, because the sum over $J$ is at most
$b_1+b_2+\cdots+b_{\abs J}
\leq10\sqrt n\sum_{c=1}^{\abs J}c^{-1/2}\leq20\sqrt{n\abs J}.$

For $c\leq100n,$ the bound~\eqref{eq:sorted} holds trivially because
$b_c\leq1.$ Fix $c$ with $100n<c\leq m,$ and put $\theta=10\sqrt{n/c}.$ Let
$\Ecal_c$ be the set of sequences $(a_1,a_2,\ldots,a_m)$ for which some set
$D$ of density at least $M^{-12}$ has $\abs{\beta_D(a_i)}>\theta$ at $c$ or
more positions $i.$ We will show that a uniformly random sequence lies in
$\Ecal_c$ with probability at most $M^{-35c}.$ Summing over the fewer than
$M$ possible values of $c$ then completes the proof.

We first show that the rows with a large bias on $D$ can be described
briefly. Fix a set $D$ of density at least $M^{-12},$ and let
$q=\lfloor c/2\rfloor,$ so that $q\geq c/3.$ For a tuple
$y=(y_1,y_2,\ldots,y_q)$ of elements of $D$ and a row $a,$ let
\[
  \beta_y(a)=\frac1q\sum_{s=1}^q\chi_a(y_s).
\]
If $y$ is uniformly random in $D^q,$ then for each fixed row $a,$ the signs
$\chi_a(y_1),\chi_a(y_2),\ldots,\chi_a(y_q)$ are independent with
expectation $\beta_D(a),$ and Hoeffding's inequality
(Fact~\ref{fact:hoeffding}) gives
\[
  \Prob\Bigl[\,\abs{\beta_y(a)-\beta_D(a)}\geq\frac\theta4\Bigr]
  \leq2e^{-q\theta^2/32}\leq2e^{-n},
\]
where the second step holds because
$q\theta^2\geq(c/3)(100n/c)>32n.$ By the union bound over the $2^n$ rows, a
uniformly random tuple $y\in D^q$ satisfies
$\abs{\beta_y(a)-\beta_D(a)}<\theta/4$ for every row $a$ with probability
at least $1-2^{n+1}e^{-n}>0.$ In particular, there is a tuple $y\in D^q$
with this property. We call such a tuple a \emph{sketch} of $D.$

Given a sketch $y$ of $D,$ let
$R_y=\{a\in\Fn:\abs{\beta_y(a)}>\theta/2\}.$ Every row $a$ with
$\abs{\beta_D(a)}>\theta$ lies in $R_y,$ and every row $a\in R_y$ satisfies
$\abs{\beta_D(a)}>\theta/4.$ By Fact~\ref{fact:parseval} with
$\phi=\1_D/\abs D$ and $\delta=\theta/4,$ the number of rows of the latter
kind is at most
\[
  \frac N{\abs D}\cdot\frac{16}{\theta^2}
  \leq M^{12}\cdot\frac{16c}{100n}\leq M^{13},
\]
where the last step uses $c\leq M.$ Thus, $\abs{R_y}\leq M^{13}.$

We now apply Lemma~\ref{lem:count} to $\Ecal_c.$ A sequence in $\Ecal_c,$
with a set $D$ and $c$ positions as in the definition of $\Ecal_c,$ is
described by the following data: the $c$ positions; a sketch $y$ of $D$ as
the message, which is one of at most $N^q$ tuples; the sequence with the
rows at the $c$ positions erased; and the index of each erased row in the
set $R_y,$ whose elements are listed in lexicographic order. The sequence
can be reconstructed from this description because $R_y$ is determined by
$y.$ The set $D$ may depend on the rows, since only its sketch enters the
description. As $\abs{R_y}\leq M^{13}\leq2^{-\kappa}N$ for $\kappa$ given
by~\eqref{eq:parity-kappa}, Lemma~\ref{lem:count} with $k=r=c$ and $Q=N^q$
shows that a uniformly random sequence lies in $\Ecal_c$ with probability
at most
\[
  m^cN^q\,2^{-\kappa c}\leq M^c\cdot M^{50c}\cdot M^{-86c}=M^{-35c},
\]
where we used $m\leq M$ and $N^q\leq N^{c/2}=M^{50c}.$
\end{proof}

\subsection{The overflow probability}\label{subsec:parity-overflow}

We now combine the results of
Sections~\ref{subsec:parity-marks} and~\ref{subsec:parity-bias} to bound
the overflow probability. The scan with coins serves for small $\epsilon,$
and the scan without coins for the remaining range.

\begin{proposition}\label{prop:overflow}
If $\epsilon<2^{-15},$ then the overflow probability of the scan with coins
satisfies $\omega\leq M^{-9}.$
\end{proposition}

\begin{proof}
Fix a vertex $u$ with $\layer(u)=j<t.$ By
Proposition~\ref{prop:fewmarks}, and by Proposition~\ref{prop:bias}
applied to the $t-j\leq M$ rows $A_{j+1}\st,A_{j+2}\st,\ldots,A_t\st,$ the
following two properties hold simultaneously with probability at least
$1-M^{-12}-M^{-31}$: the scan from $u$ has fewer than $K$ marked steps,
and~\eqref{eq:bias} holds, with these rows in place of $a_1,a_2,\ldots,a_m,$
for every set $D$ of density at least $M^{-12}$ and every set $J$ of steps.
We claim that in this event, the overflow set $D=D_{j+1}$ of the last step
has density less than $M^{-12}.$ Indeed, in the complementary case,
Lemma~\ref{lem:overflow}\ref{item:overflow-coins} and~\eqref{eq:bias}
apply to $D$ and the set $J$ of kept steps, which has fewer than $K$
elements. As a result,
\[
  \frac{\ln M}{2\epsilon}<\sum_{i\in J}\abs{\beta_D(A_i\st)}
  \leq20\sqrt{n\abs J}\leq20\sqrt{nK}\leq20\cdot2^{-15}\,\frac n\epsilon,
\]
where the last step uses $K\leq2^{-30}n/\epsilon^2.$ This gives
$\ln M<40\cdot2^{-15}n,$ which contradicts $\ln M=(n\ln2)/100.$ The claim
is proved, and hence
\[
  \Exp\biggl[\frac{\abs{D_{j+1}}}N\biggr]\leq M^{-12}+M^{-31}+M^{-12}
  \leq M^{-9}.
\]
Since $u$ was arbitrary, $\omega\leq M^{-9}.$
\end{proof}

For $\epsilon\geq2^{-15},$ the scan without coins suffices, and the bias
bound is not needed.

\begin{proposition}\label{prop:large}
If $\epsilon\geq2^{-15},$ then the overflow probability of the scan without
coins satisfies $\omega\leq M^{-9}.$
\end{proposition}

\begin{proof}
Fix a vertex $u$ with $\layer(u)=j<t,$ and let
$k=\lfloor n/(200\epsilon)\rfloor.$ Since $\epsilon<1$ and $n\geq1000,$ we
have $k\geq5$ and $k\geq n/(400\epsilon).$ As $\epsilon\geq2^{-15},$
\[
  2^{-52}\,\frac{n^2}{\epsilon^2}\leq2^{-37}\,\frac{n^2}\epsilon
  \leq\frac{n^2}{1600\epsilon}\leq\frac{nk}4,
\]
so that~\eqref{eq:width} gives $\log w\leq1+\max\{n,nk/4\}\leq nk/2.$
Equivalently, $w\leq N^{k/2}=M^{50k}.$ By
Lemma~\ref{lem:overflow}\ref{item:overflow-nocoins}, the overflow set
$D_{j+1}$ of the last step of the scan from $u$ is empty unless the scan
has more than $(\ln M)/\epsilon$ marked steps. In the latter case, the scan
has at least $k$ marked steps, because
$(\ln M)/\epsilon=(n\ln2)/(100\epsilon)>n/(200\epsilon)\geq k.$ By
Lemma~\ref{lem:rare} with $r=k$ and with $\kappa$ given
by~\eqref{eq:parity-kappa}, this happens with probability at most
\[
  (t-j)^kw\,2^{-\kappa k}\leq M^k\cdot M^{50k}\cdot M^{-86k}=M^{-35k}
  \leq M^{-9}.
\]
Therefore, $\Exp[\abs{D_{j+1}}/N]\leq\Prob[D_{j+1}\ne\varnothing]\leq
M^{-9}.$
\end{proof}

The scan without coins treats every marked step as if its label favored
every target at once. It can afford this for about $(\ln M)/\epsilon$
marked steps only, and for every $\epsilon$ it yields a memory lower bound
of order $n^2/\epsilon.$ The coins and the bias bound raise the number of
affordable marked steps to about $n/\epsilon^2.$

\subsection{The lower bound for parities}\label{subsec:parity-theorem}

We are now in a position to prove the main result of this section.

\begin{theorem}\label{thm:parity}
Let $n\geq1000$ be an integer, and let $\epsilon\in(0,1).$ Consider a
branching program for the problem of learning parity with noise parameter
$\epsilon,$ of length at most $2^{n/100}$ and width $w,$ where
\[
  \log w\leq1+\max\Bigl\{n,\,2^{-52}\,\frac{n^2}{\epsilon^2}\Bigr\}.
\]
Then the program succeeds with probability at most $2^{-n/200}.$
\end{theorem}

\begin{proof}
The program satisfies~\eqref{eq:length} and~\eqref{eq:width}. Fix a layer
$t\in\{1,2,\ldots,\ell\},$ and consider the scan with coins if
$\epsilon<2^{-15},$ and the scan without coins otherwise. In either case,
$\omega\leq M^{-9}$ by Propositions~\ref{prop:overflow}
and~\ref{prop:large}. Since $\gamma=0,$ Corollary~\ref{cor:retire} gives
\[
  \Prob[\tau=t]\leq M^{-3}+t\epsilon M^{-4}+tM^{-4}\leq3M^{-3},
\]
where the second step uses $t\leq\ell\leq M$ and $\epsilon<1.$ By
Lemma~\ref{lem:success} and the identity $N=M^{100},$ we conclude that
\[
  \Prob[\outp(V_\ell)=X]\leq M^{-96}+\sum_{t=1}^\ell\Prob[\tau=t]
  \leq M^{-96}+3M^{-2}\leq M^{-1/2},
\]
where the last step uses $M\geq1024.$
\end{proof}

We did not attempt to optimize the constants in Theorem~\ref{thm:parity}
or elsewhere in this paper. The theorem extends to learners that are
randomized and may stop early. This extension is
Theorem~\ref{main:parity} from the introduction, which we restate for
convenience.

\begin{restated}{Theorem~\ref*{main:parity}}{Learning parity with noise, restated}
Let $n\geq1000$ be an integer, and let $\epsilon\in(0,1).$ Then in the
problem of learning parity with noise parameter $\epsilon,$ every learner
that reads at most $2^{n/100}$ samples and has at most
$2^{-52}n^2/\epsilon^2$ bits of memory succeeds with probability at most
$2^{-n/200}.$
\end{restated}

\begin{proof}
Let $w$ be the number of memory states of the learner, so that
$\log w\leq2^{-52}n^2/\epsilon^2.$ By Proposition~\ref{prop:learners},
there is a branching program of length at most $2^{n/100}$ and width at
most $w+N\leq2\max\{w,N\}$ that succeeds with at least the same
probability as the learner. The width of this program satisfies the
hypothesis of Theorem~\ref{thm:parity}.
\end{proof}

\begin{remark}\label{rem:norm}
In the work of Garg, Kothari, Liu, and Raz~\cite{GKLR21}, a label is
correct with probability $\frac12+\epsilon'.$ Thus, $\epsilon=2\epsilon',$
and the memory bound of Theorem~\ref{main:parity} reads
$2^{-54}n^2/\epsilon'^2$ bits.
\end{remark}

\subsection{Tightness}\label{subsec:tight}

The memory bound of Theorems~\ref{main:parity}
and~\ref{thm:parity} is tight up to a constant factor, unless
$\epsilon$ is exponentially small in $n.$ The matching upper bound is
achieved by the learner that stores a number of samples of order
$n/\epsilon^2$ and outputs a vector that satisfies the largest number of
the equations stored. This learner is well known; see,
e.g.,~\cite{GKLR21}. We analyze it for an arbitrary set of targets in
$\Fn,$ for use in Section~\ref{sec:sparse}.

\begin{proposition}\label{prop:upper}
Let $n\geq1$ be an integer, let $\Xcal\subseteq\Fn$ be a set of $N$
targets, and let $\epsilon\in(0,1).$ Consider the learning problem with
rows $\Acal=\Fn,$ targets $\Xcal,$ and $F(a,x)=\chi_a(x).$ Then for every
integer $m\geq1,$ the learner that stores the first $m$ samples and outputs
a target $x\in\Xcal$ that maximizes
\[
  \sum_{i=1}^mB_i\chi_{A_i}(x)
\]
has $(n+1)m$ bits of memory and succeeds with probability at least
$1-Ne^{-m\epsilon^2/8}.$
\end{proposition}

\begin{proof}
Storing a sample takes $n+1$ bits, which gives the claim about memory.
Condition on $X.$ For a fixed target $x\in\Xcal,$ the terms
$B_i\chi_{A_i}(x)$ are independent signs. By~\eqref{eq:law}, the
expectation of each of them is
\[
  \sum_{(a,b)}\frac{1+\epsilon b\chi_a(X)}{2\cdot2^n}\cdot b\chi_a(x)
  =\frac\epsilon{2^n}\sum_{a\in\Fn}\chi_a(X+x),
\]
which by~\eqref{eq:orthogonality} equals $\epsilon$ if $x=X,$ and $0$
otherwise. By Hoeffding's inequality (Fact~\ref{fact:hoeffding}) with
$\delta=\epsilon/2,$ the average $\frac1m\sum_{i=1}^mB_i\chi_{A_i}(X)$ is
at most $\epsilon/2$ with probability at most $e^{-m\epsilon^2/8},$ and for
each target $x\ne X,$ the average $\frac1m\sum_{i=1}^mB_i\chi_{A_i}(x)$ is
at least $\epsilon/2$ with at most the same probability. If none of these
$N$ events occurs, then $X$ is the unique maximizer, and the learner
outputs it. The union bound completes the proof.
\end{proof}

Taking $\Xcal=\Fn$ and $m=\lceil16n/\epsilon^2\rceil$ in
Proposition~\ref{prop:upper}, we obtain a learner for parity with noise
that reads $\lceil16n/\epsilon^2\rceil$ samples, has $O(n^2/\epsilon^2)$
bits of memory, and succeeds with probability at least $1-2^ne^{-2n}.$
This learner matches Theorem~\ref{main:parity} whenever the number of
samples that it reads is within the $2^{n/100}$ samples that the theorem
allows. This is the case if $\epsilon\geq5\sqrt n\,2^{-n/200},$ because
then
$\lceil16n/\epsilon^2\rceil\leq\frac{16}{25}\,2^{n/100}+1\leq2^{n/100}.$
Some $\epsilon\in(0,1)$ meets this condition whenever $n\geq1550.$ For such
$\epsilon,$ learning parity with noise from at most $2^{n/100}$ samples
requires memory of order $n^2/\epsilon^2,$ and memory of this order
suffices.

For smaller $\epsilon,$ this choice of sample size may exceed the budget
of Theorem~\ref{main:parity}. In fact, $\lceil16n/\epsilon^2\rceil\leq2^{n/100}$
if and only if $\epsilon\geq4\sqrt{n/\lfloor2^{n/100}\rfloor}.$
When $\epsilon^2\leq n/2^{1+n/100},$ the sample budget itself prevents
learning, regardless of memory. Indeed, by
Proposition~\ref{prop:samples}, every learner that reads at most
$2^{n/100}$ samples succeeds with probability at most
\[
  \sqrt{\frac{(1+\epsilon^2)^{2^{n/100}}}{2^n}}
  \leq\sqrt{\frac{e^{n/2}}{2^n}}<2^{-n/8},
\]
whatever its memory.

\section{Arbitrary concept classes}\label{sec:classes}

This section extends our lower bound from parities to the learning problem
of an arbitrary matrix $F.$ The proof of Theorem~\ref{thm:parity} used only
two properties of parities, both of which are consequences of Parseval's
identity: a marked row has few candidates (Lemma~\ref{lem:candidates}), and
random rows are rarely biased on a large set of targets
(Proposition~\ref{prop:bias}). We replace Parseval's identity with a
hypothesis on $F,$ which states that under every sufficiently flat
distribution on the targets, only a small fraction of the rows are biased.
This hypothesis directly provides the first property. We show that it also
implies a counterpart of the second (Proposition~\ref{prop:squares}), by an
argument that fits a distribution of maximum entropy to the biases of the
rows. The resulting lower bound is Theorem~\ref{thm:general}. In
Section~\ref{subsec:rect}, we derive from it a lower bound in terms of the
averages of $F$ on rectangles (Theorem~\ref{main:rect}), which is the
setting of previous work~\cite{GKLR21,GRT18}.

\subsection{Few biased rows}\label{subsec:few}

Let $F\in\{-1,1\}^{\Acal\times\Xcal}$ be a matrix. Recall from
Section~\ref{subsec:learning} that the bias $\beta_p(a)$ of a row $a$ under
a probability distribution $p$ on $\Xcal$ is the average answer to the
question $a$ when the target is drawn from $p.$ Our hypothesis on $F$
concerns distributions that are not too concentrated, in the following
sense.

\begin{definition}[Flat distribution]\label{def:flat}
Let $\lambda\geq1$ be a real number. A probability distribution $p$ on
$\Xcal$ is \emph{$\lambda$-flat} if $p(x)\leq\lambda/N$ for every
$x\in\Xcal.$
\end{definition}

\looseness=-1 Thus, a $\lambda$-flat distribution gives no target more than $\lambda$
times its probability under the uniform distribution. For example, the
uniform distribution on a set $D\subseteq\Xcal$ is $\lambda$-flat if and
only if $D$ has density at least $1/\lambda.$ Flat distributions arise
naturally in our framework: Lemma~\ref{lem:flat} states that at a vertex
$v$ with $\total(v)>0,$ the numbers $\live(v,x)/\total(v)$ are at most
$M^4/N,$ though their sum can be less than $1.$

\begin{definition}[Few biased rows]\label{def:few}
Let $\kappa,\nu,\alpha$ be positive real numbers. The matrix $F$ \emph{has
few biased rows with parameters $(\kappa,\nu,\alpha)$} if for every
$2^\nu$-flat probability distribution $p$ on $\Xcal,$ at most
$2^{-\kappa}\abs\Acal$ rows $a\in\Acal$ satisfy
$\abs{\beta_p(a)}>2^{-\alpha}.$
\end{definition}

In words, as long as what is known about the target is a $2^\nu$-flat
distribution, the answer to a question has absolute bias no
greater than $2^{-\alpha},$ except for a $2^{-\kappa}$ fraction of the
questions. The parameter $\nu$ specifies how flat the distribution must be,
$\kappa$ specifies how rare the predictable rows are, and $\alpha$
specifies how unpredictable the remaining rows are. Lowering any of the
three parameters weakens the property. The property also limits $\nu.$
Indeed, the distribution concentrated on a single target is $N$-flat, and
every row has bias $\pm1$ under it. Therefore,
\begin{equation}\label{eq:nuN}
  2^\nu<N
\end{equation}
for every matrix $F$ that has few biased rows with parameters
$(\kappa,\nu,\alpha).$

As a first example, consider the matrix of parities, given by
$\Acal=\Xcal=\Fn$ and $F(a,x)=\chi_a(x).$ If $p$ is a $2^\nu$-flat
probability distribution on $\Fn,$ then Parseval's identity
(Fact~\ref{fact:parseval}) gives
\[
  \sum_{a\in\Fn}\beta_p(a)^2=N\sum_{x\in\Fn}p(x)^2
  \leq N\cdot\frac{2^\nu}N\sum_{x\in\Fn}p(x)=2^\nu,
\]
so that fewer than $2^{\nu+2\alpha}$ rows $a$ satisfy
$\abs{\beta_p(a)}>2^{-\alpha}.$ Hence, the matrix of parities has few
biased rows with parameters $(\kappa,\nu,\alpha)$ whenever
$\kappa+\nu+2\alpha\leq n.$

As a second example, the lower bounds of~\cite{GKLR21,GRT18} are proved
for matrices that are $L_2$-extractors. In our notation, a matrix $F$ is a
\emph{$(k',\ell')$-$L_2$-extractor with error $2^{-r'}$} if for every
probability distribution $p$ on $\Xcal$ with
$N\sum_xp(x)^2\leq2^{2\ell'},$ at most $2^{-k'}\abs\Acal$ rows $a$ satisfy
$\abs{\beta_p(a)}\geq2^{-r'}.$ A $2^\nu$-flat distribution $p$ satisfies
$N\sum_xp(x)^2\leq2^\nu.$ Hence, every such matrix has few biased rows with
parameters $(k',2\ell',r').$

In Sections~\ref{subsec:entropy}--\ref{subsec:general-theorem}, we fix real
numbers $\kappa,\nu,\alpha\geq1000$ and a matrix
$F\in\{-1,1\}^{\Acal\times\Xcal}$ that has few biased rows with parameters
$(\kappa,\nu,\alpha).$

\subsection{Squared biases and maximum entropy}\label{subsec:entropy}

Our first result on matrices with few biased rows takes the place of the
bias bound for parities, Proposition~\ref{prop:bias}. The proof of that
proposition does not extend to a general matrix. It described a set $D$ of
targets by a sketch, each point of which costs $\log N$ bits to write down,
whereas an erased row now saves only $\kappa$ bits, and the hypothesis on
$F$ need not give $\log N=O(\kappa).$ The new proposition
bounds the squares of the biases, under every flat distribution at once.

\begin{proposition}[Squared biases]\label{prop:squares}
Let $\mu$ be a real number with $2\leq\mu\leq\nu,$ let $m$ be an integer
with $1\leq m\leq2^{\min\{\kappa,\alpha\}/100},$ and let
$a_1,a_2,\ldots,a_m$ be independent and uniformly random elements of
$\Acal.$ Then with probability at least $1-2^{-\kappa\mu/4},$ every
$2^\mu$-flat probability distribution $p$ on $\Xcal$ satisfies
\begin{equation}\label{eq:squares}
  \sum_{i=1}^m\beta_p(a_i)^2\leq13\mu.
\end{equation}
\end{proposition}

Again, the distribution $p$ may be chosen after the rows are seen. A row
that occurs at several positions is counted once for each position. The
bound~\eqref{eq:squares} does not depend on the number $m$ of rows.

The proof fits a distribution of maximum entropy to a few of the biases of
$p,$ one bias at a time. By the counting lemma, each fit predicts a small
bias for all but a few of the remaining rows, and each bias of $p$ that a
fit fails to predict costs the next fit an amount of entropy proportional
to the square of that bias. Since the entropy of a $2^\mu$-flat
distribution is within $\mu$ bits of the maximum, the squares cannot add
up to more than a quantity of order $\mu.$

For the rest of this subsection, fix $\mu$ and $m$ as in
Proposition~\ref{prop:squares}. For a probability distribution $q$ on
$\Xcal,$ let
\[
  I(q)=\sum_{x\in\Xcal}q(x)\ln(Nq(x)),
\]
with the usual convention that $0\ln0=0.$ This is the amount, in natural
units, by which the entropy of $q$ falls short of the entropy $\ln N$ of
the uniform distribution. The function $I$ is continuous and strictly
convex on the set of all probability distributions on $\Xcal,$ and it is
nonnegative, with $I(q)=0$ for the uniform distribution $q.$ If $q$ is
$2^\mu$-flat, then $\ln(Nq(x))\leq\mu\ln2$ whenever $q(x)>0,$ so that
\begin{equation}\label{eq:Ibound}
  0\leq I(q)\leq\mu\ln2.
\end{equation}
The next lemma shows that among the distributions in a convex set, moving
the bias of any one row away from its value under the minimizer of $I$
costs entropy, in the amount of at least half the square of the change.

\begin{lemma}\label{lem:cost}
Let $\Ccal$ be a convex set of probability distributions on $\Xcal,$ let
$q\in\Ccal$ minimize $I$ on $\Ccal,$ and let $q'\in\Ccal.$ Then for every
row $a\in\Acal,$
\[
  I(q')-I(q)\geq\frac12\bigl(\beta_{q'}(a)-\beta_q(a)\bigr)^2.
\]
\end{lemma}

\begin{proof}
For $0\leq z\leq1,$ let $q_z=(1-z)q+zq',$ which lies in $\Ccal,$ and let
$\phi(z)=I(q_z).$ Put
\[
  \delta=\beta_{q'}(a)-\beta_q(a)=\sum_{x\in\Xcal}F(a,x)(q'(x)-q(x)).
\]
The function $\phi$ is continuous on $[0,1].$ For $0<z<1,$ differentiating
twice and omitting the targets at which $q$ and $q'$ both vanish, we find
that
\[
  \phi''(z)=\sum_x\frac{(q'(x)-q(x))^2}{q_z(x)}
  \geq\biggl(\,\sum_xF(a,x)(q'(x)-q(x))\biggr)^2=\delta^2,
\]
where the second step follows from the Cauchy--Schwarz inequality and
$\sum_xq_z(x)F(a,x)^2=1.$ Hence, the function $\phi(z)-\delta^2z^2/2$ is
convex on $[0,1]$ and lies below its chord:
\[
  \phi(z)\leq(1-z)I(q)+zI(q')-\frac12\,\delta^2z(1-z).
\]
Since $q$ minimizes $I$ on $\Ccal,$ we have $I(q)\leq\phi(z).$ Subtracting
$I(q)$ from both sides of the last display, dividing by $z,$ and letting
$z\to0$ completes the proof.
\end{proof}

We define the distributions of maximum entropy that the proof uses. Fix
rows $a_1,a_2,\ldots,a_m\in\Acal.$ A \emph{constraint} is a pair
$(i,\theta)$ of a position $i\in\{1,2,\ldots,m\}$ and a number $\theta$
such that $\abs\theta$ is one of the \emph{thresholds}
$\frac1{4m},\frac2{4m},\ldots,1.$ A probability distribution $q$ on $\Xcal$
\emph{meets} this constraint if $\beta_q(a_i)\geq\theta>0$ or
$\beta_q(a_i)\leq\theta<0.$ In other words, the bias of the row $a_i$ under
$q$ must have the sign of $\theta$ and absolute value at least
$\abs\theta.$

Let $S$ be a set of constraints at distinct positions. The $2^\mu$-flat
distributions that meet every constraint in $S$ form a compact convex set.
If this set is nonempty, the \emph{fit} $q_S$ is the distribution in it
that minimizes $I,$ which is unique because $I$ is strictly convex. If the
set is empty, we let $q_S$ be the uniform distribution. In either case,
$q_S$ is $2^\mu$-flat, and it is determined by the constraints in $S$ and
the rows at their positions. The fit of the empty set of constraints is the
uniform distribution.

\begin{lemma}\label{lem:fit}
Let $a_1,a_2,\ldots,a_m$ be independent and uniformly random elements of
$\Acal.$ Then with probability at least $1-2^{-\kappa\mu/4},$ the
following holds for every integer $s\geq0$ and every set $S$ of $s$
constraints at distinct positions: fewer than $\lceil\mu\rceil+s$ of the
positions $i$ that carry no constraint in $S$ satisfy
$\abs{\beta_{q_S}(a_i)}>2^{-\alpha}.$
\end{lemma}

\begin{proof}
Let $n_0=\lceil\mu\rceil.$ Fix $s\geq0,$ and let $\Ecal_s$ be the set of
sequences $(a_1,a_2,\ldots,a_m)$ for which the property in the lemma fails
for some set $S$ of $s$ constraints. We apply Lemma~\ref{lem:count} with
$k=n_0+2s$ and $r=n_0+s;$ if $k>m,$ the set $\Ecal_s$ is empty. A sequence
in $\Ecal_s,$ with such a set $S$ and with $n_0+s$ positions that carry no
constraint in $S$ and satisfy $\abs{\beta_{q_S}(a_i)}>2^{-\alpha},$ is
described as follows.
\begin{enumerate}
\item The positions are those of the $s$ constraints and the $n_0+s$
others. The message specifies which $s$ of the $k$ positions carry
constraints, and the number $\theta$ of each constraint. Thus, there are
at most $Q=2^k(8m)^s$ messages.
\item The rows at the $n_0+s$ positions without constraints are erased.
\item The index of an erased row is its index in the set
$\{a\in\Acal:\abs{\beta_{q_S}(a)}>2^{-\alpha}\},$ whose elements are listed
in a fixed order of $\Acal.$ This set has at most $2^{-\kappa}\abs\Acal$
elements, because $q_S$ is $2^\mu$-flat and hence $2^\nu$-flat.
\end{enumerate}
The decoder computes $q_S$ from the constraints and the rows at their
positions, which are not erased. It can then form the set of the last item
and read off the erased rows. Since $m\leq2^{\kappa/100}$ and $s\leq r,$
\[
  Q\leq2^{2r}\cdot2^{(3+\kappa/100)s}\leq2^{(5+\kappa/100)r}.
\]
Using $k\leq2r$ and $\kappa\geq1000,$ we conclude from
Lemma~\ref{lem:count} that a uniformly random sequence lies in $\Ecal_s$
with probability at most
\[
  m^kQ\,2^{-\kappa r}\leq2^{\kappa r/50}\cdot2^{(5+\kappa/100)r}
  \cdot2^{-\kappa r}\leq2^{-\kappa r/3}=2^{-\kappa(n_0+s)/3}.
\]
Summing over $s\geq0$ gives a probability of at most
$2\cdot2^{-\kappa\mu/3}\leq2^{-\kappa\mu/4}.$
\end{proof}

\begin{proof}[Proof of Proposition~\ref{prop:squares}]
Fix rows $a_1,a_2,\ldots,a_m$ with the property in Lemma~\ref{lem:fit},
and fix a $2^\mu$-flat distribution $p.$ We will prove~\eqref{eq:squares}.
Order the positions as $i_1,i_2,\ldots,i_m$ so that the numbers
$b_c=\abs{\beta_p(a_{i_c})}$ are nonincreasing:
$b_1\geq b_2\geq\cdots\geq b_m.$ Let $b_c=0$ for $c>m,$ and let
$n_0=\lceil\mu\rceil.$

We build sets of constraints $S_0\subseteq S_1\subseteq S_2\subseteq\cdots,$
where $S_s$ consists of $s$ constraints at distinct positions, all of
which $p$ meets. Let $q_s$ denote the fit of $S_s,$ and let $\Ccal_s$ be
the set of $2^\mu$-flat distributions that meet every constraint in $S_s.$
Since $p\in\Ccal_s,$ the fit $q_s$ minimizes $I$ on $\Ccal_s.$ We start
with $S_0=\varnothing,$ so that $q_0$ is the uniform distribution and
$I(q_0)=0.$ Suppose that $S_s$ has been built, and let $c=n_0+2s.$ If
$b_c<1/m,$ the construction stops. In the complementary case, we obtain
$S_{s+1}$ by adding a constraint to $S_s,$ as follows.

Among the $c$ positions $i_1,i_2,\ldots,i_c,$ at most $s$ carry a
constraint in $S_s.$ By Lemma~\ref{lem:fit}, at most $n_0+s-1$ of the
others satisfy $\abs{\beta_{q_s}(a_i)}>2^{-\alpha}.$ Since
$s+(n_0+s-1)<c,$ one of these $c$ positions, call it $i^*,$ carries no
constraint in $S_s$ and satisfies
\[
  \abs{\beta_{q_s}(a_{i^*})}\leq2^{-\alpha},\qquad
  \abs{\beta_p(a_{i^*})}\geq b_c.
\]
The position $i^*$ need not be $i_c$: the number $b_c$ only sets the size
of the bias that the new constraint will force, and Lemma~\ref{lem:fit}
guarantees that some row with at least this bias under $p$ is still
nearly unbiased under the current fit. Let $\theta$ be the number with the sign
of $\beta_p(a_{i^*})$ and with $\abs\theta=\lfloor4mb_c\rfloor/(4m).$ As
$1/m\leq b_c\leq1,$ the number $\abs\theta$ is one of the thresholds, and
$b_c-\frac1{4m}\leq\abs\theta\leq b_c.$ Let $S_{s+1}$ be $S_s$ with the
constraint $(i^*,\theta)$ added. The distribution $p$ meets this
constraint.

We now compare the fits $q_s$ and $q_{s+1}.$ The latter meets every
constraint in $S_s,$ so it lies in $\Ccal_s.$ Its bias on the row
$a_{i^*}$ has the sign of $\theta$ and absolute value at least
$\abs\theta\geq b_c-\frac1{4m},$ whereas
$\abs{\beta_{q_s}(a_{i^*})}\leq2^{-\alpha}\leq\frac1{4m}$ because
$m\leq2^{\alpha/100}.$ Hence, the bias of the row $a_{i^*}$ changes by at
least $b_c-\frac1{2m}\geq b_c/2$ between $q_s$ and $q_{s+1},$ and
Lemma~\ref{lem:cost} gives $I(q_{s+1})-I(q_s)\geq b_c^2/8.$ As a result,
\begin{equation}\label{eq:pair}
  b_c^2+b_{c+1}^2\leq2b_c^2\leq16\bigl(I(q_{s+1})-I(q_s)\bigr).
\end{equation}

Let $s^*$ be the number of constraints when the construction stops, and
divide the sum $\sum_{c\geq1}b_c^2$ into three parts. The terms with
$c<n_0$ are at most $1$ each, and their sum is at most $n_0-1<\mu.$ The
terms with $n_0\leq c<n_0+2s^*$ come in consecutive pairs, one pair for
each constraint added, and by~\eqref{eq:pair} and~\eqref{eq:Ibound} their
sum is at most
\[
  16\bigl(I(q_{s^*})-I(q_0)\bigr)\leq16\mu\ln2<11.1\mu.
\]
The terms with $c\geq n_0+2s^*$ are less than $1/m^2$ each, and at most
$m$ of them are nonzero, so that their sum is less than $1.$ Altogether,
\[
  \sum_{i=1}^m\beta_p(a_i)^2=\sum_{c\geq1}b_c^2<\mu+11.1\mu+1\leq13\mu.
\]
By Lemma~\ref{lem:fit}, the rows have the property used in this argument
with probability at least $1-2^{-\kappa\mu/4}.$
\end{proof}

\subsection{Marked steps and overflow}\label{subsec:general-overflow}

We now return to branching programs. We use the framework of
Sections~\ref{sec:mass} and~\ref{sec:scan} with
\[
  M=2^{\nu/100},\qquad\gamma=2^{-\alpha},
\]
so that $M\geq1024$ and, by~\eqref{eq:nuN}, $N>2^\nu=M^{100}.$ The number
$\nu$ thus plays the role that $n$ played for parities. As before, we
consider a branching program of length $\ell$ and width $w$ and a layer
$t\in\{1,2,\ldots,\ell\}.$ In this subsection, we assume that
\begin{align}
  \ell&\leq2^{\min\{\kappa,\nu,\alpha\}/100},\label{eq:glength}\\
  \log w&\leq1+\frac\kappa{100}+2^{-23}\,\frac{\kappa\nu}{\epsilon^2}.
  \label{eq:gwidth}
\end{align}
In particular, $\ell\leq M.$

The marking threshold is now positive, for the following reason. When
$\sigma_i>0,$ the quotient $\rho_i/\sigma_i$ is the bias of the row
$A_i\st$ under the distribution proportional to
$\live(V_{i-1}\st,\cdot)h_i.$ Our hypothesis on $F$ counts the rows whose
absolute bias exceeds $2^{-\alpha}$ and says nothing about the rows of smaller bias.
Accordingly, a step is marked only when this absolute bias exceeds $2^{-\alpha}.$
For parities, Parseval's identity counts the rows of any given bias, which
is why we were able to take $\gamma=0.$ The price of a positive marking
threshold is that an unmarked step can raise the prediction by a factor of
$1+\epsilon2^{-\alpha},$ and the multiplier in the forecast lemma accounts
for it.

\begin{lemma}\label{lem:gcandidates}
For every vertex $v$ and every function $h$ on $\Xcal$ with
$0\leq h\leq M,$ the set $R(v,h)$ has at most $2^{-\kappa}\abs\Acal$
elements.
\end{lemma}

\begin{proof}
Let $\sigma=\sum_x\live(v,x)h(x).$ The left-hand side
of~\eqref{eq:candidates} is at most $\sigma.$ Thus, if some row
satisfies~\eqref{eq:candidates}, then $\sigma>M^{-4}\total(v)\geq0,$ and
$p=\live(v,\cdot)h/\sigma$ is a probability distribution on $\Xcal.$ By
Lemma~\ref{lem:flat} and the bound $h\leq M,$ we have
$\live(v,x)h(x)\leq(M^5/N)\total(v)$ for every $x.$ Dividing by
$\sigma>M^{-4}\total(v),$ we obtain
\[
  p(x)<\frac{M^9}N\leq\frac{2^\nu}N,
\]
so that $p$ is $2^\nu$-flat. Dividing~\eqref{eq:candidates}
by $\sigma$ shows that every row $a\in R(v,h)$ satisfies
$\abs{\beta_p(a)}>2^{-\alpha}.$ The distribution $p$ does not depend on
$a,$ and $F$ has few biased rows with parameters $(\kappa,\nu,\alpha).$
\end{proof}

The flatness of the live mass and the two terms of the marking rule are
what make the distribution $p$ in this proof flat and the candidates
biased under it. By Lemma~\ref{lem:gcandidates}, the hypothesis of
Lemma~\ref{lem:rare} holds, and each erased row saves $\kappa$ bits. The
mark budget for a general matrix is
\[
  K=\Bigl\lfloor2^{-18}\,\frac\nu{\epsilon^2}\Bigr\rfloor.
\]

\begin{proposition}\label{prop:gfewmarks}
Let $\epsilon<2^{-10}.$ Then for every vertex $u$ in layers
$0,1,\ldots,t-1,$ the scan with coins from $u$ has at least $K$ marked
steps with probability at most $M^{-12}.$
\end{proposition}

\begin{proof}
Since $\epsilon<2^{-10},$ we have $K\geq\nu$ and
$K\geq2^{-19}\nu/\epsilon^2.$ In particular,
$2^{-23}\kappa\nu/\epsilon^2\leq\kappa K/16,$ and~\eqref{eq:gwidth} gives
\begin{equation}\label{eq:gwidthK}
  \log w\leq1+\frac\kappa{100}+\frac{\kappa K}{16}\leq\frac{\kappa K}8.
\end{equation}
As in the proof of Proposition~\ref{prop:fewmarks}, fewer than $K/4$ of
the first $K$ coins show tails with probability at most $e^{-K/8}.$
Condition on the labels and on coins such that the number $r$ of tails
among $C_1,C_2,\ldots,C_K$ is at least $K/4.$ The scan from $u$ has at
most $\ell\leq2^{\kappa/100}$ steps. By Lemmas~\ref{lem:gcandidates}
and~\ref{lem:rare}, it has at least $K$ marked steps with conditional
probability at most
\[
  2^{\kappa K/100}\,w\,2^{-\kappa r}
  \leq2^{\kappa r/25}\cdot2^{\kappa r/2}\cdot2^{-\kappa r}
  \leq2^{-\kappa r/3}\leq2^{-\kappa K/12},
\]
where the first step uses $K\leq4r$ and the bound
$w\leq2^{\kappa K/8}\leq2^{\kappa r/2}$ from~\eqref{eq:gwidthK}. Averaging
over the labels and the coins, we conclude that the scan has at least $K$
marked steps with probability at most
\[
  e^{-K/8}+2^{-\kappa K/12}\leq M^{-16}+M^{-32}\leq M^{-12},
\]
where the first step holds because
$e^{-K/8}\leq e^{-\nu/8}\leq2^{-16\nu/100}$ and
$2^{-\kappa K/12}\leq2^{-83\nu},$ in view of $K\geq\nu$ and
$\kappa\geq1000.$
\end{proof}

Proposition~\ref{prop:squares} yields a bias bound of the same form as
Proposition~\ref{prop:bias}, with $\nu$ in place of $n.$

\begin{corollary}\label{cor:gbias}
Let $m$ be an integer with $1\leq m\leq2^{\min\{\kappa,\alpha\}/100},$ and
let $a_1,a_2,\ldots,a_m$ be independent and uniformly random elements of
$\Acal.$ Then with probability at least $1-M^{-31},$ every set
$D\subseteq\Xcal$ of density at least $M^{-12}$ and every set
$J\subseteq\{1,2,\ldots,m\}$ satisfy
\begin{equation}\label{eq:gbias}
  \sum_{i\in J}\abs{\beta_D(a_i)}\leq\frac54\sqrt{\nu\abs J}.
\end{equation}
\end{corollary}

\begin{proof}
Let $\mu=12\nu/100,$ so that $2^\mu=M^{12}.$ The uniform distribution on a
set $D$ of density at least $M^{-12}$ is $2^\mu$-flat.
When~\eqref{eq:squares} holds for every $2^\mu$-flat distribution, the
Cauchy--Schwarz inequality gives
\[
  \sum_{i\in J}\abs{\beta_D(a_i)}
  \leq\sqrt{\abs J\sum_{i\in J}\beta_D(a_i)^2}
  \leq\sqrt{13\mu\abs J}\leq\frac54\sqrt{\nu\abs J}.
\]
By Proposition~\ref{prop:squares}, this fails with probability at most
$2^{-\kappa\mu/4}=M^{-3\kappa}\leq M^{-31}.$
\end{proof}

With these ingredients in hand, the overflow probability is bounded as it
was for parities.

\begin{proposition}\label{prop:goverflow}
If $\epsilon<2^{-10},$ then the overflow probability of the scan with coins
satisfies $\omega\leq M^{-9}.$ If $\epsilon\geq2^{-10},$ then the overflow
probability of the scan without coins satisfies $\omega\leq M^{-9}.$
\end{proposition}

\begin{proof}
Fix a vertex $u$ with $\layer(u)=j<t.$ The scan from $u$ has
$t-j\leq2^{\min\{\kappa,\alpha\}/100}$ steps, by~\eqref{eq:glength}.

Suppose first that $\epsilon<2^{-10}.$ By
Proposition~\ref{prop:gfewmarks} and Corollary~\ref{cor:gbias}, the
following holds with probability at least $1-M^{-12}-M^{-31}$: the scan
with coins from $u$ has fewer than $K$ marked steps, and~\eqref{eq:gbias}
holds, with the rows $A_{j+1}\st,A_{j+2}\st,\ldots,A_t\st$ in place of
$a_1,a_2,\ldots,a_m,$ for every set $D$ of density at least $M^{-12}$ and
every set $J$ of steps. In this event, the overflow set $D=D_{j+1}$ of the
last step has density less than $M^{-12}.$ Indeed, in the complementary
case, Lemma~\ref{lem:overflow}\ref{item:overflow-coins}
and~\eqref{eq:gbias} for the set $J$ of kept steps give
\[
  \frac{\ln M}{2\epsilon}<\sum_{i\in J}\abs{\beta_D(A_i\st)}
  \leq\frac54\sqrt{\nu K}\leq\frac54\cdot2^{-9}\,\frac\nu\epsilon,
\]
where the last step uses $K\leq2^{-18}\nu/\epsilon^2.$ This forces
$\ln M<\frac52\cdot2^{-9}\nu,$ which contradicts $\ln M=(\nu\ln2)/100.$
Hence, $\Exp[\abs{D_{j+1}}/N]\leq M^{-12}+M^{-31}+M^{-12}\leq M^{-9}.$

Suppose now that $\epsilon\geq2^{-10},$ and let
$k=\lfloor\nu/(200\epsilon)\rfloor.$ Since $\epsilon<1$ and $\nu\geq1000,$
we have $k\geq5$ and $k\geq\nu/(400\epsilon).$ As $\epsilon\geq2^{-10},$
\[
  2^{-23}\,\frac{\kappa\nu}{\epsilon^2}
  \leq2^{-13}\,\frac{\kappa\nu}\epsilon
  \leq\frac{\kappa\nu}{1600\epsilon}\leq\frac{\kappa k}4.
\]
Since also $1+\kappa/100\leq\kappa k/4,$ the bound~\eqref{eq:gwidth} gives
$\log w\leq\kappa k/2.$ By
Lemma~\ref{lem:overflow}\ref{item:overflow-nocoins}, the overflow set
$D_{j+1}$ of the scan without coins from $u$ is empty unless this scan has
more than $(\ln M)/\epsilon$ marked steps, and hence at least $k$ of them,
because $(\ln M)/\epsilon=(\nu\ln2)/(100\epsilon)>k.$ By
Lemmas~\ref{lem:gcandidates} and~\ref{lem:rare} with $r=k,$ the latter
event has probability at most
\[
  2^{\kappa k/100}\,w\,2^{-\kappa k}\leq2^{-\kappa k/3}\leq M^{-9},
\]
where the last step holds because $\kappa k/3\geq\nu/2.$ Therefore,
$\Exp[\abs{D_{j+1}}/N]\leq\Prob[D_{j+1}\ne\varnothing]\leq M^{-9}.$
\end{proof}

\subsection{The general lower bound}\label{subsec:general-theorem}

We now establish the main result of this section.

\begin{theorem}\label{thm:general}
Let $\kappa,\nu,\alpha\geq1000$ be real numbers, and let
$F\in\{-1,1\}^{\Acal\times\Xcal}$ be a matrix that has few biased rows with
parameters $(\kappa,\nu,\alpha).$ Let $\epsilon\in(0,1).$ Consider a
branching program for the learning problem of $F$ with noise parameter
$\epsilon,$ of length at most $2^{\min\{\kappa,\nu,\alpha\}/100}$ and
width $w,$ where
\[
  \log w\leq1+\frac\kappa{100}+2^{-23}\,\frac{\kappa\nu}{\epsilon^2}.
\]
Then the program succeeds with probability at most $2^{-\nu/100}.$
\end{theorem}

\begin{proof}
The program satisfies~\eqref{eq:glength} and~\eqref{eq:gwidth}. Fix a layer
$t\in\{1,2,\ldots,\ell\},$ and consider the scan with coins if
$\epsilon<2^{-10},$ and the scan without coins otherwise. In either case,
$\omega\leq M^{-9}$ by Proposition~\ref{prop:goverflow}. Since
$\gamma=2^{-\alpha},$ Corollary~\ref{cor:retire} gives
\[
  \Prob[\tau=t]\leq(1+\epsilon2^{-\alpha})^t
  \bigl(M^{-3}+t\epsilon M^{-4}+tM^{-4}\bigr)
  \leq\frac43\cdot3M^{-3}=4M^{-3}.
\]
Here we used $t\leq\ell\leq M$ and $\epsilon<1,$ along with
$(1+\epsilon2^{-\alpha})^t\leq\exp(t2^{-\alpha})
\leq\exp(2^{-99\alpha/100})\leq4/3,$ which is valid because
$t\leq2^{\alpha/100}$ and $\alpha\geq1000.$ By Lemma~\ref{lem:success} and
the inequality $N>M^{100},$ we conclude that
\[
  \Prob[\outp(V_\ell)=X]\leq\frac{M^4}N+\sum_{t=1}^\ell\Prob[\tau=t]
  <M^{-96}+4M^{-2}\leq M^{-1},
\]
where the last step uses $M\geq1024.$
\end{proof}

As with parities, the theorem extends to learners that are randomized and
may stop early.

\begin{corollary}\label{cor:general}
Let $\kappa,\nu,\alpha\geq1000$ be real numbers, and let
$F\in\{-1,1\}^{\Acal\times\Xcal}$ be a matrix that has few biased rows with
parameters $(\kappa,\nu,\alpha).$ Let $\epsilon\in(0,1).$ Then in the
learning problem of $F$ with noise parameter $\epsilon,$ every learner that
reads at most $2^{\min\{\kappa,\nu,\alpha\}/100}$ samples and has at most
$2^{-23}\kappa\nu/\epsilon^2$ bits of memory succeeds with probability at
most $2^{-\nu/100}.$
\end{corollary}

\begin{proof}
Suppose that the learner reads at most $\ell$ samples and has $w$ memory
states, where $\ell=\lfloor2^{\min\{\kappa,\nu,\alpha\}/100}\rfloor$ and
$\log w\leq2^{-23}\kappa\nu/\epsilon^2.$ By
Proposition~\ref{prop:learners}, there is a branching program of length
$\ell$ and width at most $(\ell+1)w\leq2\ell w$ that succeeds with at least
the same probability as the learner. Since $\log\ell\leq\kappa/100,$ the width of this program satisfies
the hypothesis of Theorem~\ref{thm:general}. The other bound on the width
in Proposition~\ref{prop:learners} is of no use here, because $N$ may be
much larger than the width that the theorem allows.
\end{proof}

The memory bound in these results is of order $\kappa\nu/\epsilon^2.$ As
for parities, it is the product of two quantities. Each marked row that is
erased from the description of a fair walk saves $\kappa$ bits, because it
is one of a $2^{-\kappa}$ fraction of the rows. In turn, when $\epsilon<2^{-10}$ and
the bias bound of Corollary~\ref{cor:gbias} holds, a scan can afford
about $\nu/\epsilon^2$ marked steps before its scores can exceed the cap
on a set of targets of density $M^{-12}.$ For parities, $\kappa$ and $\nu$
are both proportional to $n.$

\begin{remark}\label{rem:gparity}
By the first example in Section~\ref{subsec:few}, the matrix of parities
has few biased rows with parameters
$(\kappa,\nu,\alpha)=(n/2,n/4,n/8).$ For $n\geq8000,$
Corollary~\ref{cor:general} then shows that a learner for parity with noise
that reads at most $2^{n/800}$ samples and has at most
$2^{-26}n^2/\epsilon^2$ bits of memory succeeds with probability at most
$2^{-n/400}.$ This is Theorem~\ref{main:parity} with different constants.
Thus, this section contains a second proof of our lower bound for
parities. It differs from the proof in Section~\ref{sec:parity} mainly in
the bias bound, which Section~\ref{sec:parity} derives from Parseval's
identity and a sketch of the set $D$ (Proposition~\ref{prop:bias}), and
this section derives from maximum entropy
(Proposition~\ref{prop:squares}). The second proof also involves a positive
marking threshold and the resulting multiplier in the forecast lemma,
which the proof in Section~\ref{sec:parity} does not need.
\end{remark}

\begin{remark}\label{rem:extractor}
By the second example in Section~\ref{subsec:few},
Theorem~\ref{thm:general} and Corollary~\ref{cor:general} apply to every
$(k',\ell')$-$L_2$-extractor with error $2^{-r'}$ such that $k',$
$2\ell',$ and $r'$ are at least $1000.$ In this case,
$\kappa\nu=2k'\ell'.$
\end{remark}

\subsection{From rectangles to few biased rows}\label{subsec:rect}

A hypothesis that is often easier to verify than that of
Theorem~\ref{thm:general} involves only the averages of $F$ over
rectangles.

\begin{definition}[Rectangle condition]\label{def:rect}
Let $k,d,r$ be nonnegative real numbers. A matrix
$F\in\{-1,1\}^{\Acal\times\Xcal}$ satisfies the \emph{rectangle condition
with parameters $(k,d,r)$} if
\begin{equation}\label{eq:rect}
  \biggl\lvert\frac1{\abs C\,\abs D}\sum_{a\in C}\sum_{x\in D}F(a,x)
  \biggr\rvert\leq2^{-r}
\end{equation}
for all sets $C\subseteq\Acal$ and $D\subseteq\Xcal$ with
$\abs C\geq2^{-k}\abs\Acal$ and $\abs D\geq2^{-d}N.$
\end{definition}

This is the condition under which Garg, Raz, and Tal~\cite{GRT18} state
their lower bound for learning without noise, and Garg, Kothari, Liu, and
Raz~\cite{GKLR21} state their lower bound for learning with noise. Our
lower bound under this condition is Theorem~\ref{main:rect} from the
introduction, which we restate for convenience.

\begin{restated}{Theorem~\ref*{main:rect}}{Rectangle theorem, restated}
Let $k,d\geq2$ and $r\geq4096$ be integers, and let
$F\in\{-1,1\}^{\Acal\times\Xcal}$ be a matrix that satisfies the rectangle
condition with parameters $(k,d,r).$ Let $\epsilon\in(0,1).$ Then in the
learning problem of $F$ with noise parameter $\epsilon,$ every learner that
reads at most $2^{r/512}$ samples and has at most
\[
  2^{-28}\,\frac{(k+r)(d+r)}{\epsilon^2}
\]
bits of memory succeeds with probability at most $2^{-(d+r)/500}.$
\end{restated}

In words, if $F$ is nearly balanced on every rectangle that contains at
least a $2^{-k}$ fraction of the rows and at least a $2^{-d}$ fraction of
the columns, then learning requires memory of order
$(k+r)(d+r)/\epsilon^2$ or $2^{\Omega(r)}$ samples. For sufficiently large
$k,d,r,$ the lower bound stated in~\cite{GKLR21} is memory of order
$kd/\epsilon$ or $2^{\Omega(r)}$ samples. The main improvement is the
second power of $1/\epsilon.$ The additional terms $r$ come from an
averaging step in our proof (Lemma~\ref{lem:mixing}). As in
Remark~\ref{rem:norm}, if a label is correct with probability
$\frac12+\epsilon',$ the memory bound of Theorem~\ref{main:rect} reads
$2^{-30}(k+r)(d+r)/\epsilon'^2.$

We will derive Theorem~\ref{main:rect} from Corollary~\ref{cor:general}. For
probability distributions $P$ on $\Acal$ and $Q$ on $\Xcal,$ let
\[
  \avgF(P,Q)=\sum_{a\in\Acal}\sum_{x\in\Xcal}P(a)Q(x)F(a,x)
  =\sum_{a\in\Acal}P(a)\beta_Q(a).
\]
This is the average of $F$ when the row is drawn from $P$ and the target
from $Q.$ It is linear in $P$ and linear in $Q,$ and the left-hand side
of~\eqref{eq:rect} is $\abs{\avgF(P,Q)}$ for the uniform distributions $P$
on $C$ and $Q$ on $D.$ In analogy with Definition~\ref{def:flat}, we call a
probability distribution $P$ on $\Acal$ \emph{$\lambda$-flat} if
$P(a)\leq\lambda/\abs\Acal$ for every row $a.$

The rectangle condition is about uniform distributions on large sets,
whereas the property of having few biased rows is about flat
distributions. Two steps lead from one to the other. The first passes from
sets to distributions.

\begin{lemma}\label{lem:sets}
Let $k,d,r$ be nonnegative real numbers, and let
$F\in\{-1,1\}^{\Acal\times\Xcal}$ be a matrix that satisfies the rectangle
condition with parameters $(k,d,r).$ Let $P$ be a probability distribution
on $\Acal$ with $P(a)\leq1/\lceil2^{-k}\abs\Acal\rceil$ for every $a,$ and
let $Q$ be a probability distribution on $\Xcal$ with
$Q(x)\leq1/\lceil2^{-d}N\rceil$ for every $x.$ Then
$\abs{\avgF(P,Q)}\leq2^{-r}.$
\end{lemma}

\begin{proof}
We will use the following observation. Let $\phi$ be a real function on a
finite set $Y,$ let $m\geq1$ be an integer, and let $W$ be a probability
distribution on $Y$ with $W(y)\leq1/m$ for every $y.$ Then $Y$ has at least
$m$ elements, and $\sum_yW(y)\phi(y)$ is at most the average of $\phi$ over
a set $S$ of $m$ elements of $Y$ on which $\phi$ is largest. Indeed, let
$\phi_0$ be the smallest value of $\phi$ on $S.$ Then
\[
  \sum_{y\in Y}W(y)(\phi(y)-\phi_0)\leq\frac1m\sum_{y\in S}(\phi(y)-\phi_0),
\]
because the terms with $y\notin S$ are at most $0,$ and the terms with
$y\in S$ are nonnegative and have $W(y)\leq1/m.$

Apply this observation to the function $\beta_Q$ on $\Acal,$ with
$m=\lceil2^{-k}\abs\Acal\rceil.$ It gives a set $C$ of $m$ rows such that
$\avgF(P,Q)$ is at most the average of $\beta_Q$ over $C.$ This average
equals $\sum_xQ(x)\psi(x),$ where $\psi(x)$ is the average of $F(a,x)$ over
$a\in C.$ Apply the observation again, to the function $\psi$ on $\Xcal$
with $m=\lceil2^{-d}N\rceil.$ It gives a set $D$ of
$\lceil2^{-d}N\rceil$ targets such that $\avgF(P,Q)$ is at most the
average of $F$ over $C\times D.$ By~\eqref{eq:rect}, this average is at
most $2^{-r}.$ The same argument for the matrix $-F$ gives
$\avgF(P,Q)\geq-2^{-r}.$
\end{proof}

The second step mixes a distribution with the uniform distribution, which
lets us express the original average as a signed combination of four
averages that the first step controls. This step is the source of the
additional terms $r$ in Theorem~\ref{main:rect}. For uniform distributions
on sets, an inequality of this kind is due to Garg, Raz, and
Tal~\cite{GRT18}, who showed that the rectangle condition with parameters
$(k,d,r)$ implies the same condition with parameters
$(k+\Omega(r),d+\Omega(r),\Omega(r)).$

\begin{lemma}[Mixing]\label{lem:mixing}
Let $k,d\geq2$ and $r\geq4096$ be integers, and let
$F\in\{-1,1\}^{\Acal\times\Xcal}$ be a matrix that satisfies the rectangle
condition with parameters $(k,d,r).$ Put $r_0=\lfloor r/4\rfloor.$
\begin{enumerate}
\item\label{item:mixing-size}
$2^{-k}\abs\Acal>1$ and $2^{-d}N>1.$
\item\label{item:mixing-flat}
If $P$ is a $2^{k+r_0}$-flat probability distribution on $\Acal$ and $Q$
is a $2^{d+r_0}$-flat probability distribution on $\Xcal,$ then
$\abs{\avgF(P,Q)}\leq2^{-r_0}.$
\end{enumerate}
\end{lemma}

\begin{proof}
\ref{item:mixing-size}
Suppose that $2^{-k}\abs\Acal\leq1.$ Let $C$ consist of a single row $a,$
and let $D$ be the larger of the two sets $\{x:F(a,x)=1\}$ and
$\{x:F(a,x)=-1\}.$ Then $\abs C\geq2^{-k}\abs\Acal$ and
$\abs D\geq N/2\geq2^{-d}N,$ and $F$ is constant on $C\times D.$ This
contradicts~\eqref{eq:rect}. The second inequality follows in the same way
from a single target and the larger of its two sets of rows.

\ref{item:mixing-flat}
Let $c=2^{r_0+2},$ let $U$ be the uniform distribution on $\Acal,$ and let
\[
  P'=\frac1cP+\Bigl(1-\frac1c\Bigr)U,
\]
so that $P=cP'-(c-1)U.$ For every row $a,$
\[
  P'(a)\leq\frac{2^{k+r_0}}{c\abs\Acal}+\frac1{\abs\Acal}
  =\frac{2^{k-2}+1}{\abs\Acal}\leq\frac{2^{k-1}}{\abs\Acal}
  \leq\frac1{\lceil2^{-k}\abs\Acal\rceil}.
\]
The last two steps use $k\geq2$ and the inequality
$\lceil2^{-k}\abs\Acal\rceil\leq2\cdot2^{-k}\abs\Acal,$ which holds
by~\ref{item:mixing-size}. Define $Q'$ in the same way from $Q$ and the
uniform distribution $U'$ on $\Xcal,$ so that $Q=cQ'-(c-1)U'$ and
$Q'(x)\leq1/\lceil2^{-d}N\rceil$ for every $x.$ The uniform distributions
$U$ and $U'$ obey the same bounds. Hence, Lemma~\ref{lem:sets} applies to
each of the pairs $(P',Q'),$ $(P',U'),$ $(U,Q'),$ and $(U,U').$ Expanding
$\avgF(P,Q)$ by linearity, we obtain
\[
  \abs{\avgF(P,Q)}\leq\bigl(c^2+2c(c-1)+(c-1)^2\bigr)2^{-r}
  =(2c-1)^22^{-r}<2^{2r_0+6-r}\leq2^{-r_0},
\]
where the last step holds because $3r_0+6\leq r.$
\end{proof}

In words, a distribution that is $2^{k+r_0}$-flat is a combination, with
coefficients of magnitude about $2^{r_0},$ of the uniform distribution and
a distribution that is $2^k$-flat. Doing this for the rows and for the
targets multiplies the error $2^{-r}$ by about $2^{2r_0},$ and $r_0$ is
chosen so that an error of $2^{-r_0}$ remains.

\begin{proposition}\label{prop:rectfew}
Let $k,d\geq2$ and $r\geq4096$ be integers, and let
$F\in\{-1,1\}^{\Acal\times\Xcal}$ be a matrix that satisfies the rectangle
condition with parameters $(k,d,r).$ Then $F$ has few biased rows with
parameters $(k+r_0-1,d+r_0,r_0),$ where $r_0=\lfloor r/4\rfloor.$
\end{proposition}

\begin{proof}
Let $Q$ be a $2^{d+r_0}$-flat distribution on $\Xcal,$ and
suppose that more than $2^{-(k+r_0-1)}\abs\Acal$ rows $a$ satisfy
$\abs{\beta_Q(a)}>2^{-r_0}.$ Then there is a set $C$ of at least
$2^{-(k+r_0)}\abs\Acal$ of these rows on which $\beta_Q$ has the same
sign. The uniform distribution $P$ on $C$ is $2^{k+r_0}$-flat, and
$\abs{\avgF(P,Q)}>2^{-r_0}.$ This contradicts
Lemma~\ref{lem:mixing}\ref{item:mixing-flat}.
\end{proof}

\begin{proof}[Proof of Theorem~\ref{main:rect}]
Let $r_0=\lfloor r/4\rfloor,$ and put $\kappa=k+r_0-1,$ $\nu=d+r_0,$ and
$\alpha=r_0.$ Since $r\geq4096,$ we have $r_0\geq1024$ and
$r_0-1\geq r/5.$ Hence, $\kappa,\nu,\alpha\geq1000$ and
$\min\{\kappa,\nu,\alpha\}=r_0,$ and moreover
\[
  \kappa\geq\frac{k+r}5,\qquad\nu\geq\frac{d+r}5,\qquad
  \frac r{512}\leq\frac{r_0}{100}.
\]
By Proposition~\ref{prop:rectfew}, the matrix $F$ has few biased rows with
parameters $(\kappa,\nu,\alpha).$ The learner reads at most
$2^{r/512}\leq2^{\min\{\kappa,\nu,\alpha\}/100}$ samples, and the number
of bits of its memory is at most
\[
  2^{-28}\,\frac{(k+r)(d+r)}{\epsilon^2}
  \leq2^{-28}\cdot25\,\frac{\kappa\nu}{\epsilon^2}
  \leq2^{-23}\,\frac{\kappa\nu}{\epsilon^2}.
\]
By Corollary~\ref{cor:general}, the learner succeeds with probability at
most $2^{-\nu/100}\leq2^{-(d+r)/500}.$
\end{proof}

\section{Sparse parities}\label{sec:sparse}

As an application of Theorem~\ref{main:rect}, we prove memory lower bounds
for learning parities in which the target, or the rows, have few ones. We
then compare these lower bounds with an upper bound, and show that they
are of the largest order that Theorem~\ref{main:rect} can give.

Throughout this section, $n$ and $s$ are integers with $1\leq s\leq n/2.$
The \emph{weight} of a vector in $\Fn$ is the number of its coordinates
that are equal to $1,$ and $\Scal\subseteq\Fn$ denotes the set of vectors
of weight exactly $s.$ We consider two learning problems, both with
$F(a,x)=\chi_a(x).$ In the \emph{sparse-target problem}, we have
$\Acal=\Fn$ and $\Xcal=\Scal$: the unknown vector has exactly $s$ ones, and
the equations are arbitrary. In the \emph{sparse-row problem}, we have
$\Acal=\Scal$ and $\Xcal=\Fn$: the unknown vector is arbitrary, and each
equation involves exactly $s$ of its coordinates. The matrix of either
problem is the transpose of the matrix of the other.

\subsection{The lower bound for sparse parities}\label{subsec:sparse-lower}

Our lower bound for sparse parities is Theorem~\ref{main:sparse} from the
introduction, which we restate for convenience.

\begin{restated}{Theorem~\ref*{main:sparse}}{Sparse parities, restated}
There is an absolute constant $c_0>0$ such that the following holds. Let
$n$ and $s$ be integers with $1\leq s\leq n/2,$ let $\epsilon\in(0,1),$ and
let $g$ be a real number with $1\leq g\leq\log(n/s)$ and $sg\geq1/c_0.$
Then in each of the sparse-target and sparse-row problems with noise
parameter $\epsilon,$ every learner that reads at most $2^{c_0sg}$ samples
and has at most
\[
  c_0\,\frac{nsg^2}{2^g\epsilon^2}
\]
bits of memory succeeds with probability at most $2^{-c_0sg}.$
\end{restated}

With $g=1$ and $s$ sufficiently large, Theorem~\ref{main:sparse} shows that learning a sparse parity
requires memory of order $ns/\epsilon^2$ or $2^{\Omega(s)}$ samples. A
larger $g$ makes the bound hold for more samples. Once $g\geq3,$ increasing $g$ further comes
at the price of a weaker memory bound, because the factor $g^2/2^g$
decreases for $g\geq2/\ln2.$ For example, if $s\leq n^{0.9},$ then one can
take $g=\frac1{100}\log s$ for large $s,$ because
$\log(n/s)\geq\frac19\log s.$ The theorem then gives memory of order
$ns^{0.99}(\log s)^2/\epsilon^2$ or $s^{\Omega(s)}$ samples.

In the sparse-row problem with even $s,$ a target and its complement
receive the same label from every row, so that no learner succeeds with
probability greater than $1/2.$ Theorem~\ref{main:sparse} is a statement
about recovering $X$ exactly, and it is consistent with this fact.

The proof of Theorem~\ref{main:sparse} verifies the rectangle condition by
means of the following bound on the moments of the biases.

\begin{lemma}\label{lem:moment}
Let $D\subseteq\Scal$ be nonempty, and let $q\geq1$ be an integer. Then
\[
  \frac1{2^n}\sum_{a\in\Fn}\beta_D(a)^{2q}
  \leq\Bigl(\frac{\abs\Scal}{\abs D}\Bigr)^{2q}
      \Bigl(\frac{8qs}n\Bigr)^{qs}.
\]
\end{lemma}

\begin{proof}
Let $x_1,x_2,\ldots,x_{2q}$ be independent and uniformly random elements
of $D.$ Then $\beta_D(a)^{2q}=\Exp[\chi_a(x_1+x_2+\cdots+x_{2q})]$ for
every $a,$ and by~\eqref{eq:orthogonality}, the left-hand side of the
claimed inequality equals $\Prob[x_1+x_2+\cdots+x_{2q}=0].$ Let
$y_1,y_2,\ldots,y_{2q}$ be independent and uniformly random elements of
$\Scal.$ They all lie in $D$ with probability $(\abs D/\abs\Scal)^{2q},$
and conditioned on this event they are independent and uniformly random in
$D.$ Hence,
\[
  \Prob[x_1+x_2+\cdots+x_{2q}=0]
  \leq\Bigl(\frac{\abs\Scal}{\abs D}\Bigr)^{2q}
       \Prob[y_1+y_2+\cdots+y_{2q}=0].
\]
To bound the last probability, generate each $y_i$ from a uniformly random
sequence of $s$ distinct coordinates, namely, the coordinates in which
$y_i$ is $1.$ Altogether these sequences have $2qs$ entries, and there are
$(n(n-1)\cdots(n-s+1))^{2q}\geq(n/2)^{2qs}$ equally likely outcomes, where
the inequality holds because $s\leq n/2.$ If $y_1+y_2+\cdots+y_{2q}=0,$
then every coordinate occurs an even number of times among the $2qs$
entries, so that the entries can be divided into $qs$ pairs with equal
coordinates in each pair. There are at most $(2qs)^{qs}$ ways to divide
$2qs$ entries into pairs, and $n^{qs}$ ways to assign a coordinate to each
pair. Therefore, the probability in question is at most
$(2qsn)^{qs}/(n/2)^{2qs}=(8qs/n)^{qs}.$
\end{proof}

\begin{proof}[Proof of Theorem~\ref{main:sparse}]
Let
\[
  k=\Bigl\lfloor\frac{ng}{128\cdot2^g}\Bigr\rfloor,\qquad
  d=\Bigl\lfloor\frac{sg}{16}\Bigr\rfloor,\qquad
  r=\Bigl\lfloor\frac{sg}{32}\Bigr\rfloor,
\]
and assume that $sg\geq2^{17}.$ Then $r\geq4096$ and $d\geq2,$ and
moreover $k\geq\lfloor sg/128\rfloor\geq2$ because $n/2^g\geq s.$ We first
show that the matrix of the sparse-target problem satisfies the rectangle
condition with parameters $(k,d,r).$ Let $C\subseteq\Fn$ be a set with
$\abs C\geq2^{n-k},$ and let $D\subseteq\Scal$ be a set with
$\abs D\geq2^{-d}\abs\Scal.$ The left-hand side of~\eqref{eq:rect} is at
most the average of $\abs{\beta_D(a)}$ over $a\in C,$ which we bound in two
complementary cases.

Suppose first that $n/s\geq2^{g+4},$ and let
$q=\lfloor n/(16s2^g)\rfloor.$ Then $q\geq1,$ $q\geq n/(32s2^g),$ and
$8qs/n\leq2^{-g-1}.$ By Lemma~\ref{lem:moment} and Markov's inequality, the
fraction of the rows $a\in\Fn$ with $\abs{\beta_D(a)}>2^{-sg/16}$ is at
most
\[
  2^{2q\cdot sg/16}\cdot2^{2qd}\cdot2^{-(g+1)qs}
  \leq2^{qsg/8+qsg/8-qsg}=2^{-3qsg/4}.
\]
Since $k\leq ng/(128\cdot2^g)\leq qsg/4,$ these rows make up at most a
$2^{k-3qsg/4}\leq2^{-qsg/2}$ fraction of $C.$ Hence, the average of
$\abs{\beta_D}$ over $C$ is at most
$2^{-sg/16}+2^{-qsg/2}\leq2^{-sg/32}\leq2^{-r}.$

Suppose now that $n/s<2^{g+4}.$ Then $k<sg/8.$ By
Fact~\ref{fact:parseval} with $\phi=\1_D/\abs D,$ we have
$\sum_a\beta_D(a)^2=2^n/\abs D,$ so that the average of $\beta_D(a)^2$ over
$a\in C$ is at most $2^n/(\abs C\,\abs D)\leq2^k/\abs D.$ Furthermore,
$\abs\Scal=\binom ns\geq(n/s)^s\geq2^{sg},$ because
$(n-i)/(s-i)\geq n/s$ for $0\leq i<s.$ It follows that
$\abs D\geq2^{-sg/16}\,2^{sg},$ and the average of $\beta_D^2$ over $C$ is
at most $2^{sg/8+sg/16-sg}=2^{-13sg/16}.$ By the Cauchy--Schwarz
inequality, the average of $\abs{\beta_D}$ over $C$ is at most
$2^{-13sg/32}\leq2^{-r}.$

Thus, the matrix of the sparse-target problem satisfies the rectangle
condition with parameters $(k,d,r).$ Since this condition treats rows and
columns alike, the matrix of the sparse-row problem satisfies it with
parameters $(d,k,r).$ Hence, Theorem~\ref{main:rect} applies to both
problems. We have $r\geq sg/64,$ $d\geq sg/32,$ and
$k\geq ng/(256\cdot2^g).$ As a result, $2^{r/512}\geq2^{sg/2^{15}},$ the
product $(k+r)(d+r)$ is at least $kd\geq nsg^2/(2^{13}\cdot2^g),$ and both
$d+r$ and $k+r$ are at least $sg/64.$ The theorem follows with
$c_0=2^{-41},$ for which the hypothesis $sg\geq1/c_0$ ensures that
$sg\geq2^{17}.$
\end{proof}

\subsection{An upper bound and a limit of the rectangle condition}
\label{subsec:sparse-limits}

For sparse targets, Proposition~\ref{prop:upper} gives an upper bound. In
the sparse-target problem, the number of targets is $N=\binom ns,$ and
therefore $\ln N\leq s\ln(en/s).$ Taking
$m=\lceil8\ln(10N)/\epsilon^2\rceil$ in Proposition~\ref{prop:upper}, we
obtain a learner that succeeds with probability at least $9/10,$ reads a
number of samples of order $s\log(n/s)/\epsilon^2,$ and has memory of order
$ns\log(n/s)/\epsilon^2.$ When this number of samples is below the
$2^{c_0s}$ of Theorem~\ref{main:sparse}, the memory bound of the theorem
with $g=1$ is therefore tight up to a factor of order $\log(n/s).$ This
factor cannot be removed by a better choice of the parameters in
Theorem~\ref{main:rect}, as we now show.

\begin{proposition}\label{prop:rectlimit}
Let $k,d\geq2$ and $r\geq4096$ be integers. If the matrix of the
sparse-target problem, or of the sparse-row problem, satisfies the
rectangle condition with parameters $(k,d,r),$ then
\[
  (k+r)(d+r)<50ns.
\]
\end{proposition}

\begin{proof}
Consider the sparse-target problem first. Let $r_0=\lfloor r/4\rfloor,$
$k'=k+r_0,$ and $d'=d+r_0.$ Call a rectangle $C\times D$ with
$C\subseteq\Fn$ and $D\subseteq\Scal$ \emph{large} if
$\abs C\geq2^{n-k'}$ and $\abs D\geq2^{-d'}\abs\Scal.$ By
Lemma~\ref{lem:mixing}\ref{item:mixing-flat}, applied to the uniform
distributions on $C$ and on $D,$ the average of $F$ over a large rectangle
is at most $2^{-r_0}<1$ in absolute value. In particular, $F$ is not
constant on any large rectangle. We use this fact three times.

First, $k'<n$ and $d'<n.$ Otherwise, a single row with the larger of its
two sets of targets, or a single target with the larger of its two sets of
rows, would be a large rectangle on which $F$ is constant, as in the proof
of Lemma~\ref{lem:mixing}\ref{item:mixing-size}.

Second, suppose that $k'\geq2s.$ Let $C$ be the set of rows that are $0$ in
the first $k'$ coordinates, and let $D$ be the set of targets whose ones
all lie in the first $k'$ coordinates. Then $\abs C=2^{n-k'}$ and
$\abs D=\binom{k'}s,$ and $F=1$ on $C\times D.$ Hence, this rectangle is not
large, which means that $\binom{k'}s<2^{-d'}\binom ns.$ Therefore,
\[
  2^{d'}<\prod_{i=0}^{s-1}\frac{n-i}{k'-i}
  \leq\Bigl(\frac n{k'-s}\Bigr)^s\leq\Bigl(\frac{2n}{k'}\Bigr)^s.
\]
As a result, $k'd'<ns\cdot\frac{k'}n\log\frac{2n}{k'}<2ns,$ where the last
step uses the inequality $y\log(2/y)<2$ for $0<y\leq1.$

Third, if $k'<2s,$ then $k'd'<2ns$ because $d'<n.$

Thus, $k'd'<2ns$ in all cases. Since $r\leq5r_0,$ we conclude that
$(k+r)(d+r)\leq25k'd'<50ns.$ Finally, the matrix of the sparse-row problem
satisfies the rectangle condition with parameters $(k,d,r)$ if and only if
the matrix of the sparse-target problem satisfies it with parameters
$(d,k,r),$ and the bound just proved is symmetric in $k$ and $d.$
\end{proof}

Thus, Theorem~\ref{main:rect} cannot give a memory lower bound of larger
order than $ns/\epsilon^2$ for sparse parities, and
Theorem~\ref{main:sparse} with $g=1$ attains this order. Whether the memory
needed in the sparse-target problem is of order $ns/\epsilon^2$ or larger,
up to the $ns\log(n/s)/\epsilon^2$ of Proposition~\ref{prop:upper}, is not
settled by the results of this paper.

\section{Optimality of the rectangle theorem}\label{sec:sharp}

Theorem~\ref{main:rect} holds for every matrix that satisfies the rectangle
condition. In this section, we show that as a statement about all such
matrices, it cannot be improved in order: there are matrices that satisfy
the rectangle condition and can be learned from few samples with memory of
order $(k+r)(d+r)/\epsilon^2,$ and from $2^{O(r)}$ samples with very little
memory. We also show that the three parameters of the rectangle condition
do not by themselves determine how hard a given matrix is to learn.

\subsection{Matching upper bounds}\label{subsec:sharp-statement}

The main result of this section is Theorem~\ref{main:sharp} from the
introduction, which we restate for convenience.

\begin{restated}{Theorem~\ref*{main:sharp}}{Optimality of the rectangle
theorem, restated}
There is an absolute constant $c_1$ such that the following holds. Let
$k,d\geq2$ and $r\geq1$ be integers, and put $\kb=k+r$ and $\db=d+r.$ Then
there is a matrix $F\in\{-1,1\}^{\Acal\times\Xcal}$ with distinct columns
that satisfies the rectangle condition with parameters $(k,d,r)$ and has
the following property: for every $\epsilon\in(0,1),$ in the learning
problem of $F$ with noise parameter $\epsilon,$ each of the following
succeeds with probability at least $9/10$:
\begin{enumerate}
\item
a learner that reads at most $c_1(\db+\log\kb)/\epsilon^2$ samples and has
at most $c_1(\kb+\log\db)\db/\epsilon^2$ bits of memory;
\item
a learner that reads at most $c_1(\db+\log\kb)^44^r/\epsilon^2$ samples and
has at most $c_1(\db+\log\kb+\log(1/\epsilon))$ bits of memory.
\end{enumerate}
\end{restated}

The matrix is constructed in Section~\ref{subsec:matrix}, and the two
learners in Section~\ref{subsec:two-learners}. We first compare
Theorem~\ref{main:sharp} with Theorem~\ref{main:rect}. To this end, let
$r\geq4096,$ and suppose that
\begin{equation}\label{eq:regime}
  \log\frac{\db+\log\kb}{\epsilon^2}\leq\frac r{1024}.
\end{equation}
Then $\log\db\leq r\leq\kb.$ As a result, for $r$ larger than an absolute
constant, the learner of Theorem~\ref{main:sharp}\ref{item:sharp-few} reads
fewer than $2^{r/512}$ samples and has at most $2c_1\kb\db/\epsilon^2$
bits of memory. By Theorem~\ref{main:rect}, on the other hand, every learner
that reads so few samples and succeeds with probability greater than
$2^{-\db/500}$ has more than $2^{-28}\kb\db/\epsilon^2$ bits of memory.
Thus, the memory bound of Theorem~\ref{main:rect} is of the right order.
The learner of Theorem~\ref{main:sharp}\ref{item:sharp-little} has fewer
than $2^{-28}\kb\db/\epsilon^2$ bits of memory for $r$ larger than an
absolute constant, because $\db+\log\kb\leq2\kb\db/r$ and
$\log(1/\epsilon)\leq1/\epsilon^2.$ By Theorem~\ref{main:rect}, it must
therefore read more than $2^{r/512}$ samples. It reads at most
$c_12^{2r+r/256}$ of them, by~\eqref{eq:regime}. Thus, the exponent in the
sample bound of Theorem~\ref{main:rect} is of the right order as well.

A condition such as~\eqref{eq:regime} is needed for the first of these
comparisons. Indeed, when $(\db+\log\kb)/\epsilon^2>21\cdot2^{r/512},$
no learner using at most $2^{r/512}$ samples succeeds with probability at least $1/2,$ whatever its
memory. This follows from Proposition~\ref{prop:samples} and a lower bound
on the number of targets, as we now show.

\begin{proposition}\label{prop:logN}
Let $k,d\geq2$ and $r\geq4096$ be integers, and let
$F\in\{-1,1\}^{\Acal\times\Xcal}$ be a matrix that satisfies the rectangle
condition with parameters $(k,d,r).$ Put $\kb=k+r$ and $\db=d+r.$ Then
\[
  \log N\geq\frac{\db+\log\kb}7.
\]
Consequently, if a learner reads at most $\ell$ samples and succeeds with
probability at least $1/2$ in the learning problem of $F$ with noise
parameter $\epsilon\in(0,1),$ then
$\ell\geq(\db+\log\kb)/(21\epsilon^2),$ whatever the learner's memory.
\end{proposition}

\begin{proof}
By Proposition~\ref{prop:rectfew} and~\eqref{eq:nuN}, we have
$\log N>d+\lfloor r/4\rfloor\geq\db/5.$ We next show that $N>k.$ There
are at most $2^N$ different rows, so that some set $C$ of at least
$2^{-N}\abs\Acal$ rows are equal as functions on $\Xcal.$ If $N\leq k,$
then $\abs C\geq2^{-k}\abs\Acal.$ Letting $D$ be the larger of the two sets
of targets on which the rows in $C$ are constant, we obtain a rectangle
$C\times D$ with $\abs D\geq N/2\geq2^{-d}N$ on which $F$ is constant, in
contradiction with the rectangle condition. Finally, $r<N$ because
$N>2^{\db/5}>r,$ and therefore
$\log\kb\leq1+\max\{\log k,\log r\}<1+\log N\leq2\log N.$ Altogether,
$\db+\log\kb<7\log N.$

Consider now a learner that reads at most $\ell$ samples and succeeds with
probability at least $1/2.$ By Proposition~\ref{prop:samples}, we have
$e^{\ell\epsilon^2}\geq(1+\epsilon^2)^\ell\geq N/4,$ so that
$\ell\epsilon^2\geq\ln(N/4)\geq\frac12\ln2\cdot\log N,$ where the last step
holds because $\log N\geq4.$ It remains to apply the bound on $\log N$ just
proved.
\end{proof}

\subsection{The matrix}\label{subsec:matrix}

We want a matrix whose columns are far apart, so that few samples tell
them apart. We also want its columns to be identifiable one bit at a time,
with hardly any memory. To have both, every column carries a weak signal
that spells out a name of its target, and apart from this signal the
entries are random.

Let $k,d\geq2$ and $r\geq1$ be integers, and recall that $\kb=k+r$ and
$\db=d+r.$ Let
\[
  N=\kb\,2^{8\db},\qquad\lambda=\lceil\log N\rceil,\qquad
  G=\db\,2^{8\kb},\qquad\zeta=2^{-r-1}.
\]
Let $\Xcal$ be a set of $N$ targets. Give every target $x$ a \emph{name}
$\pi(x)=(\pi_1(x),\pi_2(x),\ldots,\pi_\lambda(x))\in\{-1,1\}^\lambda,$ so
that different targets have different names. Let
$\Acal=\{1,2,\ldots,\lambda\}\times\{1,2,\ldots,G\}.$ The rows with first
coordinate $j$ form the \emph{$j$-th group}. Thus, there are $\lambda$
groups of $G$ rows each.

\begin{lemma}\label{lem:matrix}
There is a matrix $F\in\{-1,1\}^{\Acal\times\Xcal}$ with the following
three properties.
\begin{enumerate}
\item\label{item:matrix-rect}
The matrix $F$ satisfies the rectangle condition with parameters
$(k,d,r).$
\item\label{item:matrix-sep}
Any two different columns of $F$ differ in at least $\abs\Acal/4$ rows.
\item\label{item:matrix-names}
For every $j\in\{1,2,\ldots,\lambda\}$ and every target $x,$ the average of
$F(a,x)$ over the rows $a$ of the $j$-th group, multiplied by $\pi_j(x),$
is at least $\zeta/2.$
\end{enumerate}
\end{lemma}

\begin{proof}
Choose the entries of $F$ independently at random, such that an entry
$F(a,x)$ with $a$ in the $j$-th group has expectation $\zeta\pi_j(x).$ We
will show that each of the three properties fails with probability less
than $1/3.$ Let $H=2^{-k}\abs\Acal$ and $T=2^{-d}N,$ which are integers. It
follows from the definitions and from the inequalities $\kb\geq r+2$ and
$\db\geq r+2$ that
\begin{equation}\label{eq:matrixsizes}
  T\zeta^2\geq\kb\,2^{5\db},\qquad H\zeta^2\geq\db\,2^{5\kb},\qquad
  G\zeta^2\geq\db\,2^{5\kb}.
\end{equation}

\ref{item:matrix-rect}
Fix sets $C\subseteq\Acal$ and $D\subseteq\Xcal$ with $\abs C=H$ and
$\abs D=T.$ The average of $F$ over $C\times D$ is an average of $HT$
independent signs with expectations in $[-\zeta,\zeta].$ By Hoeffding's
inequality (Fact~\ref{fact:hoeffding}), it exceeds $2\zeta=2^{-r}$ in
absolute value with probability at most $2e^{-HT\zeta^2/2}.$ The number of
such pairs $(C,D)$ is
\[
  \binom{\abs\Acal}H\binom NT\leq(e2^k)^H(e2^d)^T\leq e^{(k+1)H+(d+1)T}.
\]
By~\eqref{eq:matrixsizes}, we have $(k+1)H\leq HT\zeta^2/8$ and
$(d+1)T\leq HT\zeta^2/8.$ Hence, with probability at least
$1-2e^{-HT\zeta^2/4}>2/3,$ the inequality~\eqref{eq:rect} holds whenever
$\abs C=H$ and $\abs D=T.$ It then holds for all larger sets $C$ and $D$
as well, because the average of $F$ over $C\times D$ is the average, over
the subsets $C'\subseteq C$ of size $H$ and $D'\subseteq D$ of size $T,$ of
the average of $F$ over $C'\times D'.$

\ref{item:matrix-sep}
Let $x$ and $x'$ be different targets. The products $F(a,x)F(a,x'),$ for
$a\in\Acal,$ are independent signs with expectations at most
$\zeta^2\leq1/16.$ If the two columns differ in fewer than $\abs\Acal/4$
rows, then the average of these products exceeds $1/2,$ and so exceeds its
expectation by more than $1/4.$ By Hoeffding's inequality, this happens
with probability at most $e^{-\abs\Acal/32}.$ There are fewer than
$N^2\leq4^\lambda$ pairs of columns, and
$\abs\Acal/32=\lambda G/32\geq4\lambda.$ Hence, the property fails with
probability at most $4^\lambda e^{-4\lambda}<1/3.$

\ref{item:matrix-names}
Fix $j$ and $x.$ The numbers $\pi_j(x)F(a,x),$ for $a$ in the $j$-th group,
are $G$ independent signs with expectation $\zeta.$ By Hoeffding's
inequality, their average is less than $\zeta/2$ with probability at most
$e^{-G\zeta^2/8}.$ There are $\lambda N\leq4^\lambda$ pairs $(j,x),$ and
$G\zeta^2/8\geq\db\,2^{5\kb-3}\geq4\lambda$ by~\eqref{eq:matrixsizes} and
the bound $\lambda\leq8\db+\kb+1.$ Hence, the property fails with
probability at most $4^\lambda e^{-4\lambda}<1/3.$
\end{proof}

By Lemma~\ref{lem:matrix}\ref{item:matrix-sep}, the columns of this matrix
are distinct.

\subsection{The two learners}\label{subsec:two-learners}

Fix the matrix $F$ of Lemma~\ref{lem:matrix} and a noise parameter
$\epsilon\in(0,1).$ The \emph{score} of a target $x$ on a sample
$(A_i,B_i)$ is $B_iF(A_i,x).$ The first of our learners identifies the
target by its scores. Its analysis rests on the following lemma.

\begin{lemma}\label{lem:duel}
Condition on $X,$ and let $x\ne X$ be a target. Then for every integer
$m\geq1,$ the average score of $x$ on $m$ samples is at least the average
score of $X$ on the same samples with probability at most
$e^{-m\epsilon^2/32}.$
\end{lemma}

\begin{proof}
For each of the $m$ samples $(A_i,B_i),$ let
$Z_i=\frac12B_i(F(A_i,X)-F(A_i,x)).$ These random variables are
independent and take values in $\{-1,0,1\}.$ By~\eqref{eq:law}, the
expectation of $Z_i$ is $\epsilon$ times the fraction of the rows in which
the columns of $X$ and $x$ differ, which is at least $\epsilon/4$ by
Lemma~\ref{lem:matrix}\ref{item:matrix-sep}. The event in question is that
the average of the $Z_i$ is at most $0.$ By Hoeffding's inequality
(Fact~\ref{fact:hoeffding}) with $\delta=\epsilon/4,$ this event has
probability at most $e^{-m\epsilon^2/32}.$
\end{proof}

\begin{proof}[Proof of Theorem~\ref{main:sharp}\ref{item:sharp-few}]
A learner that stored enough samples to compare all $N$ targets at once
could need too much memory when $\log\kb$ is much larger than $\db.$
Instead, our learner works in stages and keeps a list of targets that
shrinks from stage to stage. As the list shrinks, the learner can afford
more samples for each target on it.

In the first stage, the learner stores $\lceil1024\db/\epsilon^2\rceil$
samples and then forms a list of the $\kb$ targets with the highest average
scores on these samples, breaking ties arbitrarily. If $X$ is not on the
list, then at least $\kb$ targets $x\ne X$ have an average score at least
that of $X.$ By Lemma~\ref{lem:duel}, the expected number of such targets
is at most $Ne^{-32\db}.$ By Markov's inequality, $X$ is therefore missing
from the list with probability at most
$Ne^{-32\db}/\kb=2^{8\db}e^{-32\db}\leq e^{-26\db}.$

The later stages are numbered $j=0,1,2,\ldots.$ Let
$s_j=\lceil\kb/2^{2^j-1}\rceil,$ so that $s_0=\kb.$ Stage $j$ takes place
as long as $s_j\geq2,$ and the learner enters it with a list of $s_j$
targets. In this stage, the learner reads
$m_j=\lceil512\cdot2^j/\epsilon^2\rceil$ new samples and stores, for each
of them, only the scores of the $s_j$ targets on the list. It then keeps
the $s_{j+1}$ targets on the list with the highest average scores on these
samples. When a single target is left, the learner outputs it. Suppose that
$X$ is on the list at the start of stage $j.$ As in the first stage,
Lemma~\ref{lem:duel} and Markov's inequality show that $X$ is not among
the $s_{j+1}$ targets kept with probability at most
\[
  \frac{s_j}{s_{j+1}}\,e^{-16\cdot2^j}\leq2^{2^j+1}e^{-16\cdot2^j}
  \leq e^{-14\cdot2^j},
\]
where the first step holds because $s_j<2\kb/2^{2^j-1}$ for $s_j\geq2,$
and $s_{j+1}\geq\kb/2^{2^{j+1}-1}.$ The failure probabilities of all the
stages add up to less than $1/10.$

It remains to bound the number of samples and the memory. As long as
$s_j\geq2,$ we have $2^j<1+\log\kb.$ Hence, the numbers $2^j$ of the
stages that take place add up to less than $2(1+\log\kb),$ and the learner
reads at most $c(\db+\log\kb)/\epsilon^2$ samples for an absolute constant
$c.$ As for the memory, a row is one of $\abs\Acal=\lambda G$ rows, and
$\log(\lambda G)\leq9\kb+2\log\db+4.$ Hence, the samples of the first
stage take at most $c(\kb+\log\db)\db/\epsilon^2$ bits. In the later
stages, a list is a set of at most $\kb$ of the $N$ targets. Since $s_j$ is fixed by the stage and
$\binom N{s_j}\leq\binom N{\kb}\leq(eN/\kb)^{\kb}=(e2^{8\db})^{\kb},$ a list takes at most
$10\kb\db$ bits to store. The stored scores take
$s_jm_j\leq c\kb/\epsilon^2$ bits, because $2^j/2^{2^j}\leq1/2.$ The
learner computes each new list from the old list and the stored scores, a
computation that is carried out by its transitions and takes no additional
memory.
\end{proof}

\begin{proof}[Proof of Theorem~\ref{main:sharp}\ref{item:sharp-little}]
The learner finds the name of $X$ one bit at a time. For each
$j=1,2,\ldots,\lambda$ in turn, it reads a block of
$m=\lceil32\lambda^2\ln(10\lambda)/(\epsilon^2\zeta^2)\rceil$ new samples
and adds up the labels $B_i$ of the samples in the block whose row $A_i$
lies in the $j$-th group. Its guess for $\pi_j(X)$ is the sign of this
sum, or $1$ if the sum is $0.$ At the end, it outputs the target whose
name consists of the $\lambda$ guesses, or any target if there is none.

Condition on $X,$ and fix $j.$ For a sample $(A_i,B_i)$ of the $j$-th
block, let $Z_i=\pi_j(X)B_i$ if $A_i$ lies in the $j$-th group, and
$Z_i=0$ otherwise. The row $A_i$ lies in the $j$-th group with probability
$1/\lambda,$ and conditioned on this event, the expectation of
$\pi_j(X)B_i$ is at least $\epsilon\zeta/2$ by~\eqref{eq:law} and
Lemma~\ref{lem:matrix}\ref{item:matrix-names}. Thus, the random variables
$Z_i$ are independent, take values in $\{-1,0,1\},$ and have expectation
at least $\epsilon\zeta/(2\lambda).$ The guess for $\pi_j(X)$ is wrong only
if their sum is at most $0.$ By Hoeffding's inequality
(Fact~\ref{fact:hoeffding}) with $\delta=\epsilon\zeta/(2\lambda),$ this
happens with probability at most
\[
  e^{-m\epsilon^2\zeta^2/(8\lambda^2)}\leq(10\lambda)^{-4}.
\]
Hence, all $\lambda$ guesses are correct, and the learner outputs $X,$
with probability at least $1-\lambda(10\lambda)^{-4}\geq9/10.$

The learner remembers the guesses made so far and the current sum, which
is an integer between $-m$ and $m.$ This takes at most
$\lambda+\log(2m+1)+1$ bits. The learner reads $\lambda m$ samples. Since
$\lambda\leq\log\kb+8\db+1,$ $1/\zeta^2=4^{r+1},$ and $r<\db,$ these
quantities are at most $c(\db+\log\kb+\log(1/\epsilon))$ bits and at most
$c(\db+\log\kb)^44^r/\epsilon^2$ samples, respectively, for an absolute
constant $c.$
\end{proof}

\subsection{What the three parameters do not determine}
\label{subsec:parameters}

Theorem~\ref{main:sharp} concerns particular matrices that satisfy the
rectangle condition. Other matrices that satisfy it with the same
parameters can be much harder to learn. In other words, the parameters
$k,d,r$ determine the order of the bounds that hold for all matrices, and
not the memory or the number of samples that a given matrix requires. Two
examples illustrate this point.

For the first example, recall that the rectangle condition allows equal
columns. Let $F_0\in\{-1,1\}^{\Acal\times\Xcal}$ be a matrix that satisfies
the rectangle condition with parameters $(k,d,r),$ and suppose that
$2^{-k}\abs\Acal$ and $2^{-d}N$ are integers. Let $F$ be the matrix
obtained from $F_0$ by repeating every column $z$ times, for an integer
$z\geq1.$ Then $F$ satisfies the rectangle condition with the same
parameters. Indeed, the average of $F$ over a rectangle is the average of
$F_0$ when its row is drawn from $P$ and its column from $Q,$ where $P$
and $Q$ are the distributions of the original row and the original column
of a uniformly random entry of the rectangle. For the rectangles in
question, $P(a)\leq1/(2^{-k}\abs\Acal)$ for every row $a$ and
$Q(x)\leq1/(2^{-d}N)$ for every column $x$ of $F_0.$ Since the
denominators in these bounds are integers, Lemma~\ref{lem:sets} applies to
$F_0,$ $P,$ and $Q.$ On the other hand, no
learner outputs the target of the learning problem of $F$ with probability
greater than $1/z,$ whatever its memory and its number of samples.

For the second example, we modify this construction to make the columns
distinct. Start with the matrix of Lemma~\ref{lem:matrix} for the
parameters $k,$ $d,$ and $r+1,$ for which the numbers $2^{-k}\abs\Acal$
and $2^{-d}N$ are integers. Repeat every column $z$ times, and repeat
every row equally often, such that the set $\Acal'$ of rows of the
resulting matrix has at least $z$ and at least $2^{k+r+2}$ elements. As in
the first example, the averages of the resulting matrix over the
rectangles in question are at most $2^{-r-1}$ in absolute value. Now
number the rows from $1$ to $\abs{\Acal'}$ and the copies of each column
from $1$ to $z,$ and change the sign of the entry of the $c$-th copy of
each column in row number $c.$ Each column changes in one entry. Hence, the
average over any rectangle with at least $2^{-k}\abs{\Acal'}$ rows changes
by at most $2\cdot2^k/\abs{\Acal'}\leq2^{-r-1},$ and the new matrix
satisfies the rectangle condition with parameters $(k,d,r).$ Its columns
are distinct: two copies of the same column differ in two rows, and copies
of different columns differ in at least $\abs{\Acal'}/4-2$ rows. However, a
sample whose row is not among the first $z$ rows has the same distribution
for all copies of a column. Therefore, a learner that reads $\ell$ samples
outputs the target with probability at most $1/z+\ell z/\abs{\Acal'},$
whatever its memory, and $\abs{\Acal'}$ can be chosen arbitrarily large.

\raggedbottom


\begin{thebibliography}{99}

\bibitem{Ale03}
M. Alekhnovich.
More on average case vs approximation complexity.
\emph{Computational Complexity}, 20(4):755--786, 2011.
\href{https://doi.org/10.1007/s00037-011-0029-x}{doi:10.1007/s00037-011-0029-x}.
Preliminary version in \emph{FOCS 2003}.

\bibitem{BGY18}
P. Beame, S. Oveis Gharan, and X. Yang.
Time-space tradeoffs for learning finite functions from random
evaluations, with applications to polynomials.
In \emph{Proceedings of the 31st Conference on Learning Theory (COLT)},
Proceedings of Machine Learning Research 75, pages 843--856, 2018.

\bibitem{BOS24}
T. Berg, O. Ordentlich, and O. Shayevitz.
Statistical inference with limited memory: A survey.
\emph{IEEE Journal on Selected Areas in Information Theory}, 5:623--644,
2024.
\href{https://doi.org/10.1109/JSAIT.2024.3481296}{doi:10.1109/JSAIT.2024.3481296}.

\bibitem{BFKL93}
A. Blum, M. Furst, M. Kearns, and R. J. Lipton.
Cryptographic primitives based on hard learning problems.
In \emph{Advances in Cryptology (CRYPTO~'93)}, Lecture Notes in Computer
Science 773, pages 278--291. Springer, 1994.
\href{https://doi.org/10.1007/3-540-48329-2_24}{doi:10.1007/3-540-48329-2\_24}.

\bibitem{BKW03}
A. Blum, A. Kalai, and H. Wasserman.
Noise-tolerant learning, the parity problem, and the statistical query
model.
\emph{Journal of the ACM}, 50(4):506--519, 2003.
\href{https://doi.org/10.1145/792538.792543}{doi:10.1145/792538.792543}.
Preliminary version in \emph{STOC 2000}.

\bibitem{BBS22}
G. Brown, M. Bun, and A. Smith.
Strong memory lower bounds for learning natural models.
In \emph{Proceedings of the 35th Conference on Learning Theory (COLT)},
Proceedings of Machine Learning Research 178, pages 4989--5029, 2022.

\bibitem{CMVW16}
M. Crouch, A. McGregor, G. Valiant, and D. P. Woodruff.
Stochastic streams: Sample complexity vs.\ space complexity.
In \emph{24th Annual European Symposium on Algorithms (ESA 2016)}, Leibniz
International Proceedings in Informatics 57, pages 32:1--32:15. Schloss
Dagstuhl, 2016.
\href{https://doi.org/10.4230/LIPIcs.ESA.2016.32}{doi:10.4230/LIPIcs.ESA.2016.32}.

\bibitem{DKS19}
Y. Dagan, G. Kur, and O. Shamir.
Space lower bounds for linear prediction in the streaming model.
In \emph{Proceedings of the 32nd Conference on Learning Theory (COLT)},
Proceedings of Machine Learning Research 99, pages 929--954, 2019.

\bibitem{DS18}
Y. Dagan and O. Shamir.
Detecting correlations with little memory and communication.
In \emph{Proceedings of the 31st Conference on Learning Theory (COLT)},
Proceedings of Machine Learning Research 75, pages 1145--1198, 2018.

\bibitem{Din24}
I. Dinur.
Time-space lower bounds for bounded-error computation in the random-query
model.
In \emph{Proceedings of the 2024 Annual ACM-SIAM Symposium on Discrete
Algorithms (SODA)}, pages 2900--2915, 2024.
\href{https://doi.org/10.1137/1.9781611977912.103}{doi:10.1137/1.9781611977912.103}.

\bibitem{DQW22}
Y. Dodis, W. Quach, and D. Wichs.
Authentication in the bounded storage model.
In \emph{Advances in Cryptology (EUROCRYPT 2022), Part~III}, Lecture Notes
in Computer Science 13277, pages 737--766. Springer, 2022.
\href{https://doi.org/10.1007/978-3-031-07082-2_26}{doi:10.1007/978-3-031-07082-2\_26}.

\bibitem{DH24}
R. Dudeja and D. Hsu.
Statistical-computational trade-offs in tensor PCA and related problems
via communication complexity.
\emph{The Annals of Statistics}, 52(1):131--156, 2024.
\href{https://doi.org/10.1214/23-AOS2331}{doi:10.1214/23-AOS2331}.

\bibitem{FD26}
S. Farhat and F. Didehvar.
Memory and sample complexity of learning parities and Boolean polynomials.
\href{https://arxiv.org/abs/2612.42478v1}{arXiv:2612.42478v1}, 2026.

\bibitem{FGKP09}
V. Feldman, P. Gopalan, S. Khot, and A. K. Ponnuswami.
On agnostic learning of parities, monomials, and halfspaces.
\emph{SIAM Journal on Computing}, 39(2):606--645, 2009.
\href{https://doi.org/10.1137/070684914}{doi:10.1137/070684914}.
Preliminary version in \emph{FOCS 2006}.

\bibitem{GHPS26}
S. Garg, J. Hastings, C. Pabbaraju, and V. Sharan.
A unified approach to memory-sample tradeoffs for detecting planted
structures.
In \emph{Proceedings of the 58th Annual ACM Symposium on Theory of
Computing (STOC)}, pages 186--197, 2026.
\href{https://doi.org/10.1145/3798129.3800739}{doi:10.1145/3798129.3800739}.

\bibitem{GKLR21}
S. Garg, P. K. Kothari, P. Liu, and R. Raz.
Memory-sample lower bounds for learning parity with noise.
In \emph{Approximation, Randomization, and Combinatorial Optimization.
Algorithms and Techniques (APPROX/RANDOM 2021)}, Leibniz International
Proceedings in Informatics 207, pages 60:1--60:19. Schloss Dagstuhl, 2021.
\href{https://doi.org/10.4230/LIPIcs.APPROX/RANDOM.2021.60}{doi:10.4230/LIPIcs.APPROX/RANDOM.2021.60}.

\bibitem{GKR20}
S. Garg, P. K. Kothari, and R. Raz.
Time-space tradeoffs for distinguishing distributions and applications to
security of Goldreich's PRG.
In \emph{Approximation, Randomization, and Combinatorial Optimization.
Algorithms and Techniques (APPROX/RANDOM 2020)}, Leibniz International
Proceedings in Informatics 176, pages 21:1--21:18. Schloss Dagstuhl, 2020.
\href{https://doi.org/10.4230/LIPIcs.APPROX/RANDOM.2020.21}{doi:10.4230/LIPIcs.APPROX/RANDOM.2020.21}.

\bibitem{GRT18}
S. Garg, R. Raz, and A. Tal.
Extractor-based time-space lower bounds for learning.
In \emph{Proceedings of the 50th Annual ACM SIGACT Symposium on Theory of
Computing (STOC)}, pages 990--1002, 2018.
\href{https://doi.org/10.1145/3188745.3188962}{doi:10.1145/3188745.3188962}.

\bibitem{GRT19}
S. Garg, R. Raz, and A. Tal.
Time-space lower bounds for two-pass learning.
In \emph{34th Computational Complexity Conference (CCC 2019)}, Leibniz
International Proceedings in Informatics 137, pages 22:1--22:39. Schloss
Dagstuhl, 2019.
\href{https://doi.org/10.4230/LIPIcs.CCC.2019.22}{doi:10.4230/LIPIcs.CCC.2019.22}.

\bibitem{GSV26}
S. Garg, J. Sundaresan, and S. Velusamy.
XOR-functions and beyond in the random query model.
\href{https://arxiv.org/abs/2611.04353v1}{arXiv:2611.04353v1}, 2026.

\bibitem{GLM20}
A. Gonen, S. Lovett, and M. Moshkovitz.
Towards a combinatorial characterization of bounded-memory learning.
In \emph{Advances in Neural Information Processing Systems 33 (NeurIPS)},
pages 9028--9038, 2020.

\bibitem{GZ19}
J. Guan and M. Zhandry.
Simple schemes in the bounded storage model.
In \emph{Advances in Cryptology (EUROCRYPT 2019), Part~III}, Lecture Notes
in Computer Science 11478, pages 500--524. Springer, 2019.
\href{https://doi.org/10.1007/978-3-030-17659-4_17}{doi:10.1007/978-3-030-17659-4\_17}.

\bibitem{HMVW26}
Y. Hamoudi, F. Magniez, T. Vidick, and P. Wu.
Fast learning requires good memory, even quantum memory: A tight
time-space lower bound for parity learning.
\href{https://arxiv.org/abs/2612.45339v1}{arXiv:2612.45339v1}, 2026.

\bibitem{Hoe63}
W. Hoeffding.
Probability inequalities for sums of bounded random variables.
\emph{Journal of the American Statistical Association}, 58(301):13--30,
1963.
\href{https://doi.org/10.1080/01621459.1963.10500830}{doi:10.1080/01621459.1963.10500830}.

\bibitem{Kea98}
M. Kearns.
Efficient noise-tolerant learning from statistical queries.
\emph{Journal of the ACM}, 45(6):983--1006, 1998.
\href{https://doi.org/10.1145/293347.293351}{doi:10.1145/293347.293351}.
Preliminary version in \emph{STOC 1993}.

\bibitem{KRT17}
G. Kol, R. Raz, and A. Tal.
Time-space hardness of learning sparse parities.
In \emph{Proceedings of the 49th Annual ACM SIGACT Symposium on Theory of
Computing (STOC)}, pages 1067--1080, 2017.
\href{https://doi.org/10.1145/3055399.3055430}{doi:10.1145/3055399.3055430}.

\bibitem{LWZ25}
Q. Li, S. Wang, and J. Zhang.
Multi-pass memory lower bounds for learning problems.
In \emph{Proceedings of the 38th Conference on Learning Theory (COLT)},
Proceedings of Machine Learning Research 291, pages 3671--3699, 2025.

\bibitem{LRZ23}
Q. Liu, R. Raz, and W. Zhan.
Memory-sample lower bounds for learning with classical-quantum hybrid
memory.
In \emph{Proceedings of the 55th Annual ACM Symposium on Theory of
Computing (STOC)}, pages 1097--1110, 2023.
\href{https://doi.org/10.1145/3564246.3585129}{doi:10.1145/3564246.3585129}.

\bibitem{LV21}
J. Liu and S. Vusirikala.
Secure multiparty computation in the bounded storage model.
In \emph{Cryptography and Coding (IMACC 2021)}, Lecture Notes in Computer
Science 13129, pages 289--325. Springer, 2021.
\href{https://doi.org/10.1007/978-3-030-92641-0_14}{doi:10.1007/978-3-030-92641-0\_14}.

\bibitem{LY24}
M. Lu and J. Yang.
Memory-sample lower bounds for LWE.
In \emph{Advances in Cryptology (CRYPTO 2024), Part~V}, Lecture Notes in
Computer Science 14924, pages 158--182. Springer, 2024.
\href{https://doi.org/10.1007/978-3-031-68388-6_7}{doi:10.1007/978-3-031-68388-6\_7}.

\bibitem{LTWY23}
X. Lyu, A. Tal, H. Wu, and J. Yang.
Tight time-space lower bounds for constant-pass learning.
In \emph{Proceedings of the 64th Annual IEEE Symposium on Foundations of
Computer Science (FOCS)}, pages 1195--1202, 2023.
\href{https://doi.org/10.1109/FOCS57990.2023.00070}{doi:10.1109/FOCS57990.2023.00070}.

\bibitem{MSSV24}
A. Marsden, V. Sharan, A. Sidford, and G. Valiant.
Efficient convex optimization requires superlinear memory.
\emph{Journal of the ACM}, 71(6):1--37, 2024.
\href{https://doi.org/10.1145/3689208}{doi:10.1145/3689208}.
Preliminary version in \emph{COLT 2022}.

\bibitem{Mau92}
U. M. Maurer.
Conditionally-perfect secrecy and a provably-secure randomized cipher.
\emph{Journal of Cryptology}, 5(1):53--66, 1992.
\href{https://doi.org/10.1007/BF00191321}{doi:10.1007/BF00191321}.

\bibitem{MM17}
D. Moshkovitz and M. Moshkovitz.
Mixing implies lower bounds for space bounded learning.
In \emph{Proceedings of the 30th Conference on Learning Theory (COLT)},
Proceedings of Machine Learning Research 65, pages 1516--1566, 2017.

\bibitem{MM18}
D. Moshkovitz and M. Moshkovitz.
Entropy samplers and strong generic lower bounds for space bounded
learning.
In \emph{9th Innovations in Theoretical Computer Science Conference (ITCS
2018)}, Leibniz International Proceedings in Informatics 94, pages
28:1--28:20. Schloss Dagstuhl, 2018.
\href{https://doi.org/10.4230/LIPIcs.ITCS.2018.28}{doi:10.4230/LIPIcs.ITCS.2018.28}.

\bibitem{MT17a}
M. Moshkovitz and N. Tishby.
A general memory-bounded learning algorithm.
\href{https://arxiv.org/abs/1712.03524}{arXiv:1712.03524}, 2017.

\bibitem{MT17b}
M. Moshkovitz and N. Tishby.
Mixing complexity and its applications to neural networks.
\href{https://arxiv.org/abs/1703.00729}{arXiv:1703.00729}, 2017.

\bibitem{PGVSV26}
A. Pensia, D. Gupta, K. A. Verchand, V. Sharan, and A. Vedantam.
Memory-sample tradeoffs in high-dimensional statistics.
\href{https://arxiv.org/abs/2612.42591v1}{arXiv:2612.42591v1}, 2026.

\bibitem{Pie12}
K. Pietrzak.
Cryptography from learning parity with noise.
In \emph{SOFSEM 2012: Theory and Practice of Computer Science}, Lecture
Notes in Computer Science 7147, pages 99--114. Springer, 2012.
\href{https://doi.org/10.1007/978-3-642-27660-6_9}{doi:10.1007/978-3-642-27660-6\_9}.

\bibitem{Raz17}
R. Raz.
A time-space lower bound for a large class of learning problems.
In \emph{Proceedings of the 58th Annual IEEE Symposium on Foundations of
Computer Science (FOCS)}, pages 732--742, 2017.
\href{https://doi.org/10.1109/FOCS.2017.73}{doi:10.1109/FOCS.2017.73}.

\bibitem{Raz16}
R. Raz.
Fast learning requires good memory: A time-space lower bound for parity
learning.
\emph{Journal of the ACM}, 66(1):3:1--3:18, 2019.
\href{https://doi.org/10.1145/3186563}{doi:10.1145/3186563}.
Preliminary version in \emph{FOCS 2016}.

\bibitem{RZ20}
R. Raz and W. Zhan.
The random-query model and the memory-bounded coupon collector.
In \emph{11th Innovations in Theoretical Computer Science Conference (ITCS
2020)}, Leibniz International Proceedings in Informatics 151, pages
20:1--20:11. Schloss Dagstuhl, 2020.
\href{https://doi.org/10.4230/LIPIcs.ITCS.2020.20}{doi:10.4230/LIPIcs.ITCS.2020.20}.

\bibitem{Reg09}
O. Regev.
On lattices, learning with errors, random linear codes, and cryptography.
\emph{Journal of the ACM}, 56(6):34:1--34:40, 2009.
\href{https://doi.org/10.1145/1568318.1568324}{doi:10.1145/1568318.1568324}.
Preliminary version in \emph{STOC 2005}.

\bibitem{Sha14}
O. Shamir.
Fundamental limits of online and distributed algorithms for statistical
learning and estimation.
In \emph{Advances in Neural Information Processing Systems 27 (NIPS)},
pages 163--171, 2014.

\bibitem{SSV19}
V. Sharan, A. Sidford, and G. Valiant.
Memory-sample tradeoffs for linear regression with small error.
In \emph{Proceedings of the 51st Annual ACM SIGACT Symposium on Theory of
Computing (STOC)}, pages 890--901, 2019.
\href{https://doi.org/10.1145/3313276.3316403}{doi:10.1145/3313276.3316403}.

\bibitem{SVW16}
J. Steinhardt, G. Valiant, and S. Wager.
Memory, communication, and statistical queries.
In \emph{Proceedings of the 29th Conference on Learning Theory (COLT)},
Proceedings of Machine Learning Research 49, pages 1490--1516, 2016.

\end{thebibliography}
\end{document}